\documentclass[11pt,aps,prd,nofootinbib,onecolumn]{revtex4-1}

\usepackage[T1]{fontenc}
\usepackage[utf8]{inputenc}
\usepackage{textcomp}
\usepackage{amsmath,amssymb,amsthm,bm,mathtools}
\usepackage{physics}
\usepackage{graphicx}
\usepackage{hyperref}
\usepackage{xcolor}
\usepackage{enumitem}
\usepackage{booktabs}
\usepackage{mathrsfs}

\hypersetup{colorlinks=true,linkcolor=blue,citecolor=blue,urlcolor=blue}
\graphicspath{{fig/}}

\newcommand{\Ai}{\mathrm{Ai}}
\newcommand{\Bi}{\mathrm{Bi}}
\newcommand{\Sc}{\mathcal{S}}
\newcommand{\Fs}{\mathcal{F}}

\begin{document}

\title{Resurgence and exact WKB analysis for the Gross-Pitaevskii equation \\in a linear trap}

\author{Kohei Kanada}
\email{2533310142j@kindai.ac.jp}
\affiliation{Department of Physics, Kindai University, Higashi-Osaka, Osaka 577-8502, Japan}

\author{Tatsuhiro Misumi}
\email{misumi@phys.kindai.ac.jp}
\affiliation{Department of Physics, Kindai University, Higashi-Osaka, Osaka 577-8502, Japan}

\begin{abstract}
We study the stationary states of the one-dimensional Gross-Pitaevskii equation in the linear trap $V=F|x|$ by use of resurgence theory and the exact WKB analysis.
In the Thomas-Fermi limit the states with different numbers of nodes have the same leading-order density profile away from the dark solitons, and their tails outside the cloud, measured from the edge of each cloud, differ only by exponentially small amounts.
We show how these small differences are amplified toward the trap center by a mode growing over the healing length, giving rise to dark solitons and determining the chemical potential $\mu(N)$.
In this trap the equation reduces to the second Painlev\'e equation, and the expansion around the Thomas-Fermi profile is a divergent series in $\hbar$, which forms a two-parameter transseries together with exponentially small terms.
The parameters are fixed by the boundary condition at the trap center and the decay outside the cloud, the latter being expressed in terms of the Stokes multipliers of the associated linear problem.
The sum over all powers of the growing mode gives the profile of the dark soliton.
At fixed particle number, the leading correction to the chemical potential is of order $\hbar^2$ for the ground state, while each dark soliton raises it by the same amount at order $\hbar$.
We determine the coefficient of $\hbar^2$ analytically for $n\leq2$ solitons and numerically for $3\leq n\leq5$.
For $n=0$ and $n=1$ we obtain the $\hbar$ expansion of $\mu(N)$ to high orders and the leading exponentially small corrections.
The same Stokes constant governs the factorial growth of the coefficients in both series.
Finally we find six instability windows of the one-soliton state in the symmetric trap in the computed range, located at the crossings of the soliton oscillation with collective modes, while the same state above an atomic mirror is stable.
\end{abstract}


\maketitle

\newpage
\tableofcontents
\newpage

\section{Introduction}
\label{sec:intro}

The Gross-Pitaevskii (GP) equation describes Bose-Einstein condensates of dilute atomic gases at zero temperature \cite{Dalfovo:1999zz,PitaevskiiStringari}.
When the interaction energy is much larger than the kinetic energy, the kinetic term is neglected and the density profile follows the trapping potential.
This is the Thomas-Fermi (TF) approximation.
The corrections to it have been studied for a long time \cite{Dalfovo:1996,Lundh:1997,Fetter:1998,Margetis:2000}.
Near the edge of the cloud the kinetic term is not negligible, and the wave function is described there by the Hastings-McLeod solution \cite{Hastings:1980} of the second Painlev\'e equation (PII) \cite{Dalfovo:1996,Gallo:2011,Karali:2015}.
For the ground state in the harmonic trap, the expansion of the energy beyond the TF approximation was obtained up to finite orders \cite{Gallo:2011,Gallo:2012}.
The excited states contain dark solitons \cite{Frantzeskakis:2010}, and their positions and stability in the TF limit of the harmonic trap were also studied \cite{Pelinovsky:2010,Coles:2010}.

In the stationary GP equation $\hbar$ enters only through the kinetic term, and the TF limit is the limit $\hbar\to0$ at fixed coupling and particle number, so that the expansion around the TF approximation is an expansion in $\hbar$.
We take this limit formally within the GP equation with the number of nodes of the wave function fixed, and discuss the validity of the mean-field description in Sec.~\ref{sec:summary}.
In this limit each node is a dark soliton, and the states with different numbers of solitons have the same density profile away from the solitons.
Two basic questions then arise.
The first is how the chemical potentials of these states differ and how the difference depends on $\hbar$.
The second is whether the expansion in $\hbar$ converges.
In quantum mechanics and quantum field theory such series are divergent in general \cite{Bender:1969si}.

Resurgence theory \cite{Ecalle} shows that the divergence is not a defect.
The divergent series is a part of a transseries, namely an expansion both in powers of the small parameter and in powers of exponentially small (non-perturbative) factors such as tunneling amplitudes.
The terms with a given power of these factors are called a sector.
The large-order behavior of the series contains the information on the exponentially small parts.
The transseries is summed by the Borel summation, a standard method to sum divergent series, and in many examples it gives the exact answer once its parameters are fixed by the boundary conditions \cite{ZinnJustin:2004ib,Dunne:2013ada,Dunne:2014bca,Misumi:2015dua,Fujimori:2016ljw,Fujimori:2017oab,Fujimori:2017osz,Fujimori:2022lng,Aniceto:2018bis}.
Transseries also describe the solutions of nonlinear ordinary differential equations \cite{Costin:1998}, with applications such as hydrodynamics \cite{Basar:2015}.
The exact WKB analysis \cite{Voros,Delabaere:1997,Delabaere:1999,KawaiTakei} is a closely related framework for linear differential equations with a large parameter.
There the global behavior of the solutions is read off from a diagram called the Stokes graph, and the exact quantization conditions in quantum mechanics are obtained \cite{Sueishi:2020rug,Sueishi:2021xti,Kamata:2021jrs,Misumi:2024gtf,Misumi:2025ijd,Kamata:2026}.
These methods have been developed mainly in high-energy physics and mathematical physics.
For one-dimensional Bose gases the factorial divergence of the perturbative series of the Lieb-Liniger model was shown in Ref.~\cite{Marino:2019}, and for a unitary Fermi gas in anharmonic traps the divergence of the expansion at large particle number was studied in Ref.~\cite{Beane:2026}.
As far as we know, these methods have not been applied to the TF expansion of the GP equation in a trap.

In this paper we apply these methods to the one-dimensional GP equation in the linear trap $V(x)=F|x|$, as a simple setup where the analysis can be carried out explicitly.
For $x>0$ this potential is realized by gravity and an atomic mirror \cite{Bongs:1999,Rychtarik:2004,Akram:2015}.
In this trap the stationary GP equation is exactly mapped to PII without parameters \cite{Tuszynski:2001,Witthaut:2006}.
While PII describes only the neighborhood of the edge in a general trap, the mapping holds here on the whole half line $x>0$, so that the conditions at the trap center and outside the cloud are imposed on the same solution of PII.
PII is one of the Painlev\'e equations, and their solutions play the role of nonlinear special functions.
The transseries of PII has been studied in detail \cite{Marino:2008ya,Schiappa:2013opa,Cleri:2020,Baldino:2022aqm,Vega:2023,Iorgov:2026}.
Moreover PII is the compatibility condition of a pair of linear equations (Lax pair) \cite{Flaschka:1980,Jimbo:1981}, and the exact WKB analysis is applicable to such linear problems \cite{KawaiTakei:1996,Iwaki:2011,Iwaki:2015,vanSpaendonck:2022,Iwaki:2025,Alameddine:2026}.
We combine the transseries with the boundary conditions of the condensate and obtain the chemical potential $\mu$ as a function of the particle number $N$ for the state with $n$ nodes.

The physical picture obtained in this paper is as follows.
Outside the cloud the wave function decays as the Airy function of the distance from the edge, with an amplitude $\kappa$.
Inside the cloud we denote by $s$ the distance from the edge measured in units of the local healing length, and by $S$ its value at the trap center.
The size $S$ of the cloud is proportional to $1/\hbar$ at fixed $\mu$.
In the TF limit the amplitudes of the states with different $n$ approach the same value, and their differences are exponentially small in $S$.
These small differences are amplified toward the trap center by a static mode growing over the healing length.
An exact relation expresses the particle number by the chemical potential and the value or the slope of the wave function at the trap center.
For the ground state the mode changes the amplitude at the center by a relative amount of the order $1/S$.
Since the chemical potential at fixed $N$ is stationary at the TF value of this amplitude, its leading correction is of the order $\hbar^2$.
For the state with one dark soliton the mode is of the order $1$ at the center, and the sum over all its powers gives the profile of the soliton.
A dark soliton depletes the density over the healing length, which is proportional to $\hbar$, and at fixed $N$ the chemical potential increases by an amount of the order $\hbar$ to compensate for the missing particles.

Our results on the chemical potential are as follows.
For $n$ solitons we find $\mu_n=\mu_{\rm TF}+nF\hbar/\sqrt{m\mu_{\rm TF}}+O(\hbar^2)$, where $\mu_{\rm TF}$ is the TF value and $m$ is the mass of the atoms.
We determine the coefficient of $\hbar^2$ analytically for $n\leq2$ and numerically for $3\leq n\leq5$, and its dependence on $n$ is derived from the balance of the forces on the solitons.
For the ground state ($n=0$) and the state with one dark soliton ($n=1$) we obtain the $\hbar$ expansion of $\mu(N)$ up to the 150th and the 130th orders, respectively.

To understand why these two expansions are divergent, we return to the expansion of the wave function around the TF profile.
The general solution near this profile is a transseries with two parameters.
Its exponential factors are $e^{\pm s}$, and they describe static deformations of the condensate growing or decaying over the healing length.
The two parameters are fixed by the boundary condition at the trap center and by the decay outside the cloud, which is not visible in the transseries itself.
We express this condition by the Stokes multipliers of the Lax pair, constants labeling a solution of PII, and give the transseries parameters of the decaying solutions in a closed form.
The Borel sum of the expansion of $\mu(N)$ has an ambiguity of the order $e^{-S}$.
We use a prescription called the median resummation to remove this ambiguity.
In this description the decay outside the cloud means that the mode growing toward the edge is absent from the transseries of the wave function before the resummation.

The exact WKB analysis of the Lax pair explains the factor $e^{-S}$ by a special configuration of the Stokes graph called degenerate.
It also relates the Stokes constant, the number characterizing the ambiguity of the expansion of the wave function around the TF profile, to the connection formulas at the turning points.
The large-order behavior of the series for $\mu(N)$ is determined by the Stokes constant and a factor from the boundary condition at the center.
We verify its prefactor numerically to 19 digits for $n=0$ and 16 digits for $n=1$.
We also obtain the corrections of the order $e^{-2S}$, by which $\mu(N)$ differs from the real part of the Borel sum of its power series, and they agree with the exact numerical solution.

We also study the linear stability.
For the one-soliton state in the symmetric trap we find six instability windows for $S\lesssim350$, located at the crossings of the oscillation frequency of the soliton with those of collective modes.
The unstable modes are excluded by a hard wall at the center, and the same state above a mirror is stable.

Let us comment on the relation to the previous works.
In Ref.~\cite{Tuszynski:2001} the oscillating solutions of PII were discussed as excited states in the linear potential.
The corrections to the Bohr-Sommerfeld rule by the nonlinearity were obtained in Ref.~\cite{Konotop:2003}, and a semiclassical quantization condition for weak nonlinearity was given in Ref.~\cite{Witthaut:2006}.
In the expansions for the harmonic trap in Refs.~\cite{Gallo:2011,Gallo:2012}, the divergence and the exponentially small terms are not discussed.
The nonlinear modes continued from the linear eigenstates were studied in Refs.~\cite{DAgosta:1998,Kivshar:2001}.
The stability of the excited states in anharmonic traps and the decay of a dark soliton by the emission of sound in such traps were studied in Refs.~\cite{Zezyulin:2008} and \cite{Parker:2010}, respectively.
The Borel analysis of stationary flows of the GP equation without a trap was performed in Ref.~\cite{Vaidya:2024}.

On the side of PII, we use in Sec.~\ref{sec:EWKB} the results of Refs.~\cite{Marino:2008ya,Schiappa:2013opa,Cleri:2020,Baldino:2022aqm,Vega:2023,Iorgov:2026} on the transseries and its relation to the Stokes multipliers.
For the solutions approaching the TF profile, the exponentially small jump and the asymptotics of the coefficients of the expansion were obtained by the Riemann-Hilbert method in Ref.~\cite{Kapaev:2004}, following the analysis of another class of solutions in Ref.~\cite{Its:2003}.
The asymptotic formulas of Ref.~\cite{Kapaev:2004} also relate the exponentially small term to the Stokes multipliers, and we use them in Sec.~\ref{sec:EWKB}.
For the first Painlev\'e equation the Stokes phenomenon of the two-parameter transseries was derived by the exact WKB analysis in Refs.~\cite{Takei:2000,vanSpaendonck:2022}.
The asymptotics in the transition between the oscillating solutions and the Hastings-McLeod solution was obtained in Ref.~\cite{Bothner:2015}.
Close to the Hastings-McLeod solution it is given by a rational function, which coincides with the leading term of our transseries summed over the sectors of the growing mode in Sec.~\ref{sec:soliton}.

This paper is organized as follows.
In Sec.~\ref{sec:setup} we introduce the setup and the exact relation between $\mu$ and $N$.
In Sec.~\ref{sec:TF} we discuss the expansion around the TF profile and the transseries.
In Sec.~\ref{sec:EWKB} we relate the transseries parameters to the Stokes multipliers and perform the exact WKB analysis of the associated linear problem.
In Secs.~\ref{sec:ground} and \ref{sec:soliton} we study the chemical potential of the ground state and of the states with dark solitons, respectively, and in Sec.~\ref{sec:stability} we discuss the linear stability.
Section~\ref{sec:summary} is devoted to a summary and discussion.
For readers who are not familiar with resurgence and the exact WKB analysis, we give a short introduction in Appendix~\ref{app:primer}.
The details of the derivations and the numerical methods are given in Appendices~\ref{app:local}--\ref{app:num}.

\section{Setup and exact relation for the chemical potential}
\label{sec:setup}

In this section we introduce the setup and show that the chemical potential at fixed particle number is determined by the value or the slope of the wave function at the trap center.

\subsection{Gross-Pitaevskii equation in the linear trap}

We consider the stationary GP equation in one dimension,
\begin{equation}
-\frac{\hbar^2}{2m}\psi''(x)+\left(F|x|+g\,\psi(x)^2\right)\psi(x)=\mu\,\psi(x),
\qquad \int_{-\infty}^{\infty}\psi(x)^2dx=N,
\label{eq:GP}
\end{equation}
where $m$ is the mass of the atoms, $F>0$ is the force of the trap, and $g>0$ is the coupling constant of the repulsive interaction.
A normalizable stationary solution has no current, and $\psi$ is taken to be real.
We consider the solutions with definite parity and label them by the number of nodes $n$, where $n=0$ is the ground state.
Finding the chemical potential $\mu_n$ for given $N$ is a nonlinear eigenvalue problem.
By symmetry it is enough to consider $x\geq0$ with the condition $\psi'(0)=0$ for even $n$ and $\psi(0)=0$ for odd $n$.
The odd states restricted to $x>0$ are also the stationary states of a condensate above a hard wall at $x=0$ under a constant force, for example an atomic mirror under gravity.
In this case the number of atoms above the wall is $N/2$.

For $x>0$ we introduce the dimensionless variables
\begin{equation}
x=\frac{\mu}{F}+\ell z,\qquad \psi(x)=\sqrt{\frac{2F\ell}{g}}\,w(z),\qquad \ell=\left(\frac{\hbar^2}{2mF}\right)^{1/3}.
\end{equation}
Then Eq.~(\ref{eq:GP}) becomes PII without parameters \cite{Tuszynski:2001,Witthaut:2006},
\begin{equation}
w''(z)=z\,w(z)+2w(z)^3.
\label{eq:PII}
\end{equation}
The edge of the cloud $x=\mu/F$ is at $z=0$, and the trap center is at $z=-\mu/(F\ell)$.

\begin{figure}[t]
\centering
\includegraphics{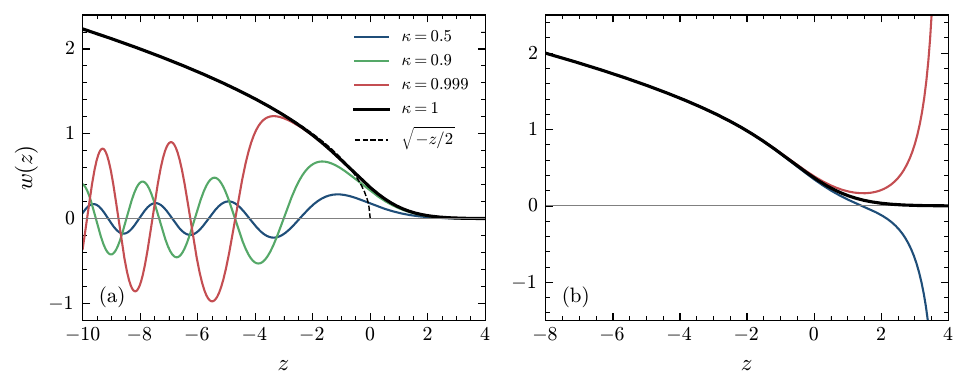}
\caption{(a) Solutions of Eq.~(\ref{eq:PII}) decaying for $z\to+\infty$. The solution with $\kappa=1$ is the Hastings-McLeod solution, which approaches the TF profile $\sqrt{-z/2}$ (dashed curve). (b) The Hastings-McLeod solution (black) and two real solutions close to it in the TF region (red and blue). The latter two grow outside the cloud.}
\label{fig:solutions}
\end{figure}

The solutions decaying for $z\to+\infty$ form a one-parameter family \cite{Ablowitz:1977,Hastings:1980},
\begin{equation}
w(z)\simeq \kappa\,\Ai(z)\qquad (z\to+\infty),
\label{eq:k}
\end{equation}
which is shown in Fig.~\ref{fig:solutions}(a).
For $0<\kappa<1$ the solution is bounded and oscillates for $z\to-\infty$ (the Ablowitz-Segur solutions).
For $\kappa=1$ it is the Hastings-McLeod solution.
It behaves as $w\simeq\sqrt{-z/2}$ for $z\to-\infty$, and this behavior is nothing but the TF profile $g\psi^2=\mu-Fx$.
Since the Hastings-McLeod solution is monotonically decreasing \cite{Hastings:1980}, it does not satisfy the condition $\psi'(0)=0$ at the center of a finite cloud.
Even for the ground state we therefore have $\kappa<1$, and $\kappa$ approaches unity in the TF limit.
As shown in Fig.~\ref{fig:solutions}(b), a solution can be close to the TF profile inside the cloud and still grow outside it.

Since Eq.~(\ref{eq:PII}) has no parameter, the problem depends on $m$, $\hbar$, $F$, $g$ and $N$ only through one dimensionless combination.
We take it as
\begin{equation}
\eta\equiv\frac{3F\hbar}{4\sqrt{m}\,\mu_{\rm TF}^{3/2}},\qquad \mu_{\rm TF}\equiv\sqrt{gNF},
\label{eq:eta}
\end{equation}
where $\mu_{\rm TF}$ is the chemical potential in the TF approximation.
The limit $\eta\to0$ is the TF limit ($\hbar\to0$ with $g$ and $N$ fixed), and $\eta\to\infty$ is the weak-coupling limit.
We also use the quantity
\begin{equation}
S\equiv\frac{1}{\hbar}\int_0^{\mu/F}\sqrt{4m(\mu-Fx)}\,dx=\frac{4\sqrt{m}\,\mu^{3/2}}{3F\hbar}=\frac{1}{\eta}\left(\frac{\mu}{\mu_{\rm TF}}\right)^{3/2}.
\label{eq:S}
\end{equation}
The integrand is $\sqrt2$ divided by the local healing length $\hbar/\sqrt{2m(\mu-Fx)}$, since $\mu-Fx$ is the interaction energy $g\psi^2$ in the TF approximation.
Thus $S$ counts the number of local healing lengths between the center and the edge, up to the factor $\sqrt2$.
It is also regarded as an action in units of $\hbar$, and it is large in the TF limit, where $S\simeq1/\eta$.
At fixed $N$ the states with different $n$ have the same $\eta$, while their $\mu$ and $S$ differ.
As we show in Sec.~\ref{sec:TF}, a static deformation of the TF profile is attenuated across the cloud by the factor $e^{-S}$ up to a power of $S$, and this factor controls all the exponentially small corrections in this paper.

\subsection{Exact relation between the chemical potential and the particle number}

For a solution of Eq.~(\ref{eq:PII}), the derivative of $w'^2-zw^2-w^4$ is $-w^2$.
For a decaying solution this gives $\int_z^\infty w^2dz'=w'(z)^2-zw(z)^2-w(z)^4$.
This identity appears in the study of the Tracy-Widom distribution \cite{Baik:2008}.
Using this at the trap center, we find that the particle number is written exactly as
\begin{equation}
FN=\frac{\hbar^2}{m}\psi'(0)^2+2\mu\,\psi(0)^2-g\,\psi(0)^4.
\label{eq:quant}
\end{equation}
This is a force balance.
The force of the trap on each half of the cloud, $FN/2$, is equal to the stress at the center.
The relation between $\mu$ and $N$ is determined by the value of the wave function at the center for even $n$ and by its slope for odd $n$.
For example, the TF value $g\psi(0)^2=\mu$ gives $\mu=\mu_{\rm TF}$.
The nonlinear eigenvalue problem is thus reduced to finding the decaying solution satisfying the condition $\psi'(0)=0$ or $\psi(0)=0$ at the center.
By analogy with quantum mechanics, we call the set of these conditions the quantization condition.

\begin{figure}[t]
\centering
\includegraphics{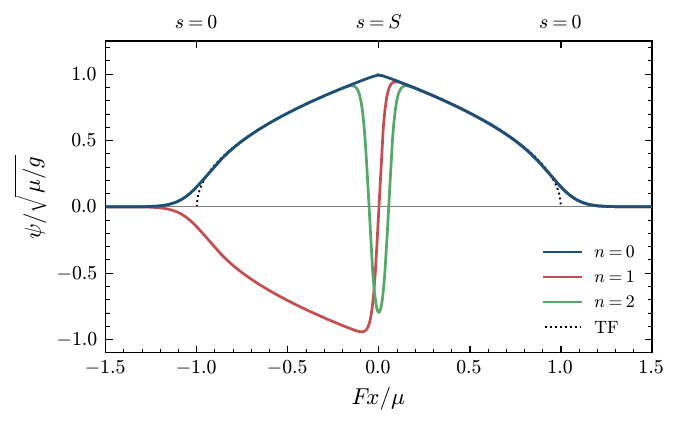}
\caption{Wave functions of the states with $n=0,1,2$ for $\mu=12F\ell$ ($S\simeq39$). The three states have the same $\mu$ and different $N$. The dotted curve is the TF profile. For $x>0$ the three wave functions coincide on the scale of the plot to the right of the solitons. The top axis shows the coordinate $s$ introduced in Sec.~\ref{sec:TF}, measured inward from each edge.}
\label{fig:profiles}
\end{figure}

\begin{figure}[t]
\centering
\includegraphics{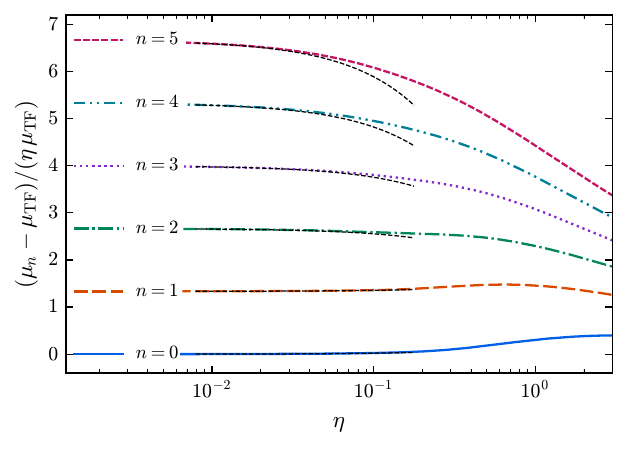}
\caption{Exact chemical potential $\mu_n$ for $n\leq5$ as a function of $\eta$. Since $\eta$ is fixed by $N$ for given $m$, $\hbar$, $g$ and $F$, the states are compared at the same $N$. The vertical axis is the deviation from the TF value $\mu_{\rm TF}$ divided by $\eta\mu_{\rm TF}$. The dashed curves are the expansion (\ref{eq:mugen}) of $\mu_n/\mu_{\rm TF}$ up to $\eta^2$.}
\label{fig:spectrum}
\end{figure}

The exact spectrum is obtained numerically as follows.
For each $\kappa$ in Eq.~(\ref{eq:k}), we integrate Eq.~(\ref{eq:PII}) inward and identify the trap center with a zero of $w'$ for even $n$ or of $w$ for odd $n$, chosen so that $w$ has $\lfloor n/2\rfloor$ zeros at larger $z$.
The position of the selected zero determines $\mu$ through $z=-\mu/(F\ell)$, and Eq.~(\ref{eq:quant}) then gives $N$.
Varying $\kappa$ from $0$ to $1$ we obtain $\mu_n$ as a function of $\eta$.
Figure~\ref{fig:profiles} shows the wave functions of the states with different $n$ at the same $\mu$, while Fig.~\ref{fig:spectrum} shows the spectrum for $n\leq5$, where the levels are compared at the same $N$.
In the weak-coupling limit $\kappa\to0$, the levels approach those of the linear problem, where $-\mu_n/(F\ell)$ is the corresponding zero of $\Ai'$ for even $n$ or of $\Ai$ for odd $n$.
For highly excited states with weak nonlinearity, a nonlinear version of the Bohr-Sommerfeld condition was derived in Refs.~\cite{Konotop:2003,Witthaut:2006}.
In this paper we concentrate on the opposite limit $\eta\to0$ with $n$ fixed, where $\kappa\to1$ and $1-\kappa$ is exponentially small.
As seen in Fig.~\ref{fig:spectrum}, the levels in this limit are equally spaced with the spacing $\frac43\eta\mu_{\rm TF}$.
We derive this structure and the corrections to it in the following sections.

\section{Thomas-Fermi expansion and transseries}
\label{sec:TF}

In this section we show that the expansion around the TF profile is a divergent series in $\hbar$.
We then introduce the transseries, an expansion containing exponentially small terms in addition to this series.

\subsection{Expansion of the wave function in $\hbar$}

In the region $0\leq x<\mu/F$ we use the local version of Eq.~(\ref{eq:S}) measured from the edge,
\begin{equation}
s(x)\equiv\frac{1}{\hbar}\int_x^{\mu/F}\sqrt{4m(\mu-Fx')}\,dx'=\frac{4\sqrt{m}\,(\mu-Fx)^{3/2}}{3F\hbar}=\frac{2\sqrt2}{3}(-z)^{3/2},
\end{equation}
as the coordinate.
In terms of $S$ it is $s=S\,(1-Fx/\mu)^{3/2}$.
The coordinate $z$ increases outward and vanishes at the edge, while $s$ increases inward from $0$ at the edge to $S$ at the center.

We write the wave function as the TF profile times a function $f$,
\begin{equation}
\psi(x)=\sqrt{\frac{\mu-Fx}{g}}\;f(s).
\label{eq:f}
\end{equation}
In terms of the variables of Eq.~(\ref{eq:PII}) this is $w(z)=\sqrt{-z/2}\,f(s)$.
Then Eq.~(\ref{eq:PII}) becomes
\begin{equation}
2\left(f''+\frac{f'}{s}\right)-\frac{2}{9}\frac{f}{s^2}=f^3-f,
\label{eq:feq}
\end{equation}
where the prime is the derivative with respect to $s$.
This equation has a formal solution in powers of $1/s^2$,
\begin{equation}
\Fs_0(s)=\sum_{k\geq0}\phi_k\,s^{-2k}=1-\frac{1}{9s^2}-\frac{73}{162s^4}-\cdots.
\label{eq:F0}
\end{equation}
Since $s\propto1/\hbar$ at fixed $x$ and $\mu$, this is the expansion of the wave function around the TF profile in powers of $\hbar^2$, and we call it the TF series.
Indeed the first correction is $-1/(9s^2)=-\hbar^2F^2/[16m(\mu-Fx)^3]$, which agrees with the first gradient correction to the TF profile obtained from Eq.~(\ref{eq:GP}).
This simple structure is special to the linear potential, since Eq.~(\ref{eq:PII}) has no parameter and $\hbar$ enters only through $s$.

From Eq.~(\ref{eq:f}), the condition at the center $\psi'(0)=0$ or $\psi(0)=0$ is written in terms of $f$ as
\begin{equation}
f'(S)+\frac{f(S)}{3S}=0\quad(\text{even }n),\qquad f(S)=0\quad(\text{odd }n),
\label{eq:center}
\end{equation}
and Eq.~(\ref{eq:quant}) reads
\begin{equation}
\left(\frac{\mu_{\rm TF}}{\mu}\right)^2=2f(S)^2-f(S)^4+4\left(f'(S)+\frac{f(S)}{3S}\right)^2.
\label{eq:quantf}
\end{equation}
Together with $S=\eta^{-1}(\mu/\mu_{\rm TF})^{3/2}$, Eqs.~(\ref{eq:center}) and (\ref{eq:quantf}) determine $\mu/\mu_{\rm TF}$ as a function of $\eta$ once the decaying solution $f$ is known.
The TF series alone satisfies neither condition in Eq.~(\ref{eq:center}).
For the ground state we have $\Fs_0'(S)+\Fs_0(S)/(3S)=1/(3S)+O(S^{-3})$, while for the one-soliton state the value at the center has to change from nearly one to zero.
The deviation from the TF series near the center is therefore small for the ground state and of order unity for the one-soliton state.

For even $n$ the right-hand side of Eq.~(\ref{eq:quantf}) is stationary at $f(S)=1$, so that a change of $f(S)$ of the order $1/S$ changes $\mu$ only at the order $1/S^2$.
For odd $n$ a correction to $f'(S)$ of the order $1/S$ enters $\mu$ directly.
As a result of the condition at the center, the expansion of the chemical potential contains odd powers of $\hbar$, and also half-integer powers for $n=2$, although the TF series has only even powers.

\subsection{Divergence and Borel summation}

We computed the coefficients $\phi_k$ of the TF series (\ref{eq:F0}) up to $k=300$ and found that they have the same sign for $k\geq1$ and grow factorially,
\begin{equation}
\phi_k\simeq-\frac{1}{\pi}\sqrt{\frac{2}{3\pi}}\;\Gamma\!\left(2k-\tfrac12\right)\qquad(k\to\infty),
\label{eq:lophi}
\end{equation}
where the prefactor is confirmed to 48 digits by Richardson extrapolation, a standard method to accelerate the convergence of a sequence.
Equation (\ref{eq:lophi}) agrees with the asymptotics of the coefficients obtained in Refs.~\cite{Kapaev:2004,Cleri:2020,Dunne:2025}.
The series (\ref{eq:F0}) is therefore divergent for any $s$, and if it is truncated at the smallest term, which is called the optimal truncation, the error is of the order $e^{-s}$.
The TF series at a given position cannot be more accurate than this as long as it is treated as a power series.
Here the error refers to the solutions approaching the TF profile for large $s$, such as the Hastings-McLeod solution, while a stationary state deviates from the TF series by a larger amount near the center, as noted above.

A divergent series of this type is treated by the Borel summation reviewed in Appendix~\ref{app:primer}.
In this method the coefficients are divided by the factorials, the resulting convergent series is summed and continued analytically along the integration contour, and the factorials are restored by an integral.
The integrand of the Borel sum has singularities, and in the present case some of them are on the integration contour, so that the contour has to avoid them from above or from below.
We denote the results for the contours above and below the singularities by $\Sc_{0+}\Fs_0$ and $\Sc_{0-}\Fs_0$, respectively, and call them the lateral Borel sums.

In the convention of Appendix~\ref{app:primer}, Eq.~(\ref{eq:lophi}) gives a leading singular term of the integrand proportional to $1/(1-t)$ near $t=1$, where $t$ is the Borel variable.
Since the TF series (\ref{eq:F0}) contains only even powers of $1/s$, the residue is half of that for the same growth with all powers.
With the weight $e^{-st}/\sqrt{s}$ in the Borel integral, the residue at $t=1$ gives
\begin{equation}
\Sc_{0+}\Fs_0-\Sc_{0-}\Fs_0=-\frac{2i}{\sqrt{6\pi}}\,\frac{e^{-s}}{\sqrt{s}}\left(1+O(s^{-1})\right).
\label{eq:disc}
\end{equation}
The two lateral sums are complex conjugate to each other.
We call the factor $1/\sqrt{6\pi}$ multiplying $-2i$ in Eq.~(\ref{eq:disc}) the Stokes constant.
We confirmed Eq.~(\ref{eq:disc}) by the Borel-Pad\'e method described in Appendix~\ref{app:num}, in which the convergent series in the integrand is approximated by a rational function.

In Sec.~\ref{sec:EWKB} we relate this Stokes constant to the Stokes multipliers of the associated linear problem.
The latter are connection coefficients of the linear problem and specify a solution of PII, while the Stokes constant is a number determined by the TF series and the normalization in Eq.~(\ref{eq:disc}).

\subsection{Transseries}
\label{sec:trans}

The function $e^{-s}/\sqrt{s}$ in Eq.~(\ref{eq:disc}) is the asymptotic form of a solution of Eq.~(\ref{eq:feq}) linearized around the TF series.
At the leading order in $1/s$ the linearized equation for the deviation $\delta f=f-\Fs_0$ from the TF series is $2(\delta f''+\delta f'/s)=2\,\delta f$, and its solutions are the modified Bessel functions $I_0(s)$ and $K_0(s)$, behaving as $e^{\pm s}/\sqrt{s}$ for large $s$ up to normalization.
They are the static deformations of the TF profile growing or decaying over the healing length.
The mode $e^{+s}$ grows toward the center and $e^{-s}$ grows toward the edge.
A general solution near the TF profile is expressed with two parameters $\sigma_\pm$ as
\begin{equation}
f(s)=\Fs_0(s)+\sigma_+\frac{e^{s}}{\sqrt{s}}\,\Fs_1(s)+\sigma_-\frac{e^{-s}}{\sqrt{s}}\,\Fs_1(-s)+\cdots,\qquad \Fs_1(s)=1+\frac{17}{72s}+\frac{1513}{10368s^2}+\cdots,
\label{eq:trans}
\end{equation}
where the ellipsis stands for the terms of higher orders in $\sigma_\pm$.
A term proportional to $\sigma_+^j\sigma_-^k$ carries the exponential factor $e^{(j-k)s}$, which becomes unity for $j=k$, as in the term $\sigma_+\sigma_-/s$.
In this transseries we call the terms with the exponentials the instanton sectors, following the terminology of resurgence, although they are not tunneling events in the present problem.
Since Eq.~(\ref{eq:PII}) is of the second order, the two parameters $\sigma_\pm$ specify a solution.

When only one of $\sigma_\pm$ is nonzero, we denote the amplitude of the corresponding mode at the position $s$ by
\begin{equation}
\tau_\pm(s)\equiv\sigma_\pm\frac{e^{\pm s}}{\sqrt{s}}.
\label{eq:tau}
\end{equation}
For the mode $\sigma_+$ this gives $\tau_+(s)=\tau_+(S)\sqrt{S/s}\,e^{-(S-s)}$, so that the mode growing toward the center can be of the order $1$ at the center and still be exponentially small away from the center, at distances much larger than the healing length.

The transseries has a property called resonance.
When both of $\sigma_\pm$ are nonzero, the nonlinear terms give a source proportional to $\sigma_+^2\sigma_-e^{s}/s^{3/2}$, which has the same exponential factor as the mode $e^{s}/\sqrt{s}$.
The correction to the coefficient of this mode then involves the integral of $1/s$, and logarithms of $s$ appear.
They are resummed into a shift of the powers of $s$, and in this case we define the amplitudes by
\begin{equation}
\tau_\pm(s)\equiv\sigma_\pm\,e^{\pm s}s^{-\frac12\mp3\sigma_+\sigma_-},
\label{eq:reson}
\end{equation}
which reduces to Eq.~(\ref{eq:tau}) when one of the parameters vanishes.
This is the known structure of the two-parameter transseries of PII \cite{Schiappa:2013opa,Baldino:2022aqm,Vega:2023,Iorgov:2026}.
We derive the exponent $3\sigma_+\sigma_-$ in Appendix~\ref{app:dict}.

The transseries is a formal expression, since the series in $1/s$ in each sector, such as $\Fs_0$ and $\Fs_1$, are divergent.
When we need to show the parameters, we write it as $f(s;\sigma_+,\sigma_-)$, where the powers of $s$ in Eq.~(\ref{eq:reson}) are understood.
A solution is expected to be given by the Borel sum of the transseries, as discussed in Sec.~\ref{sec:exact}.
In this sum each series in $1/s$ is replaced by its lateral Borel sum, while $\sigma_\pm$, the exponential factors and the powers of $s$ in Eq.~(\ref{eq:reson}) are kept as they are, and we denote the two results by $\Sc_{0\pm}f(s;\sigma_+,\sigma_-)$.
The values of $\sigma_\pm$ for a given solution depend on which of the two lateral Borel sums is used.
For example, when $\sigma_+=0$, the difference (\ref{eq:disc}) can be compensated at the leading order by a change of $\sigma_-$ in Eq.~(\ref{eq:trans}), since both contributions are proportional to $e^{-s}/\sqrt{s}$.

The two parameters should be fixed by two physical conditions, the decay outside the cloud and the condition at the center (\ref{eq:center}).
However, the transseries (\ref{eq:trans}) is valid only inside the cloud, and the region outside the edge is not within its reach.
We thus need a quantity independent of the position to connect the two regions, and the associated linear problem provides it.

\section{Stokes multipliers and the quantization condition}
\label{sec:EWKB}

In this section we relate the transseries parameters to the behavior outside the cloud by use of the linear problem associated with PII.
The idea is as follows.
For the linear equation $w''=zw$ the general solution is $\kappa\,\Ai+\lambda\,\Bi$.
The coefficients $\kappa$ and $\lambda$ are computed from $w$ and $w'$ at any point by the Wronskians, and the decay outside the cloud is the condition $\lambda=0$.
For PII there is no superposition, but the Stokes multipliers of the associated linear problem play the same role.
Readers interested mainly in the power series of the chemical potential can proceed directly to Sec.~\ref{sec:exact}.
The large-order behavior and the exponentially small corrections in Secs.~\ref{sec:ground} and \ref{sec:soliton} also use the relations in Sec.~\ref{sec:dictsec}.

\subsection{Lax pair and Stokes multipliers}

Equation~(\ref{eq:PII}) is the compatibility condition of the following pair of linear equations for a two-component function $\Psi(\xi,z)$ \cite{Flaschka:1980},
\begin{equation}
\frac{\partial\Psi}{\partial\xi}=
\begin{pmatrix}-i(4\xi^2+z+2w^2)&4i\xi w-2w'\\-4i\xi w-2w'&i(4\xi^2+z+2w^2)\end{pmatrix}\Psi,
\qquad
\frac{\partial\Psi}{\partial z}=
\begin{pmatrix}-i\xi&iw\\-iw&i\xi\end{pmatrix}\Psi.
\label{eq:Lax}
\end{equation}
Here $\xi$ is an auxiliary complex variable, and $w$, $w'$ are the values of a solution of Eq.~(\ref{eq:PII}) at $z$.
Let $A$ and $B$ denote the two matrices in Eq.~(\ref{eq:Lax}), respectively.
The compatibility condition $\partial_z\partial_\xi\Psi=\partial_\xi\partial_z\Psi$ then reads
\begin{equation}
\partial_z A-\partial_\xi B+[A,B]=-2\left(w''-zw-2w^3\right)\begin{pmatrix}0&1\\1&0\end{pmatrix}=0.
\label{eq:compatibility}
\end{equation}
For fixed $z$, the first equation is a linear ordinary differential equation in $\xi$ where $w$ and $w'$ enter just as numbers, and we can apply the standard theory of linear equations to it.

\begin{figure}[t]
\centering
\includegraphics{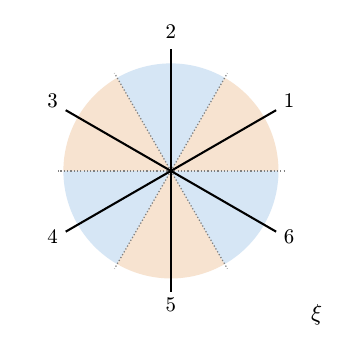}
\caption{The six rays in the $\xi$ plane. The numbers are $j$ in Eq.~(\ref{eq:bj}). For $|\xi|\to\infty$ the function $e^{-i(\frac43\xi^3+z\xi)}$ decays in the light blue sectors, which contain the rays 2, 4 and 6, and grows in the light orange sectors.}
\label{fig:rays}
\end{figure}

For $|\xi|\to\infty$ the solutions behave as $e^{\mp i(\frac43\xi^3+z\xi)}$, and there are six rays $\arg\xi=\frac{\pi}{6}+\frac{(j-1)\pi}{3}$ $(j=1,\dots,6)$ on which one of them decays most rapidly, as shown in Fig.~\ref{fig:rays}.
We denote by $r_j$ the solution decaying on the $j$-th ray, normalized by its leading asymptotic form.
Since the linear equation has only two independent solutions, three neighboring ones are linearly dependent, and with this normalization the relation takes the form
\begin{equation}
r_{j+1}=r_{j-1}+b_j\,r_j,
\label{eq:bj}
\end{equation}
which defines the Stokes multipliers $b_j$.
They satisfy $b_{j+3}=-b_j$ and $b_1-b_2+b_3+b_1b_2b_3=0$, so that two of them are independent.
With the above normalization each $r_j$ satisfies $\partial_z r_j=B r_j$ \cite{Flaschka:1980,Jimbo:1981,FIKN}.
Differentiating Eq.~(\ref{eq:bj}) with respect to $z$ then gives $(db_j/dz)r_j=0$, so that $b_j$ is independent of $z$.
The Stokes multipliers are therefore the labels of a solution of PII computed from $w$ and $w'$ at any point, as $\kappa$ and $\lambda$ are for the linear equation.

For small $w$ the linear problem is solved by the Born approximation, and we find $(b_1,b_2,b_3)=(-i\kappa-\lambda,\,-2\lambda,\,i\kappa-\lambda)$ for $w=\kappa\,\Ai+\lambda\,\Bi$, and we confirmed this numerically.
The multiplier $b_2$ thus measures the component growing outside the cloud.
For the nonlinear equation the decay outside the cloud is also characterized by the vanishing of $b_2$, and the decaying solutions (\ref{eq:k}) have \cite{FIKN}
\begin{equation}
(b_1,b_2,b_3)=(-i\kappa,\,0,\,i\kappa).
\label{eq:decay}
\end{equation}
For $b_2=0$, Eq.~(\ref{eq:bj}) gives $r_1=r_3$, so that the same solution of the linear problem decays along the first and third rays.
In Fig.~\ref{fig:solutions}(b) the black curve has $b_2=0$, while the red and blue curves have $b_2=-0.10$ and $0.10$, respectively.
What we need is the relation between $b_j$ and the parameters $\sigma_\pm$ inside the cloud for each of the two lateral Borel sums.

\subsection{Stokes multipliers and transseries parameters}
\label{sec:dictsec}

We now determine how the decay outside the cloud constrains the two parameters of the transseries (\ref{eq:trans}).
We first consider the case $\sigma_+=0$, where the role of the mode $\sigma_-$ is seen most simply, and then include the mode $\sigma_+$.

For $\sigma_+=0$ the two lateral Borel sums of the transseries defined in Sec.~\ref{sec:trans} are
\begin{equation}
\Sc_{0\pm}f(s;0,\sigma_-)=\Sc_{0\pm}\Fs_0(s)+\sigma_-\frac{e^{-s}}{\sqrt{s}}\,\Sc_{0\pm}\Fs_1(-s)+O\!\left(\frac{e^{-2s}}{s}\right),
\label{eq:lat}
\end{equation}
where the last term stands for the sectors of the second and higher orders in $\sigma_-$.
For each of the two signs, Eq.~(\ref{eq:lat}) gives a family of solutions of PII labeled by $\sigma_-$, which approach the TF profile inside the cloud.
As shown in Appendix~\ref{app:sigma0}, they have $b_1=-i$ and $b_3=i$, and $b_2$ is related to $\sigma_-$ as
\begin{equation}
b_2=\pm i-\sqrt{6\pi}\,\sigma_-\qquad\text{for }\Sc_{0\pm}.
\label{eq:b2pm}
\end{equation}
This relation follows from the asymptotic formulas obtained by the Riemann-Hilbert method in Ref.~\cite{Kapaev:2004}.
It contains two statements.
Firstly, the two lateral Borel sums of the TF series itself, $w=\sqrt{-z/2}\,\Sc_{0\pm}\Fs_0$, have $b_2=\pm i$.
We confirmed these values numerically with an accuracy of $10^{-6}$, by computing the Stokes multipliers of the Borel-Pad\'e sums of the series with 300 terms as described in Appendix~\ref{app:num}.
These two solutions of PII are complex conjugate to each other, and neither of them decays outside the cloud.
For $z\to+\infty$ they approach $\mp i\sqrt{z/2}$, the TF profile $\sqrt{-z/2}$ continued beyond the edge, with oscillating corrections of the order $z^{-1/4}$ as shown in Appendix~\ref{app:sigma0}.
Secondly, the mode $\sigma_-$ shifts $b_2$ by $-\sqrt{6\pi}\,\sigma_-$.

Since a solution of PII is specified by its Stokes multipliers \cite{FIKN}, the solutions (\ref{eq:lat}) with the same $b_2$ are the same solution.
When the lateral sum is changed from $\Sc_{0-}$ to $\Sc_{0+}$, the first term on the right-hand side of Eq.~(\ref{eq:b2pm}) changes from $-i$ to $i$, and $b_2$ is kept unchanged if $\sigma_-$ is shifted by $2i/\sqrt{6\pi}$, which gives
\begin{equation}
\Sc_{0-}f(s;0,\sigma_-)=\Sc_{0+}f\Big(s;0,\sigma_-+\frac{2i}{\sqrt{6\pi}}\Big).
\label{eq:auto}
\end{equation}
This shift of $\sigma_-$ is called the Stokes automorphism.
It changes the coefficients of all the sectors proportional to $\sigma_-^k$ with $k\geq1$, and not only that of the term linear in $\sigma_-$.

For $\sigma_-=0$ on the left-hand side of Eq.~(\ref{eq:auto}), both sides are the same solution with $b_2=-i$.
Since $\Fs_1(-s)=1+O(s^{-1})$ in Eq.~(\ref{eq:lat}), the shift of $\sigma_-$ on the right-hand side gives $\Sc_{0+}\Fs_0-\Sc_{0-}\Fs_0=-(2i/\sqrt{6\pi})\,e^{-s}/\sqrt{s}$ at the leading order in $1/s$.
We thus recover Eq.~(\ref{eq:disc}) with the Stokes constant $1/\sqrt{6\pi}$.

We now make half of this shift from each side and define
\begin{equation}
\Sc_{\rm med}f(s;0,\sigma_-)\equiv\Sc_{0+}f\Big(s;0,\sigma_-+\frac{i}{\sqrt{6\pi}}\Big)=\Sc_{0-}f\Big(s;0,\sigma_--\frac{i}{\sqrt{6\pi}}\Big),
\label{eq:med}
\end{equation}
where the second equality is Eq.~(\ref{eq:auto}).
This is the median resummation reviewed in Appendix~\ref{app:primer} \cite{Delabaere:1999,Aniceto:2018bis}.
It takes the midpoint of the two values of $\sigma_-$ describing the same solution, and in general it differs from the average of the two lateral sums at the same $\sigma_-$.
From Eq.~(\ref{eq:b2pm}) the solution (\ref{eq:med}) has $b_2=-\sqrt{6\pi}\,\sigma_-$.
Since the series in the transseries have real coefficients, complex conjugation exchanges the two lateral sums, and for real $\sigma_-$ the two expressions in Eq.~(\ref{eq:med}) are complex conjugate to each other.
The solution is therefore real for real $\sigma_-$.
Indeed, Eq.~(\ref{eq:disc}) gives $\mathrm{Im}\,\Sc_{0\pm}\Fs_0=\mp e^{-s}/\sqrt{6\pi s}$ at the leading order, and from Eq.~(\ref{eq:lat}) we find
\begin{equation}
\Sc_{\rm med}f(s;0,\sigma_-)=\mathrm{Re}\,\Sc_{0+}\Fs_0(s)+\sigma_-\frac{e^{-s}}{\sqrt{s}}\left(1+O(s^{-1})\right)+O\!\left(\frac{e^{-2s}}{s}\right)
\label{eq:medreal}
\end{equation}
for real $\sigma_-$.
The imaginary shift of the parameter in Eq.~(\ref{eq:med}) cancels the imaginary part of the lateral Borel sum.

The median resummation thus removes the ambiguity of the Borel sum, but it does not select a solution by itself, since the real parameter $\sigma_-$, the coefficient of the mode growing toward the edge, remains.
In Fig.~\ref{fig:solutions}(b) the black, red and blue curves are the solutions (\ref{eq:med}) with $\sigma_-=0$, $0.023$ and $-0.023$, respectively.
The decay outside the cloud, $b_2=0$, selects $\sigma_-=0$.
In terms of $f$ the Hastings-McLeod solution is thus $\Sc_{\rm med}f(s;0,0)$, the median resummation of the TF series \cite{Marino:2008ya,Vega:2023}.
According to Eq.~(\ref{eq:medreal}) it agrees with the real part of the lateral sum up to the order $e^{-s}$, and the difference at the order $e^{-2s}/s$ is derived in Appendix~\ref{app:two}.

Next we include the mode $\sigma_+$, which is needed to satisfy the condition at the center of a finite cloud.
The relation between the Stokes multipliers and the two parameters follows from the connection formulas of PII \cite{Kapaev:1992,Deift:1995,Baldino:2022aqm,Vega:2023,Iorgov:2026}.
For the solution $\Sc_{0+}f(s;\sigma_+,\sigma_-)$ we find
\begin{equation}
b_3=i\,e^{-3\pi i\sigma_+\sigma_-},\qquad
1-b_1b_3=-\sqrt{6\pi}\;\sigma_+\,\frac{12^{\,3\sigma_+\sigma_-}}{\Gamma(1+3\sigma_+\sigma_-)}.
\label{eq:dict}
\end{equation}
For $\Sc_{0-}$ the first relation is replaced by $b_1=-i\,e^{3\pi i\sigma_+\sigma_-}$, while the second relation keeps the same form.
The derivation from the formulas of Ref.~\cite{Iorgov:2026} and the numerical verification for finite $\sigma_+\sigma_-$ are given in Appendix~\ref{app:dict}.
With the relation $b_1-b_2+b_3+b_1b_2b_3=0$, these relations give
\begin{equation}
b_2=\pm i\,e^{\pm3\pi i\sigma_+\sigma_-}-\frac{2\sin(3\pi\sigma_+\sigma_-)\,\Gamma(1+3\sigma_+\sigma_-)}{\sqrt{6\pi}\;\sigma_+\,12^{\,3\sigma_+\sigma_-}}\qquad\text{for }\Sc_{0\pm}.
\label{eq:b2gen}
\end{equation}
In the limit $\sigma_+\to0$ at fixed $\sigma_-$ this reduces to Eq.~(\ref{eq:b2pm}), which is an independent check of Eqs.~(\ref{eq:b2pm}) and (\ref{eq:dict}), and for $\sigma_-=0$ it gives $b_2=\pm i$ for any $\sigma_+$.

From Eqs.~(\ref{eq:decay}) and (\ref{eq:dict}) the decaying solutions (\ref{eq:k}) with the tail amplitude $\kappa$ have
\begin{equation}
3\sigma_+\sigma_-=\frac{i}{\pi}\log \kappa,\qquad
\sigma_+=-\frac{1-\kappa^2}{\sqrt{6\pi}}\;\Gamma\!\left(1+\frac{i}{\pi}\log \kappa\right)12^{-\frac{i}{\pi}\log \kappa},
\label{eq:ksigma}
\end{equation}
in the description by $\Sc_{0+}$.
In the limit $\kappa\to1$ this gives $\sigma_+\simeq-2(1-\kappa)/\sqrt{6\pi}$ and $\sigma_-\to i/\sqrt{6\pi}$, the value for the Hastings-McLeod solution in Eq.~(\ref{eq:med}).
The deviation of the tail amplitude from the Hastings-McLeod value is thus proportional to the coefficient $\sigma_+$ of the mode growing toward the center.

We now change the description of a given solution from $\Sc_{0-}$ to $\Sc_{0+}$ as in Eq.~(\ref{eq:auto}).
We recall that $3\sigma_+\sigma_-$ is the shift of the powers of $s$ in Eq.~(\ref{eq:reson}).
Since the second relation in Eq.~(\ref{eq:dict}) holds in both descriptions, the combination $\sigma_+12^{3\sigma_+\sigma_-}/\Gamma(1+3\sigma_+\sigma_-)$ has to be unchanged.
A shift of $\sigma_-$ at fixed $\sigma_+$ changes this combination in general, so that the simple shift in Eq.~(\ref{eq:auto}) is not sufficient for $\sigma_+\neq0$.

The first relation for each lateral sum shows that $3\sigma_+\sigma_-$ is shifted by $-\log(b_1b_3)/(\pi i)$ from $\Sc_{0-}$ to $\Sc_{0+}$.
Here we take the branch of $\log(b_1b_3)$ which vanishes at $b_1b_3=1$.
Since $b_1b_3$ is fixed by the unchanged combination through the second relation, the Stokes automorphism is a translation of $3\sigma_+\sigma_-$ at fixed $b_1b_3$.
For $\sigma_+\to0$ it reduces to the shift of $\sigma_-$ in Eq.~(\ref{eq:auto}).
The median resummation $\Sc_{\rm med}f(s;\sigma_+,\sigma_-)$ is defined as in Eq.~(\ref{eq:med}), by making half of this translation before $\Sc_{0+}$ is taken.

For the decaying solutions with $0<\kappa<1$, Eqs.~(\ref{eq:decay}) and (\ref{eq:dict}) give $3\sigma_+\sigma_-=\pm(i/\pi)\log\kappa$ for $\Sc_{0\pm}$.
The value halfway between them is therefore $\sigma_+\sigma_-=0$.
Since $1-b_1b_3=1-\kappa^2\neq0$, the second relation in Eq.~(\ref{eq:dict}) gives $\sigma_+=-(1-\kappa^2)/\sqrt{6\pi}$ at this midpoint, and it follows that $\sigma_-=0$.
The decaying solutions are therefore written as
\begin{equation}
\Sc_{\rm med}f\Big(s;-\frac{1-\kappa^2}{\sqrt{6\pi}},0\Big)=\Sc_{0+}f\big(s;\sigma_+(\kappa),\sigma_-(\kappa)\big),
\label{eq:decmed}
\end{equation}
where $\sigma_\pm(\kappa)$ on the right-hand side are given by Eq.~(\ref{eq:ksigma}).
The transseries on the left-hand side is real and has no mode growing toward the edge, as in the case of the Hastings-McLeod solution, to which Eq.~(\ref{eq:decmed}) reduces for $\kappa=1$.

\subsection{Exact WKB analysis on the Thomas-Fermi background}
\label{sec:graph}

Equation (\ref{eq:b2pm}) was obtained from the asymptotic formulas of PII.
We now explain the origin of its two statements by the exact WKB analysis of the linear problem.
As we show below, the action integral between the two simple turning points gives the factor $e^{-s}$.
The connection formula at a simple turning point gives the values $\pm i$ of $b_2$ up to the assignment of the signs to the two lateral sums, while the double turning point gives the shift of $b_2$ by the mode $\sigma_-$.

We consider the first equation of Eq.~(\ref{eq:Lax}) on the TF series, $w=\sqrt{-z/2}\,\Fs_0(s)$, and rescale the variable as $\xi=\sqrt{-z}\,\zeta$.
At the leading order in $1/s$ we obtain
\begin{equation}
\frac{d\Psi}{d\zeta}=\left[s
\begin{pmatrix}-3\sqrt2\,i\zeta^2&3i\zeta\\-3i\zeta&3\sqrt2\,i\zeta^2\end{pmatrix}
+\frac{1}{\sqrt2}\begin{pmatrix}0&1\\1&0\end{pmatrix}\right]\Psi.
\label{eq:scaled}
\end{equation}
The higher terms of $\Fs_0$ change this equation only at the relative order $1/s^2$.
The coordinate $s\propto1/\hbar$ appears as a large parameter, and the linear problem is in the form to which the WKB analysis is applied.
We use Eq.~(\ref{eq:scaled}) to determine the leading WKB solutions and the Stokes graph.
We note that the leading TF profile alone is not a solution of PII, and the Stokes multipliers are independent of $z$ only on a solution of PII, which is $w=\sqrt{-z/2}\,\Sc_{0\pm}\Fs_0$ in the present case.
Indeed, $b_2$ computed numerically with $w=\sqrt{-z/2}$ alone is not constant and grows in magnitude with $s$, while it is $\pm i$ for $w=\sqrt{-z/2}\,\Sc_{0\pm}\Fs_0$.

The eigenvalues of the leading matrix are $\pm p(\zeta)$ with
\begin{equation}
p(\zeta)^2=9\zeta^2(1-2\zeta^2),
\end{equation}
and the WKB solutions are $\exp\left(\pm s\int_a^\zeta p\,d\zeta'\right)$ times series in $1/s$, with a reference point $a$.
The function $p$ plays the role of the momentum divided by $i$ in the WKB analysis of the Schr\"odinger equation, and the points where it vanishes are called turning points.
There are two simple turning points $\zeta=\pm1/\sqrt2$ and a double turning point $\zeta=0$.
When the reference point is a simple turning point, the integral is
\begin{equation}
\int_{\pm1/\sqrt2}^{\zeta}p\,d\zeta'=-\frac12\left(1-2\zeta^2\right)^{3/2}.
\label{eq:pint}
\end{equation}

We use two properties of this function.
Firstly, $p=3\zeta\sqrt{1-2\zeta^2}$ changes sign at $\zeta=0$, and the integral (\ref{eq:pint}) from either simple turning point to the double turning point is $-1/2$.
The WKB solution decaying toward the double turning point thus gives the factor $e^{-s/2}$ on each side.
Adding the two exponents, we have
\begin{equation}
\int_{-1/\sqrt2}^{1/\sqrt2}|p(\zeta)|\,d\zeta=1,
\end{equation}
so that the tunneling factor between the two simple turning points of the linear problem is $e^{-s}$, the factor in Eq.~(\ref{eq:disc}).
Secondly, for $|\zeta|\to\infty$ Eq.~(\ref{eq:pint}) behaves as $\pm i\left(\sqrt2\,\zeta^3-\frac{3}{2\sqrt2}\zeta\right)+O(1/\zeta)$ and has no constant term.
Since $s\left(\sqrt2\,\zeta^3-\frac{3}{2\sqrt2}\zeta\right)=\frac43\xi^3+z\xi$, the WKB solutions normalized at a simple turning point have the same exponential factors as the solutions $r_j$ normalized at infinity.
The solution $r_j$ decaying along the $j$-th ray in Fig.~\ref{fig:rays} is therefore a constant multiple of the WKB solution decaying along the same ray.
The constants are determined by the eigenvectors of the leading matrix and are given in Appendix~\ref{app:local}.

\begin{figure}[t]
\centering
\includegraphics{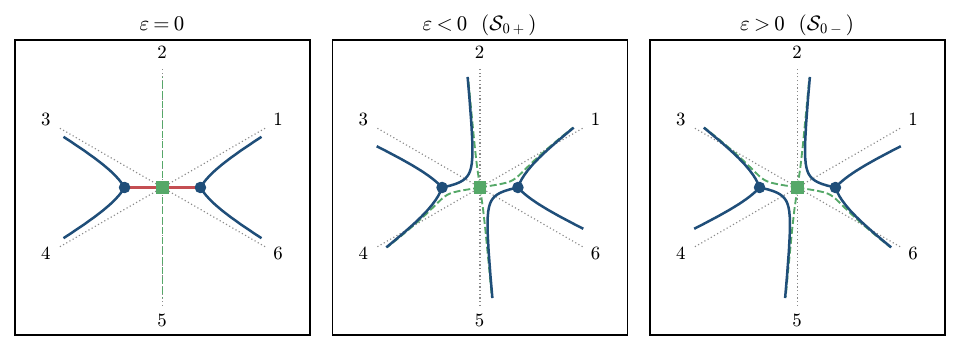}
\caption{Stokes graph of the linear problem (\ref{eq:scaled}) on the TF background in the $\zeta$ plane. The circles are the simple turning points $\zeta=\pm1/\sqrt2$ and the square is the double turning point $\zeta=0$. The solid curves are the Stokes curves from the simple turning points, and the dashed curves are those from the double turning point. The dotted lines are the six rays of Fig.~\ref{fig:rays} for real $s$, with the same numbers. In the left panel $s$ is real and the three turning points are connected by the thick segment. In the center and right panels the degeneracy is resolved by $s\to se^{i\varepsilon}$ with $\varepsilon=\mp0.3$. The rays are then rotated by $-\varepsilon/3$ in the $\zeta$ plane, and the Stokes curves from the simple turning points that formed the thick segment go to infinity along the rotated second and fifth rays.}
\label{fig:stokes}
\end{figure}

As reviewed in Appendix~\ref{app:primer}, the Stokes curves are the curves emanating from the turning points on which $s\int p\,d\zeta$ is real, and the coefficients of the WKB solutions change when they are crossed.
Since $p$ is real on the segment between the simple turning points, the three turning points are connected by Stokes curves as shown in the left panel of Fig.~\ref{fig:stokes}.
Such a Stokes graph is called degenerate.
In this case the integrand of the Borel sum of a WKB solution may have singularities on the integration contour.
For the TF series such singularities give the difference between the two lateral Borel sums in Eq.~(\ref{eq:disc}).
The degeneracy is resolved by giving a small phase to the large parameter, $s\to s\,e^{i\varepsilon}$.
The two signs of $\varepsilon$ correspond to the two lateral Borel sums.
Since the Borel integral of a series in $1/s$ is taken along the direction of $1/s$, the case $\varepsilon<0$ corresponds to the contour above the singularities, namely to $\Sc_{0+}$.
Here the Borel sums of the WKB solutions and of the TF series $\Fs_0$ are taken in the same direction.

For $\varepsilon<0$ a Stokes curve from $\zeta=-1/\sqrt2$ goes to infinity along the second ray rotated by $-\varepsilon/3$, as shown in the center panel of Fig.~\ref{fig:stokes}.
The solutions $r_1$ and $r_3$ are defined on the two sides of this curve and are exponentially larger than $r_2$ on it.
We call $r_1$ and $r_3$ dominant and $r_2$ subdominant on this curve.
According to the connection formula for a simple turning point in Appendix~\ref{app:primer}, the dominant solution changes by $\pm i$ times the subdominant one when the Stokes curve is crossed, with both solutions normalized at the turning point.
With the normalization constants in Appendix~\ref{app:local}, this means $r_3=r_1\pm i\,r_2$ in Eq.~(\ref{eq:bj}) and thus $b_2=\pm i$ at the leading order in $1/s$.
Since the Stokes multipliers on the solution $\sqrt{-z/2}\,\Sc_{0\pm}\Fs_0$ of PII are independent of $z$ and thus of $s$, this value has no correction in $1/s$.
For $\varepsilon>0$ the curve along the second ray emanates from the other turning point $\zeta=1/\sqrt2$, and the sign is reversed.
The WKB analysis thus gives the magnitude of $b_2$ in the first statement of Eq.~(\ref{eq:b2pm}) and the change of its sign between the two resolutions.
The sign for each lateral sum is determined in Appendix~\ref{app:sigma0} and agrees with the numerical result in Sec.~\ref{sec:dictsec}.

The second statement, the shift of $b_2$ by the mode $\sigma_-e^{-s}/\sqrt{s}$, is obtained by a local analysis at the double turning point, which is given in Appendix~\ref{app:local}.
Near $\zeta=0$ the linear problem is solved by Gaussian functions.
For $\sigma_-=0$ they do not mix with each other, and the Stokes curves from the double turning point give no jump at the leading order.
At the first order in $\sigma_-$ the change of $b_2$ is given by a Gaussian integral.
The exponentially small factor $e^{-s}$ of the mode is canceled by the ratio $e^{s}$ of the factors $e^{\pm s/2}$ of the two WKB solutions, which come from the value of Eq.~(\ref{eq:pint}) at $\zeta=0$.
The result is the shift of $b_2$ by $-\sqrt{6\pi}\,\sigma_-$, in agreement with Eq.~(\ref{eq:b2pm}).

\subsection{Transseries representation and the quantization condition}
\label{sec:exact}

We now state the result of this section in the form used in the following sections.
For the decaying solution (\ref{eq:k}) with the tail amplitude $\kappa$, the wave function inside the cloud is represented in the TF limit as
\begin{equation}
\psi(x)=\sqrt{\frac{\mu-Fx}{g}}\;\Sc_{\rm med}f\Big(s;-\frac{1-\kappa^2}{\sqrt{6\pi}},0\Big)=\sqrt{\frac{\mu-Fx}{g}}\;\Sc_{0+}f\big(s;\sigma_+(\kappa),\sigma_-(\kappa)\big).
\label{eq:exact}
\end{equation}
Here the transseries $f(s;\sigma_+,\sigma_-)$ and its lateral Borel sum are those defined in Sec.~\ref{sec:trans}.
In the first expression $\Sc_{\rm med}$ is the median resummation defined in Sec.~\ref{sec:dictsec}, which removes the ambiguity of the Borel sum.
The transseries in this expression is real and contains only the mode growing toward the center.
In the second expression $\sigma_\pm(\kappa)$ are given by Eq.~(\ref{eq:ksigma}), and for $\kappa\to1$ they are $\sigma_+\simeq-2(1-\kappa)/\sqrt{6\pi}$ and $\sigma_-\to i/\sqrt{6\pi}$.
This representation has no free parameter other than $\kappa$, and the Hastings-McLeod solution is the case $\sigma_+=0$.

We use Eq.~(\ref{eq:exact}) in the limit $S\to\infty$ with the number of nodes fixed, where $\kappa\to1$ simultaneously.
For fixed $\kappa<1$ the solution oscillates for $s\to\infty$ and is not close to the TF profile.

For the first transseries in Eq.~(\ref{eq:exact}) the amplitude of the growing mode is $\tau_+(s)=\sigma_+e^{s}/\sqrt{s}$ as in Eq.~(\ref{eq:tau}).
For the states with solitons this amplitude is not small near the trap center, and the series in powers of $\tau_+$ need not converge there even at the leading order in $1/s$, as we show in Sec.~\ref{sec:soliton}.
At each order in $1/s$ we therefore sum the series near $\tau_+=0$ and continue the result analytically in $\tau_+$.
The convergence of the sum over all the sectors is not proved here, and Eq.~(\ref{eq:exact}) is understood in this sense.
For $n\geq3$ the higher orders of the resulting expansion in $1/s$ are no longer suppressed by powers of $1/S$ near the center, as discussed in Sec.~\ref{sec:soliton}.

Imposing the condition at the center (\ref{eq:center}) on the decaying solution (\ref{eq:exact}) gives the quantization condition.
In the first expression in Eq.~(\ref{eq:exact}) this amounts to determining $\kappa$ for a given $S$, where the root is selected by the number of nodes.
In the description by $\Sc_{0+}$, the decay outside the cloud fixes $\sigma_-$ as a function of $\sigma_+$ through Eq.~(\ref{eq:ksigma}), and the condition at the center then fixes $\sigma_+$ as a function of $S$.
In either case Eq.~(\ref{eq:quantf}) gives $\mu(N)$.
This is the analog of the exact quantization condition in quantum mechanics, where the energy levels are determined by the connection formulas of the WKB solutions \cite{Delabaere:1999,Sueishi:2020rug}.

Since $\sigma_-$ stays finite for $\kappa\to1$ in the description by $\Sc_{0+}$, we first neglect this mode, whose amplitude $\tau_-(S)$ is of the order $e^{-S}/\sqrt{S}$.
On the other hand, $\sigma_+$ vanishes for $\kappa\to1$, but $\tau_+(S)$ contains the factor $e^{S}$ and need not be small.
For $n\leq2$ the condition at the center then determines $\tau_+(S)$ order by order in $1/S$, with half-integer powers for $n=2$.

For $3\leq n\leq5$ we determine the coefficient of $\eta^2$ in $\mu_n/\mu_{\rm TF}$ numerically, where $\eta$ is the expansion parameter defined in Eq.~(\ref{eq:eta}).
The numerical results for $n=4$ also suggest half-integer powers of $\eta$.

For the ground state and the one-soliton state we next consider the effect of the mode $\sigma_-$ in the lateral sums.
In Eq.~(\ref{eq:exact}) it is only in the median resummation that the decaying solution has $\sigma_-=0$.
The Stokes multiplier $b_2$ vanishes for the decaying solution, while the two lateral sums with $\sigma_-=0$ give complex solutions with $b_2=\pm i$ according to Eq.~(\ref{eq:b2gen}).
In Secs.~\ref{sec:ground} and \ref{sec:soliton} we use this difference to obtain the large-order behavior and the corrections of the orders $e^{-S}$ and $e^{-2S}$.
We test Eq.~(\ref{eq:exact}) by comparing these corrections to the chemical potential with the numerical results.
The exact WKB analysis in Sec.~\ref{sec:graph} shows that the ambiguity $e^{-s}$ is the tunneling factor of the linear problem, and that the Stokes constant comes from the connection formula at a simple turning point and a Gaussian integral at the double turning point.

\section{Ground state}
\label{sec:ground}

In this section we solve the quantization condition for the ground state.
We recall that the coordinate $s$ increases from zero at the edge to $S$ at the center.
At fixed $N$ the parameter $\eta$ is known from Eq.~(\ref{eq:eta}), while $S$ depends on the chemical potential to be determined.
We first determine the amplitude $f(S)$ at the center as a function of $S$, and then use Eq.~(\ref{eq:quantf}) with $S=\eta^{-1}(\mu/\mu_{\rm TF})^{3/2}$ to obtain the chemical potential at fixed $N$ as a series in $\eta$.
We also obtain the large-order behavior of these series and the exponentially small corrections.

\subsection{Expansion of the chemical potential in $\hbar$}

To obtain the power series in $1/S$, we neglect the mode $\sigma_-$, whose amplitude at the center is exponentially small, and consider the transseries with the mode $\sigma_+$ only,
\begin{equation}
f(s)=\sum_{j\geq0}\sigma_+^j\,e^{js}s^{-j/2}\Fs_j(s),
\label{eq:oneparam}
\end{equation}
where $\Fs_j$ are series in $1/s$ with rational coefficients determined by Eq.~(\ref{eq:feq}).
The first two series $\Fs_0$ and $\Fs_1$ are given in Eqs.~(\ref{eq:F0}) and (\ref{eq:trans}), respectively, and $\Fs_2(s)=\frac12+O(s^{-1})$.
According to Eq.~(\ref{eq:tau}) the factor multiplying $\Fs_j(s)$ is $\tau_+(s)^j$ with $\tau_+(s)=\sigma_+e^{s}/\sqrt{s}$.
The effect of the mode $\sigma_-$ is discussed in Secs.~\ref{sec:largeorder} and \ref{sec:twoinst}.

For the ground state the condition (\ref{eq:center}) is $f'(S)+f(S)/(3S)=0$, and in substituting Eq.~(\ref{eq:oneparam}) into it we differentiate at fixed $\sigma_+$, so that $\tau_+'(s)=(1-1/(2s))\tau_+(s)$.
At the leading order we have $f(S)\simeq1$ and $f'(S)\simeq\tau_+(S)$.
Solving the condition order by order, we obtain $\tau_+(S)=-\frac{1}{3S}-\frac{19}{216S^2}-\cdots$.
Since the amplitude $\tau_+$ is of the order $1/S$ at the center, the $j$-th instanton sector contributes from the order $S^{-j}$, and only the sectors with $j\leq k$ are needed for the coefficient of $S^{-k}$.
The boundary condition at the center thus converts all the instanton sectors of the mode $e^{s}$ into a power series in $1/S\propto\hbar$.

In the median resummation, Eqs.~(\ref{eq:tau}) and (\ref{eq:exact}) give $1-\kappa^2=-\sqrt{6\pi S}\,e^{-S}\tau_+(S)$, and since $\kappa\to1$ the amplitude $\kappa$ of the tail of the ground state is
\begin{equation}
1-\kappa=\frac{\sqrt{6\pi}}{6}\,\frac{e^{-S}}{\sqrt{S}}\left[1+\frac{19}{72S}+O(S^{-2})\right].
\label{eq:k0}
\end{equation}
The tail amplitude differs from its Hastings-McLeod value by an amount exponentially small in the size of the cloud, and the numerical result for $1-\kappa$ at $S\simeq19$ differs from Eq.~(\ref{eq:k0}) by about $0.3\%$.
The amplitude at the center relative to the TF value is
\begin{equation}
f(S)=\sum_{k\geq0}c_kS^{-k}=1-\frac{1}{3S}-\frac{2}{9S^2}-\frac{71}{216S^3}-\frac{161}{216S^4}-\frac{24325}{10368S^5}-\cdots.
\label{eq:fS}
\end{equation}

Equation (\ref{eq:quantf}) gives $(\mu_{\rm TF}/\mu)^2=1-(f(S)^2-1)^2$.
Substituting $1/S=\eta\,(\mu_{\rm TF}/\mu)^{3/2}$ from Eq.~(\ref{eq:S}) and solving it for $\mu$ order by order, we obtain
\begin{equation}
\frac{\mu_{n=0}}{\mu_{\rm TF}}=1+\frac{2}{9}\eta^2+\frac{2}{9}\eta^3+\frac{26}{81}\eta^4+\frac{247}{324}\eta^5+\frac{3799}{1458}\eta^6+\cdots.
\label{eq:mu0series}
\end{equation}
This is the $\hbar$ expansion of the chemical potential of the ground state at fixed $g$ and $N$.
The coefficients are rational numbers, and we computed them up to the 150th order.
The first correction is $\mu-\mu_{\rm TF}=F\hbar^2/(8mgN)$.
It comes from the cusp of the TF profile at the center, which is smoothed by the kinetic term over the healing length, while the gradient correction $-1/(9s^2)$ changes $f(S)$ only at the order $1/S^2$ and contributes from the order $\hbar^3$.

\subsection{Large-order behavior}
\label{sec:largeorder}

To obtain the large-order behavior of the series (\ref{eq:fS}), we consider the difference between its two lateral Borel sums $\Sc_{0\pm}f(S)$.
This series was obtained above by imposing the condition at the center on the transseries (\ref{eq:oneparam}).
Since $\sigma_-=0$ in Eq.~(\ref{eq:oneparam}), its two lateral sums have $b_2=\pm i$ for any $\sigma_+$ according to Eq.~(\ref{eq:b2gen}).
As discussed in Appendix~\ref{app:two}, we assume that the result is the same whether the condition at the center is imposed before or after the lateral Borel summation.
Then $\Sc_{0\pm}f(S)$ are the values at the center of the solutions with $b_2=\pm i$ satisfying the condition at the center.

In Eq.~(\ref{eq:auto}) the same solution was expressed by the two lateral sums.
Here we express the two different solutions by the same lateral sum $\Sc_{0+}$ and denote by $\delta$ the change from $b_2=-i$ to $b_2=i$ at fixed $S$.
Since $\sigma_+$ is exponentially small, Eq.~(\ref{eq:b2gen}) for $\Sc_{0+}$ reduces to $b_2=i-\sqrt{6\pi}\,\sigma_-$ at the leading order.
The change of $b_2$ by $2i$ then gives $\delta\sigma_-=-2i/\sqrt{6\pi}$ and thus $\delta\tau_-(S)=-2i\,e^{-S}/\sqrt{6\pi S}$.

To keep the condition at the center, $\tau_+(S)$ has to change as well.
Near the center, where we measure the distance by $S-s$, the mode $\sigma_+$ behaves as $\tau_+(S)\,e^{-(S-s)}$ while the mode $\sigma_-$ behaves as $\tau_-(S)\,e^{S-s}$.
The derivative with respect to $s$ thus gives the factor $+1$ for the former and $-1$ for the latter at the leading order.
The condition $\delta f'(S)+\delta f(S)/(3S)=0$ then gives $\delta\tau_+(S)=\delta\tau_-(S)$ at this order.
The two changes cancel in the derivative and add in $f(S)$, so that $\delta f(S)=2\,\delta\tau_-(S)$.
We thus obtain
\begin{equation}
\Sc_{0+}f(S)-\Sc_{0-}f(S)=-\frac{4i}{\sqrt{6\pi}}\,\frac{e^{-S}}{\sqrt{S}}\left(1+\frac{43}{72S}+O(S^{-2})\right),
\label{eq:discfS}
\end{equation}
which is twice Eq.~(\ref{eq:disc}) at the leading order.
The correction $43/(72S)$ is derived in Appendix~\ref{app:amp}.

We now obtain the large-order behavior of the coefficients $c_k$ in Eq.~(\ref{eq:fS}) from this difference.
According to Eqs.~(\ref{eq:appgrow}) and (\ref{eq:appdisc}), a difference of the two lateral sums of the form $2\pi i\,C\,S^{\nu}e^{-S}$ corresponds to the growth $C\,\Gamma(k+\nu)$ of the coefficients.
The leading term of Eq.~(\ref{eq:discfS}) gives $\nu=-\frac12$ and $2\pi C=-4/\sqrt{6\pi}$.
The additional factor $1/S$ in the next term gives a contribution proportional to $\Gamma(k-\frac32)$.
Assuming that the singularity at $t=1$ in the Borel plane alone determines the large-order behavior, we obtain
\begin{equation}
c_k\simeq-\frac{1}{\pi}\sqrt{\frac{2}{3\pi}}\;\Gamma\!\left(k-\tfrac12\right)\left[1+\frac{43/72}{k-\frac32}+\cdots\right].
\label{eq:lock}
\end{equation}

\begin{figure}[t]
\centering
\includegraphics{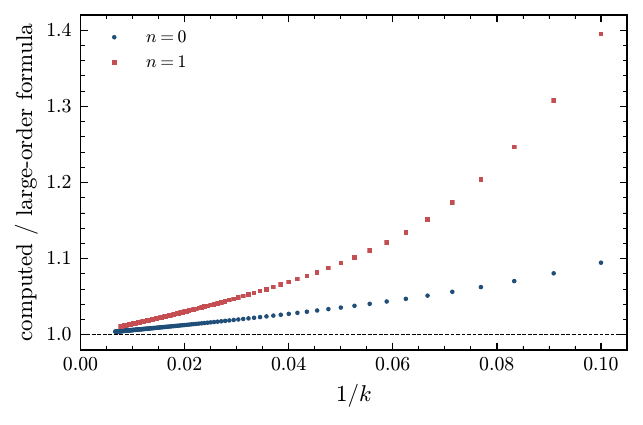}
\caption{Ratio of the computed coefficients to the large-order formulas as a function of $1/k$. The circles are the coefficients $c_k$ of the amplitude $f(S)$ at the center of the ground state in Eq.~(\ref{eq:fS}), divided by Eq.~(\ref{eq:lock}) without the correction in the bracket, for $10\leq k\leq150$. The squares are the coefficients $e_k$ of the slope $2|f'(S)|$ at the center of the one-soliton state in Eq.~(\ref{eq:fprimeS}), divided by Eq.~(\ref{eq:loek}) derived in Sec.~\ref{sec:soliton}, for $10\leq k\leq130$. Both ratios approach $1$ for $1/k\to0$.}
\label{fig:largeorder}
\end{figure}

Richardson extrapolation of the computed coefficients gives $-0.146632\cdots$ for the prefactor, in agreement with Eq.~(\ref{eq:lock}) to 19 digits.
The prefactor is the same as in Eq.~(\ref{eq:lophi}), since the factor $2$ in Eq.~(\ref{eq:discfS}) compensates the factor $1/2$ from the even powers in Eq.~(\ref{eq:F0}).
The ratio of $c_k$ to the leading term of Eq.~(\ref{eq:lock}) is shown in Fig.~\ref{fig:largeorder}.

We next consider the chemical potential at fixed $N$.
As noted below Eq.~(\ref{eq:quantf}), $\mu$ is stationary at $f(S)=1$, and with $f(S)\simeq1-1/(3S)$ the change of $\mu/\mu_{\rm TF}\simeq1+\frac12(f(S)^2-1)^2$ is $-4/(3S)$ times that of $f(S)$ at the leading order.
Since $S=1/\eta+O(\eta)$ from Eqs.~(\ref{eq:S}) and (\ref{eq:mu0series}), the difference of the two lateral sums of the series (\ref{eq:mu0series}) is proportional to $\eta^{3/2}e^{-1/\eta}$, which corresponds to $\nu=-\frac32$.
For the coefficients $d_k$ of $\eta^k$ we thus find
\begin{equation}
d_k\simeq\frac{8}{3\pi\sqrt{6\pi}}\;\Gamma\!\left(k-\tfrac32\right)=0.195510\;\Gamma\!\left(k-\tfrac32\right),
\end{equation}
and the coefficients up to the 150th order give $0.1955096949251313038$, in agreement with the prediction to 19 digits.
The factorial growth means that the $\hbar$ expansion of $\mu(N)$ is divergent, and since the coefficients at large orders have the same sign, its Borel sum has the same kind of ambiguity.
The Stokes constant, together with the factor $2$ from the boundary condition, governs the large-order behavior of this physical quantity.

\subsection{Exponentially small corrections}
\label{sec:twoinst}

We next compare each lateral sum with the decaying solution, which is given by Eq.~(\ref{eq:exact}) and has $b_2=0$.
As in Sec.~\ref{sec:largeorder}, we vary $b_2$ at fixed $S$ and adjust $\sigma_+$ to keep the condition (\ref{eq:center}) at the center.
The change of $\tau_-(S)$ from its value at $b_2=0$ is $-b_2\,e^{-S}/\sqrt{6\pi S}$ at the leading order.
Since this is small even for $b_2=\pm i$, we expand $f(S)$ in powers of $b_2$ around zero and assume that the expansion holds up to $b_2=\pm i$.
We also assume that each power of $b_2$ brings a factor $e^{-S}$ up to powers of $S$ and $\log S$, as discussed in Appendix~\ref{app:two}.

The expansion coefficients are real, since $f(S)$ is real for real $b_2$.
Evaluating this expansion at $b_2=\pm i$, we obtain the two lateral Borel sums of the series (\ref{eq:fS}),
\begin{gather}
\Sc_{0\pm}f(S)=\left[f(S)\pm i\,\frac{\partial f(S)}{\partial b_2}-\frac12\frac{\partial^2f(S)}{\partial b_2^2}+\cdots\right]_{b_2=0},\nonumber\\
f(S)\big|_{\rm exact}-\mathrm{Re}\,\Sc_{0\pm}f(S)=\frac12\frac{\partial^2f(S)}{\partial b_2^2}\bigg|_{b_2=0}+\cdots.
\label{eq:rule}
\end{gather}
The linear term is purely imaginary, while the quadratic term gives the leading real correction of the order $e^{-2S}$, which we call the two-instanton correction.
With the coefficient derived in Appendix~\ref{app:amp}, we obtain
\begin{align}
f(S)\big|_{\rm exact}=\ &\Sc_{0\pm}f(S)\pm\frac{2i}{\sqrt{6\pi}}\frac{e^{-S}}{\sqrt{S}}\left(1+O(S^{-1})\right)\nonumber\\
&-\frac{e^{-2S}}{3\pi S}\left[\log(12S)+\gamma_E+1\right]\left(1+O\!\left(\frac{\log S}{S}\right)\right)+O(e^{-3S}),
\label{eq:twoinst}
\end{align}
where $\gamma_E$ is the Euler constant.
The second term is minus one half of the difference (\ref{eq:discfS}) for $\Sc_{0+}$ and plus one half for $\Sc_{0-}$, since the two lateral sums are complex conjugate to each other.
In the third term, $\log S$ comes from the expansion of the resonant factor $S^{3\sigma_+\sigma_-}$ of $\tau_-(S)$ in Eq.~(\ref{eq:reson}), the constant $\gamma_E+\log12$ from the relation (\ref{eq:dict}), and the remaining constant $1$ from the second-order response to the mode $\sigma_-$ at the center.

\begin{figure}[t]
\centering
\includegraphics{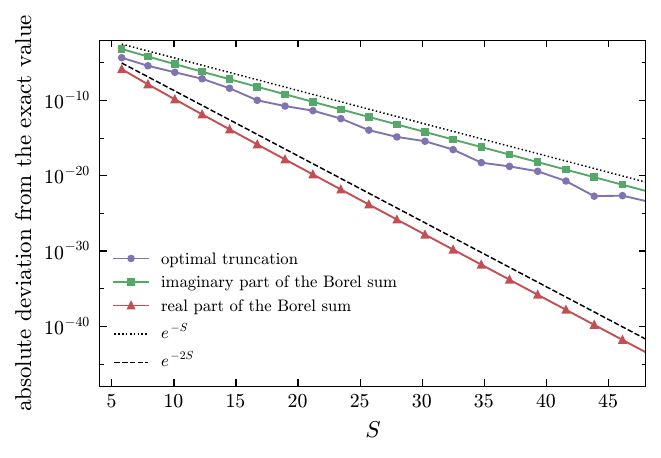}
\caption{Absolute values of the deviations from the exact value of the amplitude at the center $f(S)$ of the ground state. The error of the optimal truncation of the series (\ref{eq:fS}) and the imaginary part of its lateral Borel sum are of the order $e^{-S}$, while the real part of the Borel sum differs from the exact value only by the order $e^{-2S}$.}
\label{fig:borel}
\end{figure}

\begin{table}[t]
\centering
\begin{tabular}{llccc}
\toprule
Ground state & $S$ & $14.5$ & $25.7$ & $43.8$\\
\midrule
 & $f(S)$, Eq.~(\ref{eq:twoinst}) & $1.103$ & $1.052$ & $1.029$\\
 & $\mu/\mu_{\rm TF}$, Eq.~(\ref{eq:munp0}) & $1.082$ & $1.053$ & $1.034$\\
\midrule
One soliton & $S$ & $14.4$ & $26.1$ & $44.8$\\
\midrule
 & $2|f'(S)|$, Eq.~(\ref{eq:twoinst1}) & $1.182$ & $1.082$ & $1.044$\\
 & $\mu/\mu_{\rm TF}$, Eq.~(\ref{eq:munp1}) & $1.203$ & $1.101$ & $1.056$\\
\bottomrule
\end{tabular}
\caption{Ratios of the numerical corrections of the order $e^{-2S}$ to the predictions. The numerical correction is the exact value minus the real part of the lateral Borel sum, at fixed $S$ for $f(S)$ and $2|f'(S)|$ and at fixed $N$ for $\mu/\mu_{\rm TF}$. The predictions are the leading terms, namely the third term of Eq.~(\ref{eq:twoinst}) and the right-hand sides of Eqs.~(\ref{eq:munp0}), (\ref{eq:twoinst1}) and (\ref{eq:munp1}) with the factors $1+O(\log S/S)$ and $1+O(1/S)$ replaced by $1$. The ratios approach $1$ for large $S$. The solutions have $1-\kappa=10^{-7}$, $10^{-12}$, $10^{-20}$ for the ground state and $10^{-5}$, $10^{-10}$, $10^{-18}$ for the one-soliton state.}
\label{tab:two}
\end{table}

We tested Eq.~(\ref{eq:twoinst}) numerically by computing the lateral Borel sums $\Sc_{0\pm}f(S)$ of the series (\ref{eq:fS}) with 150 terms by the Borel-Pad\'e method and comparing them with the exact solution obtained with more than 60 digits.
The results are shown in Fig.~\ref{fig:borel}.
The magnitude of the imaginary part of the lateral Borel sum agrees with that of the second term of Eq.~(\ref{eq:twoinst}).
The exact value minus the real part of the lateral sum is of the order $e^{-2S}$, and its ratio to the third term approaches $1$ for large $S$ as shown in Table~\ref{tab:two}.
When the coefficient of $\log S$ is fixed, the constant in the bracket extracted from the numerical results by the fits described in Appendix~\ref{app:num} is $4.06(4)$, while $\log12+\gamma_E+1=4.062$.
For comparison, the error of the optimal truncation of the series (\ref{eq:fS}) is of the order $e^{-S}$.
Even for $S\simeq3.8$, far from the TF limit and outside the range of Fig.~\ref{fig:borel}, the real part of the Borel sum differs from the exact solution only by $1.5\times10^{-4}$.
The transseries with the parameters fixed by the Stokes multipliers thus reproduces the exact solution up to this order.

We now consider the chemical potential of the decaying solution at fixed $N$, namely at fixed $\eta$.
The solutions with $b_2\neq0$ are not normalizable, and for them we define $\mu/\mu_{\rm TF}$ by Eq.~(\ref{eq:quantf}) with $S=\eta^{-1}(\mu/\mu_{\rm TF})^{3/2}$, keeping $\eta$ at the value for the decaying solution.

As in Sec.~\ref{sec:largeorder}, the term linear in the change of $f(S)$ is suppressed by $1/S$.
The leading real correction to $\mu/\mu_{\rm TF}\simeq1+\frac12(f(S)^2-1)^2$ therefore comes from twice the square of the first-order change of $f(S)$.
This change is purely imaginary as seen in Eq.~(\ref{eq:twoinst}), so that its square is negative and the real part of the lateral sum is lower than the exact value.
The change of $S$ at fixed $\eta$ contributes only at a higher order in $1/S$ for the ground state.
As shown in Appendix~\ref{app:mu}, we find
\begin{equation}
\frac{\mu_{n=0}}{\mu_{\rm TF}}-\mathrm{Re}\,\Sc_{0\pm}\Big[\sum_{k\geq0}d_k\eta^k\Big]=\frac{4}{3\pi}\,\frac{e^{-2S}}{S}\left(1+O\!\left(\frac{\log S}{S}\right)\right),
\label{eq:munp0}
\end{equation}
where the series is Eq.~(\ref{eq:mu0series}) and $S$ is evaluated with the exact $\mu$.
We confirmed this result by the Borel-Pad\'e sum of the series with 150 terms, as shown in Table~\ref{tab:two}.

\section{Dark-soliton states}
\label{sec:soliton}

In this section we study the excited states.
We show that the dark soliton is the sum of the instanton sectors and obtain the expansion of the chemical potential.

\subsection{One soliton}

For the first excited state the wave function vanishes at the center.
To reduce $f(S)$ from its TF value $1$ to zero, the amplitude $\tau_+(S)=\sigma_+e^{S}/\sqrt{S}$ of the growing mode has to be of the order $1$.
Since the transseries (\ref{eq:oneparam}) is a double series in $\tau_+$ and $1/s$, all powers of $\tau_+$ then contribute already at the leading order in $1/s$.
At each order in $1/s$ we sum the contributions from all powers of $\tau_+$ and obtain
\begin{equation}
f=\sum_{k\geq0}s^{-k}\,\Phi_k(\tau_+),\qquad \Phi_0(\tau)=\frac{1+\tau/2}{1-\tau/2}.
\label{eq:Phi}
\end{equation}
Here $\tau$ denotes the argument of the functions $\Phi_k$.
In particular, $\Phi_0$ is obtained by retaining only the leading term of each series $\Fs_j$ in Eq.~(\ref{eq:oneparam}), multiplying it by $\tau_+^j$ and summing over all $j$, including $j=0$.
Since $d\tau_+/ds\simeq\tau_+$ at the leading order, Eq.~(\ref{eq:feq}) gives
\begin{equation}
2\left(\tau\frac{d}{d\tau}\right)^2\Phi_0=\Phi_0^3-\Phi_0.
\label{eq:Phi0eq}
\end{equation}
Integrating once with $\Phi_0=1+\tau+\cdots$ near $\tau=0$, we obtain $\tau\,d\Phi_0/d\tau=(\Phi_0^2-1)/2$, which gives the rational function in Eq.~(\ref{eq:Phi}).
Although the series converges only for $|\tau|<2$, this function gives its analytic continuation along the whole negative real axis.

The condition $f(S)=0$ then gives $\Phi_0(\tau_+(S))=0$ at the leading order, and hence $\tau_+(S)=-2$.
Near the center the amplitude is $\tau_+(s)\simeq-2e^{-(S-s)}$ at the leading order in $1/S$, and the leading term of Eq.~(\ref{eq:Phi}) is
\begin{equation}
\Phi_0=\tanh\frac{S-s}{2},
\label{eq:tanh}
\end{equation}
which is the dark soliton at the center.
Indeed, near the center we have $S-s\simeq2\sqrt{m\mu}\,x/\hbar$, and this is the familiar profile $\tanh(\sqrt{m\mu}\,x/\hbar)$ of a dark soliton in a uniform condensate with the density $\mu/g$ \cite{Frantzeskakis:2010}.
The sum over the instanton sectors of the mode $e^{s}$ thus gives the soliton, and in this sense the dark soliton is a non-perturbative object of the TF expansion.

A sum over the sectors of this type was introduced for general nonlinear differential equations in Ref.~\cite{Costin:2001}, where it determines the singularities of the solutions, and it was used for an equation of hydrodynamics in Ref.~\cite{Basar:2015}.
The function $\Phi_0(\tau_+)$ agrees with the rational function in the asymptotics of PII close to the Hastings-McLeod solution obtained in Ref.~\cite{Bothner:2015}.
Here it arises from the sum over the instanton sectors, and together with the condition at the center and Eq.~(\ref{eq:quantf}) it determines the chemical potential.
We find that the higher terms are also rational functions,
\begin{equation}
\Phi_k(\tau)=\frac{P_k(\tau)}{(1-\tau/2)^{k+1}},\qquad P_1=\frac{17}{72}\tau+\frac13\tau^2-\frac{1}{48}\tau^3,
\label{eq:rational}
\end{equation}
where $P_k$ is a polynomial of degree $2k+1$, as we have checked for $k\leq59$.

The condition $f(S)=0$ is solved order by order in $1/S$ around $\tau_+(S)=-2$.
We find $\tau_+(S)=-2-\frac{37}{36S}-\cdots$, and Eqs.~(\ref{eq:tau}) and (\ref{eq:exact}) give the amplitude of the tail as
\begin{equation}
1-\kappa=\sqrt{6\pi}\,\sqrt{S}\,e^{-S}\left[1+\frac{37}{72S}+O(S^{-2})\right],
\label{eq:k1}
\end{equation}
which agrees with the numerical solution for $S\simeq24$ within $0.4\%$.

Equation (\ref{eq:quantf}) reads $\mu_{\rm TF}/\mu=2|f'(S)|$ for odd states.
The soliton (\ref{eq:tanh}) has $f'(S)=-\frac12$, so that $\mu=\mu_{\rm TF}$ at the leading order although the density vanishes at the center.
Including the corrections in $1/S$, we obtain
\begin{gather}
2|f'(S)|=\sum_{k\geq0}e_kS^{-k}=1-\frac{4}{3S}-\frac{10}{9S^2}-\frac{67}{27S^3}-\frac{1231}{162S^4}-\cdots,
\label{eq:fprimeS}\\
\frac{\mu_{n=1}}{\mu_{\rm TF}}=1+\frac43\eta+\frac29\eta^2+\frac{7}{27}\eta^3+\frac{95}{162}\eta^4+\frac{2537}{1296}\eta^5+\cdots.
\label{eq:mu1series}
\end{gather}
We computed the coefficients in Eqs.~(\ref{eq:fprimeS}) and (\ref{eq:mu1series}) up to the 130th order by expressing the slope $df/ds$ as a function of $f$ and $s$ and setting $f=0$ at the center, as described in Appendix~\ref{app:num}.
This procedure is formally equivalent to summing the sectors at each order in $1/s$ and does not rely on the form (\ref{eq:rational}).

The term linear in $\eta$ is $\mu-\mu_{\rm TF}=F\hbar/\sqrt{m\mu_{\rm TF}}$.
It is equal to $\partial E_s/\partial N$ with $\mu=\mu_{\rm TF}(N)$, namely the change of the soliton energy with the particle number, and it is of the first order in $\hbar$.
Here $E_s=\frac43\hbar\sqrt{g/m}\,(\mu/g)^{3/2}$ is the energy of this soliton measured from the uniform condensate \cite{Frantzeskakis:2010}, which is the change of $E-\mu N$ at fixed $\mu$.

For the large-order behavior we again consider the change due to the mode $\sigma_-$ at fixed $S$.
For the ground state we needed the change of $f(S)$, while here we need the change of the slope with the node kept at the center.
We use the two solutions of the equation linearized around the soliton $\Phi_0=\tanh\frac{S-s}{2}$.
One is the translation of the soliton, $-d\Phi_0/ds$, which is $\frac12$ at the center and behaves as $2e^{-(S-s)}$ for $1\ll S-s\ll S$.
The other is chosen to vanish at the center by adding a multiple of the translation and is normalized to behave as $e^{S-s}$ in the same region.
The deformation due to the mode $\sigma_-$ with the node kept at the center is thus given by this solution multiplied by $\tau_-(S)\simeq\sigma_-e^{-S}/\sqrt{S}$.

At the leading order in $1/S$ the linearized equation has no first derivative, so that the Wronskian of the two solutions with respect to $S-s$ is constant.
It is $4$ for $1\ll S-s\ll S$, and at the center it is $\frac12$ times the slope of the second solution.
The slope is therefore $8$, and $-2f'(S)$, which is equal to $2|f'(S)|$ for the real one-soliton solution, changes by $16\tau_-(S)$.
In place of the factor $2$ for the ground state in Sec.~\ref{sec:largeorder} we thus have $16$, and obtain
\begin{equation}
e_k\simeq-\frac{16}{\pi\sqrt{6\pi}}\;\Gamma\!\left(k-\tfrac12\right),
\label{eq:loek}
\end{equation}
where the prefactor is 8 times that of $c_k$ in Eq.~(\ref{eq:lock}).
Richardson extrapolation of the computed coefficients up to the 130th order gives $-1.17305816955079$, in agreement with the prediction $-16/(\pi\sqrt{6\pi})$ to 15 digits.
The ratio of $e_k$ to Eq.~(\ref{eq:loek}) is shown in Fig.~\ref{fig:largeorder}.

For the coefficients $d_k$ of $\eta^k$ in the chemical potential (\ref{eq:mu1series}) of the one-soliton state the prediction is
\begin{equation}
d_k\simeq\frac{16\,e^{-2}}{\pi\sqrt{6\pi}}\;\Gamma\!\left(k-\tfrac12\right)=0.15875616\;\Gamma\!\left(k-\tfrac12\right),
\label{eq:lod1}
\end{equation}
and the coefficients up to the 130th order agree with it to 16 digits.
The sign is opposite to that in Eq.~(\ref{eq:loek}) since $\mu/\mu_{\rm TF}$ is the inverse of $2|f'(S)|$.
The factor $e^{-2}$ appears since the term linear in $\eta$ increases $S$ by $2$ as $S=\eta^{-1}(\mu/\mu_{\rm TF})^{3/2}=\eta^{-1}+2+O(\eta)$.
The same Stokes constant thus governs both states, and the different prefactors in Eqs.~(\ref{eq:lock}) and (\ref{eq:loek}) come from the boundary conditions at the center.
For the chemical potential, we also have to take into account the stationarity of Eq.~(\ref{eq:quantf}) at $f=1$ for the ground state and the shift of $S$ by $2$ for the one-soliton state.

The exponentially small corrections are obtained in the same manner as in Sec.~\ref{sec:twoinst}, under the same assumptions, and are derived in Appendix~\ref{app:two}.
We first consider the correction to $2|f'(S)|$ at fixed $S$, or equivalently at fixed $\mu$.
The imaginary part of the lateral Borel sum is canceled by the term of the first order in $\sigma_-$.
In this case the product $\sigma_+\sigma_-$ is larger than that of the ground state by a factor of the order $S$, and the two-instanton correction is
\begin{equation}
2|f'(S)|\Big|_{\rm exact}-\mathrm{Re}\,\Sc_{0\pm}\Big[\sum_{k\geq0}e_kS^{-k}\Big]=-\frac{16}{\pi}\,e^{-2S}\left[\log(12S)+\gamma_E\right]\left(1+O(S^{-1})\right).
\label{eq:twoinst1}
\end{equation}
As shown in Table~\ref{tab:two}, the ratio of the numerical result to the right-hand side approaches $1$ for large $S$.
When the coefficient of $\log S$ is fixed, the constant extracted from the numerical results is $3.1(1)$, while $\log12+\gamma_E=3.062$.

For the chemical potential at fixed $N$ we find in the same manner
\begin{equation}
\frac{\mu_{n=1}}{\mu_{\rm TF}}-\mathrm{Re}\,\Sc_{0\pm}\Big[\sum_{k\geq0}d_k\eta^k\Big]=\frac{16}{\pi}\,e^{-2S}\left[\log(12S)+\gamma_E-4\right]\left(1+O(S^{-1})\right),
\label{eq:munp1}
\end{equation}
where the series is Eq.~(\ref{eq:mu1series}) and $S$ is evaluated with the exact $\mu$ as in Eq.~(\ref{eq:munp0}).
The constant $-4$ comes from the dependence of $S$ on $\mu$, as we show in Appendix~\ref{app:two}.
The numerical results are shown in Table~\ref{tab:two}.
If the constant $-4$ is dropped, the ratio at the largest $S$ in Table~\ref{tab:two} becomes $0.44$.

\subsection{Two solitons}

The condition for even states in Eq.~(\ref{eq:center}) has another root with $|\tau_+(S)|\sim S^{1/2}$ in addition to that of the ground state.
Expanding the rational functions (\ref{eq:rational}) for large $|\tau_+|$, we have $\Phi_0\simeq-1-4/\tau_+$ and $\Phi_1\simeq-\tau_+/12$.
Since $d\tau_+/ds\simeq\tau_+$, the terms $\Phi_0$ and $\Phi_1/s$ in Eq.~(\ref{eq:Phi}) give $4/\tau_+(S)$ and $-\tau_+(S)/(12S)$, respectively, in $f'(S)$ at the leading order.
Each term is of the order $S^{-1/2}$, while $f(S)/(3S)\simeq-1/(3S)$.
At the leading order Eq.~(\ref{eq:center}) therefore requires $4/\tau_+(S)-\tau_+(S)/(12S)=0$, which gives $\tau_+(S)^2=48S$.
We take the negative root since $\sigma_+<0$ in the first expression in Eq.~(\ref{eq:exact}).
Solving Eq.~(\ref{eq:center}) to higher orders, we find
\begin{equation}
\tau_+(S)=-4\sqrt3\,S^{1/2}\left(1+\frac{\sqrt3}{6}S^{-1/2}-\frac{10}{9}S^{-1}+\cdots\right).
\label{eq:tau2}
\end{equation}

This solution has $f\simeq-1$ at the center and $f\simeq+1$ between the soliton and the edge, with one node on the half line, and it is the state with $n=2$.
At the node we have $\tau_+(s)=-2$ at the leading order, as seen from $\Phi_0$ in Eq.~(\ref{eq:Phi}).
With $\tau_+(s)\simeq\tau_+(S)\,e^{-(S-s)}$ near the center from Eq.~(\ref{eq:tau}), the soliton is located at the distance
\begin{equation}
S-s=\frac12\log(12S)
\label{eq:position}
\end{equation}
from the center.
This is the balance between the trap, which drives the soliton toward the center, and the repulsion from the other soliton.

For large $|\tau|$ the function $\Phi_k(\tau)$ grows as $\tau^k$ according to Eq.~(\ref{eq:rational}).
Since $|\tau_+(S)|$ is of the order $\sqrt{S}$, the $k$-th term in Eq.~(\ref{eq:Phi}) is of the order $S^{-k/2}$ at the center.
In particular, $\Phi_2(\tau)\simeq-\tau^2/288$ gives $\Phi_2(\tau_+(S))/S^2\simeq-1/(6S)$.
Substituting Eq.~(\ref{eq:tau2}) into Eq.~(\ref{eq:Phi}) and keeping the terms up to $\Phi_2$, we obtain $f(S)=-1+2/\sqrt{3S}+2/(3S)+O(S^{-3/2})$.
The two contributions of the order $1/S$ cancel in $f(S)^2-1$.
To obtain $f(S)^2-1$ through the order $1/S^2$ we keep the terms up to $\Phi_4$ and find
\begin{equation}
f(S)^2-1=-\frac{4}{\sqrt{3S}}+\frac{5\sqrt3}{18S^{3/2}}-\frac{1}{3S^2}+O(S^{-5/2}).
\label{eq:f2n2}
\end{equation}
For even $n$ Eq.~(\ref{eq:quantf}) reads $(\mu_{\rm TF}/\mu)^2=1-(f(S)^2-1)^2$.
Owing to the above cancellation, squaring the right-hand side of Eq.~(\ref{eq:f2n2}) gives no term of the order $S^{-3/2}$.
The first half-integer power is $S^{-5/2}$, which comes from the product of the first and the third terms.
Continuing the calculation to higher orders and using $S=\eta^{-1}(\mu/\mu_{\rm TF})^{3/2}$, we find
\begin{equation}
\frac{\mu_{n=2}}{\mu_{\rm TF}}=1+\frac83\eta-\frac{10}{9}\eta^2+\frac{4\sqrt3}{9}\eta^{5/2}+\frac{41}{27}\eta^3-\frac{11\sqrt3}{18}\eta^{7/2}-\frac{164}{81}\eta^4+\cdots.
\label{eq:mu2series}
\end{equation}
We computed it up to $\eta^{17}$, and it agrees with the exact numerical solution within $2\times10^{-8}$ for $S=19.5$ and $3\times10^{-20}$ for $S=76$.
The coefficients $\tilde d_{j}$ of $\eta^{j/2}$, computed for $j\leq34$, indicate a factorial growth also in this case.
Treating the even and odd $j$ separately, we estimate
\begin{equation}
\tilde d_{2k}\simeq0.0215(4)\;\Gamma\!\left(k-\tfrac12\right),\qquad \tilde d_{2k+1}\simeq0.0744(1)\;\Gamma\!\left(k+\tfrac12\right).
\end{equation}
These values are close to $16e^{-4}/(\pi\sqrt{6\pi})=0.02149$ and $2\sqrt3$ times it, which suggests that each soliton gives the factor $e^{-2}$ as in Eq.~(\ref{eq:lod1}).

\subsection{Chemical potential and soliton positions for general $n$}

With $\tau_+(S)=-(1-\kappa^2)\,e^{S}/\sqrt{6\pi S}$ from Eqs.~(\ref{eq:tau}) and (\ref{eq:exact}) and the numerical values of $\kappa$, we find $|\tau_+(S)|\sim S^{(n-1)/2}$ at the center for $1\leq n\leq5$, in accordance with the results for $n=1$ and $n=2$ above.
If the form (\ref{eq:rational}) holds for all $k$, the same argument as for $n=2$ gives $\Phi_k(\tau_+(S))/S^k=O(S^{k(n-3)/2})$ for $n\geq2$ as $S\to\infty$ at fixed $k$.
For $n=3$ all the terms are of the order $S^0$, and for $n>3$ the higher orders carry increasing powers of $S$.
The expansion (\ref{eq:Phi}) in $1/s$ therefore cannot be used directly for $n\geq3$.

For $3\leq n\leq5$ we determined the coefficient of $\eta^2$ in $\mu_n/\mu_{\rm TF}$ by the fits described in Appendix~\ref{app:num}, using the exact solutions computed with 70 digits in the range $20\lesssim S\lesssim100$.
Combining these results with the analytic results for $n\leq2$, we obtain
\begin{equation}
\frac{\mu_n}{\mu_{\rm TF}}=1+\frac{4n}{3}\,\eta+\left[\frac29-\frac43\left\lfloor\frac{n^2}{4}\right\rfloor\right]\eta^2+\cdots.
\label{eq:mugen}
\end{equation}
This agrees with Eqs.~(\ref{eq:mu0series}), (\ref{eq:mu1series}) and (\ref{eq:mu2series}) for $n\leq2$.
For $n=3,4,5$ the fitted coefficients of $\eta^2$ are $-2.44444$, $-5.1111(2)$ and $-7.7778$, while Eq.~(\ref{eq:mugen}) gives $-22/9$, $-46/9$ and $-70/9$.

For the odd values of $n$ studied here the numerical results are consistent with an expansion in integer powers of $\eta$.
For $n=2$ the first half-integer power is $\eta^{5/2}$, and the numerical results for $n=4$ suggest the same behavior.
The coefficient of $\eta^{5/2}$ for $n=4$ is $1.09(1)$, consistent with $\frac49\sqrt{3n/2}=1.089$, a value guessed by multiplying the coefficient $\frac{4\sqrt3}{9}$ in Eq.~(\ref{eq:mu2series}) by $\sqrt{n/2}$.

In physical units the first two terms of Eq.~(\ref{eq:mugen}) are
\begin{equation}
\mu_n=\sqrt{gNF}+n\,\frac{F\hbar}{\sqrt{m\mu_{\rm TF}}}+O(\hbar^2).
\label{eq:levels}
\end{equation}
Each additional soliton shifts the chemical potential by $F\hbar/\sqrt{m\mu_{\rm TF}}$ at the leading order, as seen in Fig.~\ref{fig:spectrum}.
For fixed $n$ in the TF limit, the solitons lie near the center on the scale of the cloud.
At fixed $\mu$, integration of the density deficit of the profile (\ref{eq:tanh}) gives $2\hbar\sqrt{\mu}/(g\sqrt{m})$ missing atoms per soliton at the leading order.
At fixed $N$, the compensating increase in $\mu$ is given by this number divided by $2\mu/(gF)$, the derivative of the TF particle number with respect to $\mu$.

The term with $\lfloor n^2/4\rfloor$ is derived by treating the solitons as particles at the positions $x_1<x_2<\cdots<x_n$.
We recall that the energy of a soliton in a uniform condensate is $E_s=4\hbar\mu^{3/2}/(3g\sqrt{m})$.
For a soliton at the position $x$ the chemical potential in $E_s$ is replaced by the local value $\mu-F|x|$.
The energy of the soliton is then lower than that at the center by $F|x|\,\partial E_s/\partial\mu$ at the leading order, with $\partial E_s/\partial\mu=2\hbar\sqrt{\mu}/(g\sqrt{m})$.
The energy of a soliton thus decreases with the distance from the center, and since the mass of a dark soliton is negative, an isolated soliton accelerates toward the center.

In the following we compare the magnitudes of the forces.
Since $F|x_j|\ll\mu$ for fixed $n$ in the TF limit, each soliton away from the center receives a force of the same magnitude $F\,\partial E_s/\partial\mu$ from the trap at the leading order, while the soliton at the center for odd $n$ receives none by symmetry.
The interaction between neighboring solitons, which makes them move apart, decays exponentially with their distance, as $e^{-2\sqrt{m\mu}\,(x_{j+1}-x_j)/\hbar}$ \cite{Frantzeskakis:2010}.
For $j\leq n/2$ we consider the first $j$ solitons together.
The forces among them cancel, so that at equilibrium the force between the $j$-th and the $(j+1)$-th solitons balances the total force of the trap on these $j$ solitons at the leading order.
For $j>n/2$ we consider the last $n-j$ solitons in the same manner.
The magnitude of the force between the two neighboring solitons is thus $\min(j,n-j)\,F\,\partial E_s/\partial\mu$.
The prefactor of the exponential in this force is of the order of $E_s\sqrt{m\mu}/\hbar$ \cite{Frantzeskakis:2010}, so that its ratio to the force of the trap on one soliton, $F\,\partial E_s/\partial\mu$, is proportional to $S$.
Their distance is then
\begin{equation}
x_{j+1}-x_j\simeq\frac{\hbar}{2\sqrt{m\mu}}\,\log\frac{12S}{\min(j,n-j)},
\label{eq:distance}
\end{equation}
where the constant $12$ is fixed by Eq.~(\ref{eq:position}) for $n=2$.
The numerical solutions for $3\leq n\leq5$ agree with Eq.~(\ref{eq:distance}) within $3\%$ at $S\simeq100$.
The agreement improves to within $1.5\%$ when the distance is measured by the action between the neighboring solitons, $\hbar^{-1}\int_{x_j}^{x_{j+1}}\sqrt{4m(\mu-F|x|)}\,dx$, and compared with $\log[12S/\min(j,n-j)]$.

We now evaluate the energy of the solitons at these positions.
By symmetry the sum of their distances from the center is the sum of the distances $x_{n+1-i}-x_i$ for $1\leq i\leq\lfloor n/2\rfloor$.
Each interval $x_{j+1}-x_j$ enters this sum $\min(j,n-j)$ times, and $\sum_{j=1}^{n-1}\min(j,n-j)=\lfloor n^2/4\rfloor$.
The displacements of the solitons from the center therefore change the energy by
\begin{equation}
-F\,\frac{\partial E_s}{\partial\mu}\sum_{j=1}^{n-1}\min(j,n-j)\,(x_{j+1}-x_j)\simeq-\left\lfloor\frac{n^2}{4}\right\rfloor\frac{F\hbar^2}{mg}\,\log S
\label{eq:lowering}
\end{equation}
up to a term independent of $N$.

We next consider the other contributions to the soliton energy at this order.
Since the interaction energy of the neighboring solitons decays exponentially with their distance, its magnitude at equilibrium is the force times $\hbar/(2\sqrt{m\mu})$.
The force is proportional to $\sqrt{\mu}$, so that this magnitude is $\min(j,n-j)\,F\hbar^2/(mg)$ and does not depend on $N$.

For odd $n$ the cusp of the potential gives a correction to the energy of the soliton at the center owing to its finite width.
Setting the position $x_0$ of the soliton to zero in Eq.~(\ref{eq:Ecusp}) below, we obtain $-2(\log2)F\hbar^2/(mg)$, which is also independent of $N$.

Finally we consider the change to fixed $N$, since $E_s$ is the change of $E-\mu N$ at fixed $\mu$.
To restore the particle number, $\mu$ is raised by $\delta\mu=n\,(\partial E_s/\partial\mu)/(\partial N/\partial\mu)$ with $\partial N/\partial\mu=2\mu/(gF)$ for the TF profile.
The Legendre transformation then adds to the energy the term
\begin{equation}
n\,\frac{\partial E_s}{\partial\mu}\,\delta\mu-\frac12\frac{\partial N}{\partial\mu}\,(\delta\mu)^2=\frac{n^2(\partial E_s/\partial\mu)^2}{2\,\partial N/\partial\mu}=\frac{n^2F\hbar^2}{mg},
\label{eq:legendre}
\end{equation}
which does not depend on $N$ either.

The dependence on $n$ of the term of the order $\eta^2$ in the chemical potential therefore comes only from the term proportional to $\log S$ in Eq.~(\ref{eq:lowering}).
Since $S\propto N^{3/4}$ at the leading order, its derivative with respect to $N$ gives the shift $-\lfloor n^2/4\rfloor\,3F\hbar^2/(4mgN)$ of the chemical potential, which is the term $-\frac43\lfloor n^2/4\rfloor\,\eta^2\mu_{\rm TF}$ in Eq.~(\ref{eq:mugen}).
The energies of the solitons themselves give the term linear in $\eta$ and no term of the order $\eta^2$, and the remaining term $\frac29\eta^2$ is that of the ground state.
This argument predicts the dependence on $n$ of the coefficient of $\eta^2$ for any fixed $n$ in the TF limit, while we derived it from the transseries for $n\leq2$ and tested it numerically for $3\leq n\leq5$.

We now return to PII and examine how the tail amplitude $\kappa$ determines the positions of the solitons and the amplitude $\tau_+(S)$.
Using the asymptotics of the eigenvalues of the Airy kernel \cite{Bothner:2016}, we show that each dark soliton arises from a single factor of the determinant in Eq.~(\ref{eq:TW}) in the TF limit.
The decaying solutions are written as \cite{Tracy:1994}
\begin{equation}
w(z)^2=-\frac{d^2}{dz^2}\log\det\left(1-\kappa^2K_{\rm Ai}\right),
\label{eq:TW}
\end{equation}
where $K_{\rm Ai}$ is the Airy kernel on the interval $(z,\infty)$ with the eigenvalues $\lambda_1>\lambda_2>\cdots$, which approach $1$ for $z\to-\infty$.
The determinant is the product of $1-\kappa^2\lambda_j$, and we compare it with that for the Hastings-McLeod solution, $\kappa=1$.
The ratio of the $j$-th factors is $(1-\kappa^2\lambda_j)/(1-\lambda_j)=1+(1-\kappa^2)\lambda_j/(1-\lambda_j)$.
Let $s_j$ be the point where $1-\lambda_j=1-\kappa^2$.
Since $1-\lambda_j$ is proportional to $s^{j-1/2}e^{-s}$ at the leading order \cite{Bothner:2016}, the ratio is approximately $1+e^{s-s_j}$ for $|s-s_j|$ of the order $1$.

The points $s_j$ are separated by distances of the order $\log S$, as shown below.
Near $s_j$ the logarithms of the other ratios are thus nearly constant or linear in $s$, and only $\log(1+e^{s-s_j})$ contributes to the second derivative at the leading order.
We recall that $w^2=(-z/2)f^2$ with $s=(2\sqrt2/3)(-z)^{3/2}$.
Since $(ds/dz)^2=2(-z)$, we have $d^2/dz^2\simeq2(-z)\,d^2/ds^2$ at the leading order.
With $f\simeq1$ for $\kappa=1$, Eq.~(\ref{eq:TW}) gives
\begin{equation}
f^2\simeq1-4\,\frac{d^2}{ds^2}\log\left(1+e^{s-s_j}\right)=1-\mathrm{sech}^2\frac{s-s_j}{2}=\tanh^2\frac{s-s_j}{2}
\label{eq:sech}
\end{equation}
near $s_j$.
This is the density profile of the dark soliton of Eq.~(\ref{eq:tanh}), with its node at $s_j$ up to a correction vanishing in the TF limit, and it is the $j$-th soliton counted from the edge.

In our notation the asymptotics of Ref.~\cite{Bothner:2016} reads $1-\lambda_j\simeq2\sqrt{6\pi s}\,(12s)^{j-1}e^{-s}/(j-1)!$.
At $s=s_j$, $1-\lambda_{j+1}$ is thus larger than $1-\kappa^2$ by the factor $12s_j/j$.
For larger $s$ it decreases as $e^{-s}$ apart from a slowly varying factor and reaches $1-\kappa^2$ at $s_{j+1}$, so that $s_{j+1}-s_j\simeq\log(12S/j)$, where $s_j$ in the prefactor is replaced by $S$.

Counting from the right edge, the $j$-th soliton is at $x_{n+1-j}$.
Since $|ds/dx|\simeq2\sqrt{m\mu}/\hbar$ near the center, the spacing $s_{j+1}-s_j$ gives the distance $x_{n+1-j}-x_{n-j}$ in Eq.~(\ref{eq:distance}) for $j<n/2$.

The same asymptotics gives $\tau_+(S)$ for $n\geq1$ from the position of the soliton nearest to the center.
For odd $n=2r+1$ there is a soliton at the center, so that $s_{r+1}\simeq S$ and $1-\kappa^2\simeq1-\lambda_{r+1}$ at $s=S$.

For even $n=2r$ the center is halfway between the two innermost solitons.
Equation (\ref{eq:distance}) then gives $s_r\simeq S-\frac12\log(12S/r)$, and we have $1-\kappa^2\simeq1-\lambda_r$ at $s=s_r$.
The factor $e^{-s_r}$ is thus larger than $e^{-S}$ by $\sqrt{12S/r}$.

Substituting the resulting values of $1-\kappa^2$ into $\tau_+(S)=-(1-\kappa^2)\,e^{S}/\sqrt{6\pi S}$, we find
\begin{equation}
\tau_+(S)\simeq-\frac{2\,(12S)^{r}}{r!}\quad(n=2r+1),\qquad
\tau_+(S)\simeq-\frac{2\,(12S)^{r-1/2}}{(r-1)!\,\sqrt{r}}\quad(n=2r).
\label{eq:taun}
\end{equation}
These expressions reproduce $\tau_+(S)\simeq-2$ for $n=1$ and $\tau_+(S)\simeq-4\sqrt3\,S^{1/2}$ for $n=2$, and they explain the behavior $|\tau_+(S)|\sim S^{(n-1)/2}$ found above.
For $n=3,4,5$ the ratios of the numerical values to Eq.~(\ref{eq:taun}) are $0.976$, $0.966$ and $0.922$ for $1-\kappa=10^{-36}$, where $S\simeq94$--$100$, and they approach $1$ with increasing $S$.

\section{Linear stability}
\label{sec:stability}

The growing and decaying modes in the preceding sections are static deformations in space.
We now ask whether a small perturbation of the stationary states with solitons grows in time.
We also compare the symmetric trap with the half line above a hard wall, where the stationary wave function is the same.
We consider the time-dependent GP equation $i\hbar\partial_t\psi=-\frac{\hbar^2}{2m}\partial_x^2\psi+(F|x|+g|\psi|^2)\psi$ and a small perturbation around a stationary solution $\psi(x)e^{-i\mu t/\hbar}$.
The Bogoliubov frequencies $\omega$ are determined by
\begin{equation}
L_-L_+\,u=(\hbar\omega)^2\,u,\qquad L_-=-\frac{\hbar^2}{2m}\partial_x^2+F|x|-\mu+g\psi^2,\qquad L_+=L_-+2g\psi^2,
\label{eq:bdg}
\end{equation}
where the real part of the perturbation, after the phase of the stationary solution is removed, is $\mathrm{Re}\,[u(x)\,e^{-i\omega t}]$.
A pair of complex conjugate frequencies with nonzero real parts gives an oscillatory instability with the growth rate $|\mathrm{Im}\,\omega|$.
For real nonzero frequencies the modes with $\langle u,L_+u\rangle<0$ have negative energy and are called anomalous modes, and an instability can occur when an anomalous mode and a positive-energy mode have the same frequency \cite{Frantzeskakis:2010,Zezyulin:2008}.

To see how the instability arises near a crossing, we use the two modes before mixing as a basis.
We choose the real basis functions $u_1$ and $u_2$ so that $\langle u_1,L_+u_2\rangle=0$ and $\langle u_j,L_+u_j\rangle=\pm1$, where the sign is that of the energy of each mode.
Keeping only these two modes, we write $L_-L_+u_k=\sum_jM_{jk}u_j$.
Since $L_+L_-L_+$ is Hermitian, we have $M_{12}\langle u_1,L_+u_1\rangle=M_{21}\langle u_2,L_+u_2\rangle$.
Thus $M_{21}=M_{12}$ when the two energies have the same sign and $M_{21}=-M_{12}$ when they have opposite signs.
In the former case the matrix is symmetric and the two frequencies repel each other if $M_{12}\neq0$.
In the latter case the eigenvalues $(\hbar\omega)^2$ are determined by
\begin{equation}
\det\begin{pmatrix}M_{11}-(\hbar\omega)^2&M_{12}\\-M_{12}&M_{22}-(\hbar\omega)^2\end{pmatrix}=0,
\label{eq:twomode}
\end{equation}
and they form a complex conjugate pair for $|M_{11}-M_{22}|<2|M_{12}|$.

Since $L_\pm$ are symmetric under $x\to-x$, $u$ is even or odd.
The amplitude of the density fluctuation is proportional to $\psi\,u$.
For odd $n$ the perturbations with even $u$ thus correspond to odd density fluctuations.
We solved the eigenvalue problem numerically for $n\leq3$ by the method described in Appendix~\ref{app:num} and found $n$ anomalous modes for the state with $n$ nodes in the ranges of $S$ where all the frequencies are real.

In the TF limit the positive-energy modes are the collective modes of the cloud.
To estimate their frequencies before the mixing with the soliton modes, we use the TF density and neglect the narrow dips at the solitons.
For $x>0$ the hydrodynamic equation for the density fluctuation $\delta\rho$ is then $-m\omega^2\delta\rho=\partial_x[(\mu-Fx)\,\partial_x\delta\rho]$, and its solution regular at the edge is proportional to the Bessel function of the first kind $J_0(2\omega\sqrt{m(\mu-Fx)}/F)$.
At the center $\delta\rho$ vanishes for the odd density fluctuations and its derivative vanishes for the even ones, and with $J_0'=-J_1$ we obtain
\begin{equation}
\omega=\frac{j_{0,l}}{2}\frac{F}{\sqrt{m\mu}}\quad(\text{odd density}),\qquad
\omega=\frac{j_{1,l}}{2}\frac{F}{\sqrt{m\mu}}\quad(\text{even density}),
\label{eq:collective}
\end{equation}
where $j_{0,l}$ and $j_{1,l}$ are the $l$-th positive zeros of $J_0$ and $J_1$.
These frequencies are independent of $\hbar$ and agree with the numerical spectrum of the ground state.
Near the edge of the cloud the hydrodynamic description fails, and the Bogoliubov modes in this region were studied in Refs.~\cite{Diallo:2015,Henkel:2025}.

The ground state is linearly stable for all $\eta$.
The stationary GP equation is $L_-\psi=0$, and since $\psi$ has no node, zero is the lowest eigenvalue of $L_-$.
All the eigenvalues of $L_-$ are thus nonnegative, and those of $L_+=L_-+2g\psi^2$ are positive.
Multiplying Eq.~(\ref{eq:bdg}) by $L_+^{1/2}$ from the left, we find that $L_+^{1/2}u$ is an eigenfunction of the nonnegative Hermitian operator $L_+^{1/2}L_-L_+^{1/2}$ with the eigenvalue $(\hbar\omega)^2$, so that no mode grows exponentially.

\begin{figure}[t]
\centering
\includegraphics{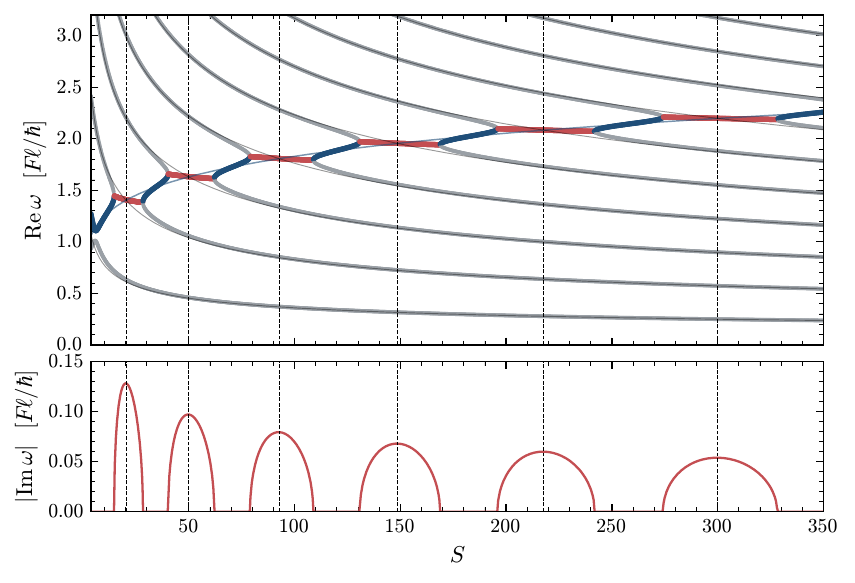}
\caption{Bogoliubov spectrum of the one-soliton state for the perturbations with even $u$ as a function of $S$. The frequencies are given in units of $F\ell/\hbar$, where $\ell=(\hbar^2/2mF)^{1/3}$ is the length scale at the edge. The top panel shows the real part of $\omega$, where the gray, blue and red points are the positive-energy modes, the anomalous mode and the complex pairs. The thin black curves are the collective frequencies (\ref{eq:collective}) with odd density and the thin blue curve is the soliton frequency (\ref{eq:omegaa}). The bottom panel shows the growth rate. The vertical dashed lines are the crossing points (\ref{eq:crossing}).}
\label{fig:bdg}
\end{figure}

For the one-soliton state the anomalous mode is the oscillation of the soliton around the center.
A dark soliton in a slowly varying potential moves as $\ddot{x}=-V'/(2m)$ \cite{Busch:2000}, and the motion of a soliton in a trap was studied in detail in Refs.~\cite{Konotop:2004,Pelinovsky:2005,Brazhnyi:2006}.
In the linear trap the force changes its sign at the center, and this jump is smoothed over the width of the soliton $\hbar/\sqrt{m\mu}$.

The frequency in the TF limit is obtained as follows.
The soliton is a dip of the density, and the density missing at the distance $x$ from its center is $(\mu/g)\,\mathrm{sech}^2(\sqrt{m\mu}\,x/\hbar)$ \cite{Frantzeskakis:2010}.
The potential changes little over the width of the soliton, and at the first order in $F$ the energy of the soliton centered at $x_0$ depends on $x_0$ through
\begin{equation}
-\frac{\mu}{g}\int_{-\infty}^{\infty}F|x|\,\mathrm{sech}^2\!\left(\frac{\sqrt{m\mu}\,(x-x_0)}{\hbar}\right)dx.
\label{eq:Ecusp}
\end{equation}
Taking $x-x_0$ as the integration variable and using $d^2|x|/dx^2=2\delta(x)$, we find that the second derivative with respect to $x_0$ at $x_0=0$ is $-2F\mu/g$.
The energy is thus maximal at the center.
The mass of a dark soliton is negative, $-4\hbar\sqrt{m\mu}/g$ for small velocities \cite{Frantzeskakis:2010}, so that the soliton oscillates around the center with the frequency
\begin{equation}
\omega_{\rm a}^2\simeq\frac{F\sqrt{\mu}}{2\hbar\sqrt{m}}.
\label{eq:omegaa}
\end{equation}
For a slowly varying potential the same argument reproduces $\ddot{x}=-V'/(2m)$.
At the midpoints between the instability windows discussed below, the numerical frequency agrees with Eq.~(\ref{eq:omegaa}) within $0.1\%$ for $S\gtrsim30$.
Near the windows the deviation reaches several percent, since the soliton mode mixes with the collective modes there.

The soliton frequency grows as $\hbar^{-1/2}$ toward the TF limit, while the collective modes (\ref{eq:collective}) do not depend on $\hbar$.
A small displacement of the soliton gives an even $u$, since the derivative of the odd soliton profile is even.
The density fluctuation is thus odd, and the soliton mode can mix only with the collective modes with odd density.
From Eqs.~(\ref{eq:collective}) and (\ref{eq:omegaa}) the crossings occur at
\begin{equation}
S\simeq\frac23\,j_{0,l}^2\qquad(l=2,3,\dots).
\label{eq:crossing}
\end{equation}
For $l=1$ this expression gives $S\simeq3.9$ outside the TF regime, and we find no instability there.

Figure~\ref{fig:bdg} shows the numerical spectrum for $S\lesssim350$, and an instability window opens at each of the six crossings in this range.
The windows are listed in Table~\ref{tab:windows}.
The growth rate is maximal close to the crossing point of Eq.~(\ref{eq:crossing}) in each window, and for $l=7$ the two positions differ by about $0.1\%$.
The maximal growth rate is $0.25$--$0.26\,F/\sqrt{m\mu}$ in the six windows, about $20\%$ of the lowest collective frequency, and each of the first five windows occupies about $60\%$ of the interval of $\mu$ between successive onsets.

Equation (\ref{eq:crossing}) gives further crossings for larger $S$.
Whether a window opens there depends also on the coupling between the two modes, and we have not shown that it opens at every crossing.
We expect that the hydrodynamic description remains valid in the bulk of the cloud at these crossings, since the mode number at the crossing grows as $\sqrt{S}$ while the size of the cloud measured in units of the healing length is $S$.
At the value of $S$ given by Eq.~(\ref{eq:crossing}), the frequency of the $l$-th collective mode with odd density in the ground state agrees with Eq.~(\ref{eq:collective}) within $0.2\%$ for $2\leq l\leq7$, and the agreement improves with increasing $l$.

\begin{table}[t]
\centering
\begin{tabular}{ccccccc}
\toprule
$l$ & Onset & End & Maximum & Eq.~(\ref{eq:crossing}) & Maximal growth rate & Width\\
\midrule
2 & $14.7$ & $28.3$ & $20.2$ & $20.3$ & $0.252$ & $57\%$\\
3 & $40.2$ & $62.0$ & $49.7$ & $49.9$ & $0.258$ & $59\%$\\
4 & $78.9$ & $108.8$ & $92.5$ & $92.7$ & $0.259$ & $60\%$\\
5 & $130.8$ & $168.8$ & $148.4$ & $148.6$ & $0.260$ & $60\%$\\
6 & $195.9$ & $241.9$ & $217.5$ & $217.7$ & $0.260$ & $60\%$\\
7 & $274.1$ & $328.1$ & $299.7$ & $300.0$ & $0.260$ & \\
\bottomrule
\end{tabular}
\caption{Instability windows of the one-soliton state in the symmetric trap. The second to the fifth columns are the values of $S$ at the onset, at the end and at the maximum of the growth rate, and the crossing point of Eq.~(\ref{eq:crossing}). The maximum is located by interpolating the square of the growth rate in units of $F\ell/\hbar$ near its peak, and its value is given in units of $F/\sqrt{m\mu}$ at that point. The last column is the width of the window in $\mu$ divided by the interval between its onset and the onset of the next window.}
\label{tab:windows}
\end{table}

We also solved the time-dependent GP equation directly.
The growth rates of the oscillation of the center of mass are $0.1290$ and $0.0980$ in units of $F\ell/\hbar$ at $S=20.2$ and $49.6$ in the first two windows.
They agree with $0.1283$ and $0.0972$ from the eigenvalue analysis, which are $0.252$ and $0.258$ in the units of Table~\ref{tab:windows}, and no growth is observed between the windows.

\begin{figure}[t]
\centering
\includegraphics{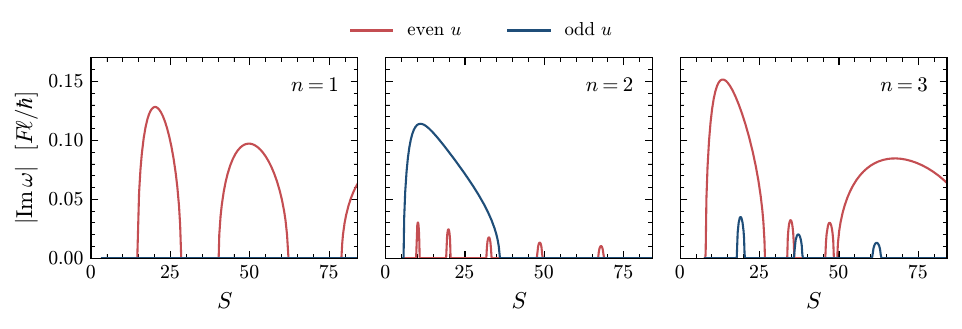}
\caption{Growth rates of the instability for $n=1,2,3$ as functions of $S$, for the perturbations with even and odd $u$.}
\label{fig:growth}
\end{figure}

The cusp of the potential at the center is responsible for the growth of the soliton frequency as $\hbar^{-1/2}$ and hence for the sequence of crossings (\ref{eq:crossing}).
In the harmonic trap the frequency of a dark soliton is $1/\sqrt2$ times the trap frequency in the TF limit, which is lower than all the collective frequencies \cite{Busch:2000,Coles:2010}, and no crossing occurs.
The oscillation of dark solitons in harmonic traps was observed in Refs.~\cite{Becker:2008,Weller:2008}.
In an experiment the cusp is rounded over a finite length, and the present results apply when this length is much smaller than the healing length.
In the opposite case the soliton frequency is determined by the curvature of the potential at the center through $\ddot{x}=-V'/(2m)$ and does not grow toward the TF limit, and we do not study this case here.

A hard wall at $x=0$ selects the perturbations with odd $u$, which vanish there.
The unstable modes of the one-soliton state have even $u$ and are therefore absent for the condensate above the wall.
The one-soliton state restricted to the half line, which is the ground state above a mirror, is therefore stable.
This also follows from the argument for the ground state of the symmetric trap, since the wave function has no node inside the half line.

For $n=2$ there are two anomalous modes, the out-of-phase and the in-phase motions of the two solitons.
In the out-of-phase motion the distance between the solitons changes by twice the displacement of each soliton.
In the particle picture of Sec.~\ref{sec:soliton} the magnitude of the force between the two solitons at equilibrium is $F\,\partial E_s/\partial\mu$, where $E_s$ is the energy of a single soliton.
Since the force depends exponentially on the distance, its derivative with respect to the distance is $(2\sqrt{m\mu}/\hbar)\,F\,\partial E_s/\partial\mu=4F\mu/g$ in magnitude.
Dividing twice this value by the absolute value of the soliton mass, we obtain $\omega^2\simeq4\omega_{\rm a}^2$, where $\omega_{\rm a}$ is the oscillation frequency (\ref{eq:omegaa}) of a single soliton.

The in-phase motion has a low frequency, and it couples to the lowest collective mode and causes an instability for $5.7\lesssim S\lesssim36$.
Near the weak-coupling limit, where $S$ approaches $5.52$ for $n=2$, we find no instability.
The frequencies of the in-phase mode and the lowest collective mode are distinct in this limit and approach each other as $S$ increases.
For larger $S$ we find only narrow windows with small growth rates where the out-of-phase mode crosses the collective modes with even density.

The state with $n=3$ is unstable in most of the range for the perturbations with even $u$, while it has only narrow windows for odd $u$.
The growth rates for $n=1,2,3$ are compared in Fig.~\ref{fig:growth}.

\section{Summary and discussion}
\label{sec:summary}

In this paper we have applied resurgence theory and the exact WKB analysis to the stationary states of the one-dimensional GP equation in the linear trap, and have answered the two questions raised in Sec.~\ref{sec:intro}.
Firstly, the leading correction to the chemical potential at fixed particle number is $F\hbar^2/(8mgN)$ for the ground state, while each dark soliton raises the chemical potential by $F\hbar/\sqrt{m\mu_{\rm TF}}$ at the leading order to compensate for the particles missing at the soliton.
The levels are thus equally spaced at the leading order.
The coefficient of $\eta^2$ in Eq.~(\ref{eq:mugen}) was derived from the transseries for $n\leq2$ and tested numerically for $3\leq n\leq5$, and its dependence on $n$ is explained by the balance of the forces on the solitons.
Secondly, the expansion of $\mu(N)$ in $\hbar$ is divergent for the ground state and the one-soliton state, and its large-order behavior is determined by the same Stokes constant and the different boundary conditions at the center.
The imaginary part of the lateral Borel sum is of the order $e^{-S}$, while its real part differs from the exact value only at the order $e^{-2S}$ up to powers and logarithms of $S$, as derived under the assumptions in Appendix~\ref{app:two} and confirmed numerically.

The mechanism behind these results is that the exponentially small differences of the tail amplitudes among the states are amplified toward the trap center by the growing mode, and the sum over the instanton sectors of this mode gives the dark soliton.
The general solution near the TF profile is a transseries with two parameters, which are fixed by the condition at the trap center and by the decay outside the cloud, namely the condition $b_2=0$ on the Stokes multipliers of the Lax pair.
With the median resummation this condition means that the mode growing toward the edge is absent from the transseries before the resummation.
The exact WKB analysis of the Lax pair shows that the ambiguity $e^{-S}$ of the Borel sum is the tunneling factor of the linear problem with a degenerate Stokes graph, and that the Stokes constant comes from the connection formula at a simple turning point and a Gaussian integral at the double turning point.
The TF expansion of the condensate in the linear trap thus has the same resurgent structure as the perturbative series in quantum mechanics, with the static deformations over the healing length playing the role of instantons.

As for the stability, the cusp of the potential makes the frequency of the soliton oscillation grow as $\hbar^{-1/2}$ toward the TF limit, while the collective frequencies do not depend on $\hbar$ at the leading order.
We have found six instability windows of the one-soliton state in the symmetric trap at their crossings for $S\lesssim350$, while the same state above an atomic mirror is stable.

We comment on the experimental setting and the validity of the mean-field description.
A linear potential with a hard wall is realized by an atomic mirror under gravity \cite{Bongs:1999}, and a condensate of Cs atoms was produced in such a gravito-optical surface trap \cite{Rychtarik:2004}, while a quasi-one-dimensional condensate in this trap was studied theoretically in Ref.~\cite{Akram:2015}.
The lifetimes of excited states in an axially symmetric model of this trap were estimated numerically in Ref.~\cite{Marojevic:2017}.
For Cs under gravity we have $\ell=(\hbar^2/2mF)^{1/3}=0.23$~\textmu m and $F\ell/(2\pi\hbar)=740$ Hz.
With a transverse confinement of the frequency $\omega_\perp$ the coupling is $g=2\hbar\omega_\perp a_s$ for the scattering length $a_s$ \cite{Olshanii:1998}, and $a_s$ of Cs is tunable by a magnetic field \cite{Rychtarik:2004}.

The GP equation is valid when the Lieb-Liniger parameter $\gamma=mg/(\hbar^2\rho)$ for the line density $\rho$ is small \cite{Lieb:1963}, and the relative correction to the chemical potential by quantum fluctuations is $-\sqrt\gamma/\pi$.
Estimating $\gamma$ with the average density of the symmetric trap, we find $\gamma\simeq9/(8\eta^2N^2)$, and the soliton term $\frac43\eta$ in Eq.~(\ref{eq:mugen}) is larger than the correction by quantum fluctuations for $N\eta^2\gg0.25$.
The local density approximation gives a correction $\sqrt2/3$ times as large, and the estimate based on the average density thus overestimates its magnitude.
At fixed $g$ we have $\eta\propto N^{-3/4}$ and thus $N\eta^2\propto N^{-1/2}$, so that this condition is not satisfied simply by increasing $N$.
Since $\eta$ is fixed by the product $gN$, a small $\eta$ and a large $N\eta^2$ are realized by a large $gN$ with a small $g$, namely by a small scattering length with a large number of atoms.
The limit $\hbar\to0$ at fixed $g$ and $N$ in Sec.~\ref{sec:setup} is a formal limit of the GP equation, in which $\gamma$ grows.

For a condensate above the mirror the number of atoms is $N/2$, where $N$ is the number entering $\eta$ through $\mu_{\rm TF}=\sqrt{gNF}$.
For example, $10^3$--$10^4$ atoms above the mirror with $a_s$ of the order of the Bohr radius and $\omega_\perp/2\pi=20$ kHz give $\eta\simeq0.02$--$0.1$ and $\sqrt\gamma/\pi\simeq10^{-3}$.
For these parameters $\mu_{\rm TF}/(\hbar\omega_\perp)$ is $0.2$--$0.6$, so that the transverse motion is frozen only marginally for the larger number of atoms, and the corrections from the transverse direction have to be considered separately.
For $n=1$ in this regime the soliton term is larger than the correction by quantum fluctuations by one or two orders of magnitude, while the term of the order $\eta^2$ is comparable to it or smaller.
The higher-order terms and the exponentially small terms are the properties of the GP equation itself.

Near the maxima of the growth rate in the first two windows, the growth rate in the symmetric trap is of the order $0.1\,F\ell/\hbar$, and for the above parameters the amplitude grows by a factor of $e$ in a few milliseconds.

There are several future directions.
Firstly, the derivation of Eq.~(\ref{eq:mugen}) for $n\geq3$ from the transseries requires the resummation of the rational functions (\ref{eq:rational}) in the region of larger $|\tau_+|$.
Secondly, it is important to extend the analysis to the harmonic trap, where the edge of the cloud is described by the same Hastings-McLeod solution \cite{Gallo:2011,Karali:2015}.
We thus expect that the Stokes constant and the relation (\ref{eq:dict}) are common as the local data at the edge, while the bulk is not described by PII and the WKB solutions in the bulk have to be connected to PII at the edges.
The size of the whole cloud measured in units of the local healing length, $\hbar^{-1}\int\sqrt{4m(\mu-V)}\,dx$, is a candidate for the action controlling the exponentially small corrections.
Thirdly, in the limit $\hbar\to0$ with $n\hbar$ fixed the number of solitons grows, and a lattice of dark solitons appears.
The asymptotics of PII in a related regime is known in terms of the elliptic functions \cite{Bothner:2015}, and it is interesting to derive the quantization condition from it.
Finally, it remains to be seen whether the scaled maximal growth rate and the relative width of the instability windows approach finite values in the TF limit, and their analytic calculation is an open problem.

\begin{acknowledgments}
The authors thank Kohei Iwaki for a fruitful discussion on the present work. This work was supported by the Research Institute for Mathematical Sciences, an International Joint Usage/Research Center at Kyoto University, through the workshop ``New Developments in Microlocal Analysis and Asymptotic Analysis'' (October 2026), where this work was presented. This work was partially supported by JSPS KAKENHI Grant Nos.~23K03425 and 22H05118.

The authors conceived the study, developed the analytical approach and directed the numerical calculations. AI tools from OpenAI and Anthropic were used to assist with numerical programming, figure preparation and English language editing. The authors take full responsibility for all the calculations and their scientific interpretation.
\end{acknowledgments}

\section*{Data availability}
The numerical data and the codes used for the spectral calculations and figures are made available as ancillary files with the arXiv submission.

\appendix

\section{Borel summation, resurgence and exact WKB analysis}
\label{app:primer}

In this appendix we give a short introduction to the notions used in the main text.
For reviews, see Refs.~\cite{Aniceto:2018bis,KawaiTakei}.

\subsection{Borel summation and resurgence}

Let us consider a formal series $\sum_{k\geq0}a_kx^k$ whose coefficients grow factorially,
\begin{equation}
a_k\simeq C\,\Gamma(k+\nu)\qquad(k\to\infty).
\label{eq:appgrow}
\end{equation}
The series diverges for any $x\neq0$, and if it is truncated at the order $k\simeq1/x$ where the terms are smallest, the error is of the order $e^{-1/x}$ (optimal truncation).

To go beyond this accuracy we define the Borel transform $B(t)=\sum_{k}a_kt^{k+\nu-1}/\Gamma(k+\nu)$, which has a finite radius of convergence, and the Borel sum
\begin{equation}
\Sc(x)=x^{-\nu}\int_0^\infty e^{-t/x}B(t)\,dt.
\end{equation}
Expanding $B(t)$ and integrating term by term we recover the original series.
When $k+\nu\leq0$ for the first terms, they are not integrable at $t=0$ and are kept outside the integral.
When the Borel transform can be continued analytically along the integration direction with at most exponential growth, the series is called Borel summable in this direction.

\begin{figure}[t]
\centering
\includegraphics{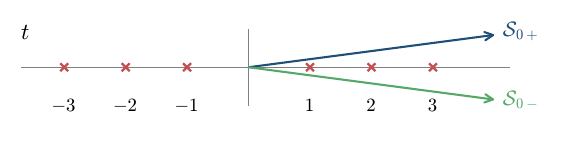}
\caption{Schematic picture of the singularities (crosses) of the Borel transform of the TF series in the $t$ plane and the integration contours of the two lateral Borel sums.}
\label{fig:borelplane}
\end{figure}

For the growth (\ref{eq:appgrow}) the leading singular term of $B(t)$ near $t=1$ is $C\,t^{\nu-1}/(1-t)$, a simple pole on the integration contour, and the corrections of relative order $1/k$ to Eq.~(\ref{eq:appgrow}) give weaker singularities such as $\log(1-t)$.
There are two lateral Borel sums $\Sc_{0\pm}$, and their contours pass above and below the singularity at $t=1$ as shown in Fig.~\ref{fig:borelplane}.
At the leading order their difference is given by the residue,
\begin{equation}
\Sc_{0+}(x)-\Sc_{0-}(x)=2\pi i\,C\,x^{-\nu}e^{-1/x}.
\label{eq:appdisc}
\end{equation}
This difference is invisible in the power series.
Its coefficient is called the Stokes constant up to a conventional factor, and in the main text we use this name for $1/\sqrt{6\pi}$ in Eq.~(\ref{eq:disc}).

Equations (\ref{eq:appgrow}) and (\ref{eq:appdisc}) show that the large-order behavior of the perturbative series and the exponentially small term carry the same information, and this is the simplest example of resurgence.
Conversely, Eq.~(\ref{eq:appdisc}) gives the contribution of the singularity at $t=1$ to the large-order behavior, and if there are other singularities at the same distance from the origin, their contributions have to be added.

For the series (\ref{eq:fS}) and (\ref{eq:fprimeS}) in the main text $x$ is $1/S$, which is proportional to $\hbar$ at fixed $\mu$, and $e^{-1/x}=e^{-S}$, while for the series (\ref{eq:mu0series}) and (\ref{eq:mu1series}) $x$ is $\eta$.
For example, Eq.~(\ref{eq:lock}) corresponds to $\nu=-\frac12$ and $2\pi C=-4/\sqrt{6\pi}$, and Eq.~(\ref{eq:appdisc}) gives Eq.~(\ref{eq:discfS}).
The series (\ref{eq:F0}) has only even powers of $1/s$.
In this case the Borel transform behaves as $C\,t^{\nu-1}/(1-t^2)$ and the residue at $t=1$ is halved, so that the same large-order coefficient in Eq.~(\ref{eq:lophi}) gives Eq.~(\ref{eq:disc}).

In Refs.~\cite{Marino:2008ya,Schiappa:2013opa} PII is written for $2^{1/3}w$ as a function of $-2^{-1/3}z$, and the Stokes constant is the coefficient of $(-2^{-1/3}z)^{-1/4}e^{-s}$ in the difference of the two lateral sums.
Rewritten in this form, Eq.~(\ref{eq:disc}) gives $-i/\sqrt{2\pi}$, in agreement with the value obtained there.

In general the function $x^{-\nu}e^{-1/x}$ is multiplied by another divergent series, and terms with $e^{-2/x}$, $e^{-3/x}$, $\dots$ also appear.
Such an expansion is called a transseries.
For a differential equation the coefficients of the sectors are determined by the integration constants.
In the case of PII there are two such constants, $\sigma_\pm$.

A real solution is not given by either of the lateral sums of the perturbative series, since they are complex.
The two lateral sums of the same transseries are related by a transformation of its parameters, which is called the Stokes automorphism.
The median resummation applies the square root of this transformation to the transseries before one of the lateral sums is taken, or the inverse square root before the other lateral sum is taken.
The two prescriptions give the same result \cite{Delabaere:1999,Aniceto:2018bis}.
For the transseries of PII with $\sigma_+=0$, the Stokes automorphism is Eq.~(\ref{eq:auto}) and the median resummation is Eq.~(\ref{eq:med}).
For a real transseries the result is real, and the exponentially small sectors cancel the imaginary part of the lateral sum.
Since the transformation acts on the parameters, the result is again a solution of the differential equation.
The real transseries with different parameters give different real solutions, and a boundary condition is needed to select one of them.
For a nonlinear equation the average of the two lateral sums, which is the real part of the lateral sum, is in general not a solution, and it differs from the median resummation at the order $e^{-2/x}$.
The third term of Eq.~(\ref{eq:twoinst}) is of this type.

\subsection{Exact WKB analysis}

Let us consider a linear equation with a large parameter,
\begin{equation}
\left(-\frac{d^2}{dx^2}+\frac{Q(x)}{\hbar^2}\right)\varphi(x)=0.
\end{equation}
The WKB solutions are $\varphi_\pm=Q^{-1/4}\exp\left(\pm\frac{1}{\hbar}\int_a^x\sqrt{Q}\,dx'\right)$ times formal series in $\hbar$, where $a$ is a turning point with $Q(a)=0$.
These series are divergent, and in the exact WKB analysis \cite{Voros,Delabaere:1997,Delabaere:1999,KawaiTakei} they are understood as their Borel sums, which are analytic functions in each region of the complex $x$ plane separated by the Stokes curves,
\begin{equation}
\mathrm{Im}\,\frac{1}{\hbar}\int_a^x\sqrt{Q}\,dx'=0.
\end{equation}
Three Stokes curves emanate from a simple turning point.
When $x$ crosses a Stokes curve, the Borel sum of the dominant solution, namely the exponentially larger one, jumps by $\pm i$ times the subdominant one, while the subdominant one is unchanged.
By combining these connection formulas along a path we obtain the global behavior of the solutions exactly.
The simplest example is the Airy equation $Q=x$ with $\hbar=1$, where the Stokes curves are the three rays from $x=0$ and the connection formula gives the well-known relation between the decaying solution $\Ai(x)$ for $x>0$ and the oscillating one for $x<0$.

When two turning points are connected by a Stokes curve, the Stokes graph is called degenerate.
In this case the Borel summability of the WKB solutions is not guaranteed for the given phase of $\hbar$.
The positions of the associated singularities on the contour of the Borel integral are given by integrals of $\sqrt{Q}$ along the relevant paths between the turning points.
The degeneracy is resolved by a small phase of $\hbar$, and the two ways of the resolution correspond to the two lateral Borel sums.
In quantum mechanics the degenerate graph for a potential barrier gives the tunneling factor, and the exact quantization condition follows from the connection formulas \cite{Delabaere:1999,Sueishi:2020rug}.

The GP equation is nonlinear, and the exact WKB analysis is not directly applicable to it.
In the linear trap, however, the associated linear problem (\ref{eq:Lax}) is available.
After the rescaling (\ref{eq:scaled}) the coordinate $s$ plays the role of $1/\hbar$, the function $p(\zeta)$ plays the role of $\sqrt{Q}$, and the degenerate graph in Fig.~\ref{fig:stokes} corresponds to the fact that the TF series is not Borel summable for real $s$.

\section{WKB solutions and the double turning point}
\label{app:local}

In this appendix we give the normalization of the WKB solutions of Eq.~(\ref{eq:scaled}) and derive the shift of $b_2$ by the mode $\sigma_-$ in Eq.~(\ref{eq:b2pm}).

\subsection{WKB solutions and their normalization}

Let $\chi_\pm=(1,\pm i)^{T}$.
At the leading order in $1/s$, the two WKB solutions of Eq.~(\ref{eq:scaled}) are
\begin{equation}
\Psi_\pm(\zeta)=\exp\!\left[\frac12\,\mathrm{artanh}\big(\sqrt2\,\zeta\big)\begin{pmatrix}0&1\\1&0\end{pmatrix}\right]\chi_\pm\,\exp\!\left[\pm\frac{s}{2}\left(1-2\zeta^2\right)^{3/2}\right],
\label{eq:psipm}
\end{equation}
where the branches are fixed by $\mathrm{artanh}(0)=0$ and $(1-2\zeta^2)^{3/2}=1$ at $\zeta=0$ and are continued to the upper half plane.
The vectors in front of the exponentials are the eigenvectors of the leading matrix of Eq.~(\ref{eq:scaled}), and there is no further prefactor at this order.
Indeed, when $\Psi$ is written as the matrix exponential in Eq.~(\ref{eq:psipm}) times a new unknown vector, the equation for the latter has a leading term diagonal in the basis $\chi_\pm$ and a remaining term with no diagonal element.
The exponents are $\mp s$ times Eq.~(\ref{eq:pint}), so that $\Psi_\pm$ are normalized at the simple turning points.
For $|\zeta|\to\infty$ in the upper half plane we have $\mathrm{artanh}(\sqrt2\,\zeta)\to i\pi/2$ and
\begin{equation}
\Psi_+\to\begin{pmatrix}0\\ i\sqrt2\end{pmatrix}e^{i(\frac43\xi^3+z\xi)},\qquad
\Psi_-\to\begin{pmatrix}\sqrt2\\0\end{pmatrix}e^{-i(\frac43\xi^3+z\xi)}.
\end{equation}
The solutions $r_1$ and $r_3$ are normalized as $(0,1)^{T}e^{i(\frac43\xi^3+z\xi)}$ and $r_2$ as $(1,0)^{T}e^{-i(\frac43\xi^3+z\xi)}$ at infinity.
At the leading order we therefore have
\begin{equation}
r_1,\,r_3=-\frac{i}{\sqrt2}\,\Psi_+,\qquad r_2=\frac{1}{\sqrt2}\,\Psi_-,
\label{eq:rpsi}
\end{equation}
where $r_1$ and $r_3$ are given by this expression in different regions, on the right and on the left of the second ray, respectively.
When continued to the same region, they can differ by a multiple of the subdominant solution $r_2$.

Near the simple turning point $\zeta=-1/\sqrt2$, Eq.~(\ref{eq:psipm}) becomes
\begin{equation}
\Psi_\pm\simeq\frac{1\mp i}{\sqrt2}\,\left(1-2\zeta^2\right)^{-1/4}\begin{pmatrix}1\\-1\end{pmatrix}\exp\!\left[\pm\frac{s}{2}\left(1-2\zeta^2\right)^{3/2}\right].
\end{equation}
Apart from the constants $1\mp i$, these are the WKB solutions of a scalar equation with a common prefactor, for which the connection formula in Appendix~\ref{app:primer} holds.
When the Stokes curve along the second ray is crossed, $\Psi_+$ therefore changes by $\Psi_-$ times $\pm i\,(1-i)/(1+i)=\pm1$.
With Eq.~(\ref{eq:rpsi}) the difference $r_3-r_1$ is $\mp i\,r_2$, and $b_2$ is $i$ or $-i$ as stated in Sec.~\ref{sec:graph}.

\subsection{Shift of $b_2$ by the mode $\sigma_-$}

We consider the solution $w=\sqrt{-z/2}\left[\Sc_{0\pm}\Fs_0+\sigma_-e^{-s}/\sqrt{s}\right]$ and denote the deviation due to the mode $\sigma_-$ by $\delta w$.
At the leading order we have
\begin{equation}
\delta w=\frac{\sqrt3}{2}\,\sigma_-\,(-2z)^{-1/4}e^{-s},\qquad \delta w'=\sqrt{-2z}\;\delta w.
\end{equation}
Near the double turning point $\xi=0$, the first equation of Eq.~(\ref{eq:Lax}) becomes
\begin{equation}
\frac{\partial\Psi}{\partial\xi}=\sqrt{-2z}\left[-2\xi\begin{pmatrix}0&-i\\i&0\end{pmatrix}+2\,\delta w\begin{pmatrix}-i&-1\\-1&i\end{pmatrix}\right]\Psi,
\label{eq:local}
\end{equation}
where we neglect the terms of higher orders in $\xi$ and in $1/s$.
For $\delta w=0$ the two solutions are the forms of Eq.~(\ref{eq:psipm}) near $\zeta=0$,
\begin{equation}
\Psi_\pm\simeq e^{\pm s/2}\,\chi_\pm\,e^{\mp\sqrt{-2z}\,\xi^2},
\end{equation}
where $\chi_\pm$ are the eigenvectors of the first matrix in Eq.~(\ref{eq:local}).
The solution $\Psi_+$ grows along the imaginary axis of $\xi$, which is the direction of the second ray, and decays along the real axis.
It is the local form of $r_1$ for $\mathrm{Re}\,\xi>0$ and of $r_3$ for $\mathrm{Re}\,\xi<0$, and $\Psi_-$ is the local form of $r_2$.

The second matrix in Eq.~(\ref{eq:local}) is nilpotent and maps $\chi_+$ to $-2i\,\chi_-$.
We write the solution equal to $\Psi_+$ on the negative real axis as $\Psi_++c(\xi)\,\Psi_-$.
At the first order in $\delta w$ we find $dc/d\xi=-4i\sqrt{-2z}\;\delta w\;e^{s-2\sqrt{-2z}\,\xi^2}$, where the exponential is the ratio of the two factors of $\Psi_\pm$.
On the positive real axis the solution therefore acquires $\Psi_-$ with the coefficient
\begin{equation}
-2i\times2\sqrt{-2z}\;\delta w\;e^{s}\int_{-\infty}^{\infty}e^{-2\sqrt{-2z}\,\xi^2}d\xi=-2i\sqrt{2\pi}\,(-2z)^{1/4}\,\delta w\;e^{s}=-i\sqrt{6\pi}\,\sigma_-.
\label{eq:gauss}
\end{equation}
The integrand is concentrated in $|\xi|\lesssim(-z)^{-1/4}$, where Eq.~(\ref{eq:local}) holds for large $-z$, and the integral is therefore extended to infinity.
The factor $e^{s}$ comes from the normalization of $\Psi_\pm$ and cancels $e^{-s}$ of the mode.
The dependence on $z$ then cancels, as it should for a quantity related to the Stokes multipliers.
With Eq.~(\ref{eq:rpsi}) the difference $r_3-r_1$ acquires $r_2$ times $-i$ times Eq.~(\ref{eq:gauss}), and thus $b_2$ is shifted by
\begin{equation}
-i\times\left(-i\sqrt{6\pi}\,\sigma_-\right)=-\sqrt{6\pi}\,\sigma_-,
\end{equation}
which is the second statement of Eq.~(\ref{eq:b2pm}) including the sign.

\section{Two-parameter transseries and Stokes multipliers}
\label{app:dict}

\subsection{Construction of the transseries}
\label{app:constr}

We introduce $y=s^{-1/2}$ and the amplitudes with the modified powers,
\begin{equation}
\tau_+=\sigma_+\,e^{s}s^{-\frac12-\beta\sigma_+\sigma_-},\qquad
\tau_-=\sigma_-\,e^{-s}s^{-\frac12+\beta\sigma_+\sigma_-},
\end{equation}
with a constant $\beta$, and expand the solution of Eq.~(\ref{eq:feq}) as $f=\sum_{j,k\geq0}\tau_+^j\tau_-^k\,C_{jk}(y)$ with $C_{10}(0)=C_{01}(0)=1$.
Since $\tau_+\tau_-=\sigma_+\sigma_-y^2$, the derivative with respect to $s$ is written as
\begin{equation}
\frac{d}{ds}=\tau_+\left(1-\frac{y^2}{2}-\beta\,\tau_+\tau_-\right)\frac{\partial}{\partial\tau_+}+\tau_-\left(-1-\frac{y^2}{2}+\beta\,\tau_+\tau_-\right)\frac{\partial}{\partial\tau_-}-\frac{y^3}{2}\frac{\partial}{\partial y},
\label{eq:Ds}
\end{equation}
and the equation is solved order by order in $\tau_+$, $\tau_-$ and $y$.
The sectors with $|j-k|\neq1$ are solved algebraically.
For $|j-k|=1$ the leading coefficient of the linear operator vanishes, and a solvability condition appears.
For example, in the sector $(j,k)=(2,1)$ the terms proportional to $C_{21}$ cancel between the two sides of Eq.~(\ref{eq:feq}) at the order $y^0$.
On the left-hand side, applying Eq.~(\ref{eq:Ds}) twice to $\tau_+$ gives a contribution $-4\beta$ to the coefficient of $\tau_+^2\tau_-$ in $2f''$.
On the right-hand side the nonlinear terms give $6(C_{20}+C_{11})+3=-12$, since $C_{20}=\frac12$ and $C_{11}=-3$ at this order.
We thus obtain $\beta=3$, which gives the exponent in Eq.~(\ref{eq:reson}).

For $|j-k|=1$ we absorb the free homogeneous terms into $\sigma_\pm$ by setting the coefficients of $s^k$ in $C_{k+1,k}$ and $C_{k,k+1}$ to zero for $k\geq1$.
We also find $C_{00}=1-\frac19y^4+\cdots$, $C_{21}=1+\cdots$ and $C_{22}=-\frac{51}{4}+\cdots$.
For $j\neq k$ the expansion of $C_{jk}(y)$ starts from $y^{-2\lfloor\min(j,k)/2\rfloor}$, in agreement with the structure known in the literature \cite{Schiappa:2013opa,Baldino:2022aqm,Vega:2023}.
The first coefficients also agree with those listed in Ref.~\cite{Iorgov:2026} after the change of the normalization.
We checked the transseries truncated at $j+k\leq11$ against the numerical integration of Eq.~(\ref{eq:PII}).

\subsection{Relation between the transseries parameters and the Stokes multipliers}

The asymptotic behaviors of the general solution of PII on each ray of the complex $z$ plane and their relations to the Stokes multipliers are known \cite{Kapaev:1992,Deift:1995,FIKN}.
In Refs.~\cite{Baldino:2022aqm,Vega:2023,Iorgov:2026} they are expressed in terms of the two-parameter transseries.
We use the formulas of Ref.~\cite{Iorgov:2026} and translate them to our conventions.
PII without parameters corresponds to $\theta=\frac12$ in Ref.~\cite{Iorgov:2026}.
The linear problem is the same as Eq.~(\ref{eq:Lax}).
The Stokes multipliers denoted by $s_1$, $s_2$, $s_3$ in Ref.~\cite{Iorgov:2026} correspond to $b_1$, $-b_2$, $b_3$, respectively, in our conventions.
The transseries is written in the variable $-2^{-1/3}z$ in terms of ours, with two parameters $(\sigma_1,\sigma_2)$ for the two exponentials.
Its parameters jump across the Stokes lines $\arg(-z)=0,\pm2\pi/3$.
In the sector $2\pi/3<\arg(-z)<\pi$, Eqs.~(2.58a) and (5.12) of Ref.~\cite{Iorgov:2026} read
\begin{equation}
i\,e^{-4\pi i\sigma_1\sigma_2}=-b_2,\qquad
4\pi i\,\sigma_1\,\frac{2^{-\frac12-12\sigma_1\sigma_2}\,e^{4\pi i\sigma_1\sigma_2}}{\Gamma(1-2\sigma_1\sigma_2)\Gamma(\frac12-2\sigma_1\sigma_2)}=1+b_1b_2,
\label{eq:ILTZ}
\end{equation}
in terms of our Stokes multipliers.
When the Stokes line $\arg(-z)=2\pi/3$ is crossed in the direction of decreasing argument, the second combination is unchanged and $\sigma_1\sigma_2$ is shifted by $\frac{1}{4\pi i}\log(-b_1b_2)$, which is Eq.~(5.13) of Ref.~\cite{Iorgov:2026} based on the Stokes data of the transseries obtained in Refs.~\cite{Baldino:2022aqm,Vega:2023}.

We map these formulas to the real axis by the symmetry of Eq.~(\ref{eq:PII}) under the rotation of $z$ by the angle $2\pi/3$.
If $w(z)$ is a solution, so is $-e^{2\pi i/3}\,w(e^{2\pi i/3}z)$.
The sector $2\pi/3<\arg(-z)<\pi$ of the original solution corresponds to the sector $0<\arg(-z)<\pi/3$ of the new one, namely to the upper side of the real axis of $s$, and the two exponentials are exchanged.
The Stokes multipliers of the new solution are $(b_2,b_3,-b_1)$ in terms of those of the original one.
We confirmed this transformation numerically to 8 digits.
From here on $b_j$ denote the multipliers of the new solution.
The right-hand sides of Eq.~(\ref{eq:ILTZ}) then become $-b_1$ and $1-b_1b_3$, respectively.
Comparing the transseries of the new solution with Eqs.~(\ref{eq:trans}) and (\ref{eq:reson}), we find
\begin{equation}
\sigma_1\sigma_2=-\frac34\,\sigma_+\sigma_-,\qquad \sigma_1=i\,\frac{\sqrt3}{2}\left(\frac34\right)^{3\sigma_+\sigma_-}e^{3\pi i\sigma_+\sigma_-}\,\sigma_+.
\label{eq:sigmamap}
\end{equation}
The variable of the transseries in Ref.~\cite{Iorgov:2026} satisfies $(-2^{-1/3}z)^{3/2}=\frac34s$ before the rotation, and the rotation of $z$ by $2\pi/3$ increases the argument of this variable by $\pi$.
The factor multiplying $\sigma_+$ in Eq.~(\ref{eq:sigmamap}) is therefore $(e^{i\pi}\frac34)^{\frac12+3\sigma_+\sigma_-}$, which gives the factor $i\sqrt3/2$, the power of $\frac34$ and the phase $e^{3\pi i\sigma_+\sigma_-}$.
Substituting Eq.~(\ref{eq:sigmamap}) into Eq.~(\ref{eq:ILTZ}) and using the duplication formula of the Gamma function, we obtain
\begin{equation}
e^{3\pi i\sigma_+\sigma_-}=i\,b_1,\qquad
1-b_1b_3=-\sqrt{6\pi}\;\sigma_+\,\frac{12^{\,3\sigma_+\sigma_-}}{\Gamma(1+3\sigma_+\sigma_-)},
\end{equation}
above the real axis of $s$, which corresponds to $\Sc_{0-}$ since the Borel integral is taken along the direction of $1/s$ as noted in Sec.~\ref{sec:graph}.
The base is $12=16\times\frac34$, and the powers of $12$ and of $s$ are defined by the principal branch for $s>0$.

We now apply the jump given below Eq.~(\ref{eq:ILTZ}) to the rotated solution.
Since $\sigma_1\sigma_2=-\frac34\sigma_+\sigma_-$ and $-b_1b_2$ before the rotation is $b_1b_3$ after it, $3\sigma_+\sigma_-$ changes by $-\log(b_1b_3)/(\pi i)$ from $\Sc_{0-}$ to $\Sc_{0+}$.
Thus $e^{3\pi i\sigma_+\sigma_-}$ is divided by $b_1b_3$ while the second relation is unchanged, and we obtain Eq.~(\ref{eq:dict}).

\subsection{Numerical verification}

We verified Eq.~(\ref{eq:dict}) for finite $\sigma_+\sigma_-$ as follows.
At a given $s$ we chose $\sigma_\pm$ so that the amplitudes $\tau_\pm(s)$ in Eq.~(\ref{eq:reson}) were of the order $0.1$.
We constructed $w$ and $w'$ from the transseries and computed the Stokes multipliers numerically as described in Appendix~\ref{app:num}.
We used Eq.~(\ref{eq:Ds}) to differentiate the transseries, and in both $f$ and $df/ds$ we retained the sectors with $j+k\leq11$ and kept the powers of $1/s$ up to the $s$-th in each sector, where $s$ is an integer in Table~\ref{tab:dict}.
Since $b_1b_3$ is close to $1$, we evaluated $1-b_1b_3$ as $(b_1+b_3)/b_2$, which is the same quantity by the relation among the Stokes multipliers.

The truncated series do not distinguish the two lateral Borel sums, whose difference contains the factor $e^{-s}$, which is $1.2\times10^{-4}$ for $s=9$ and $6.1\times10^{-6}$ for $s=12$.
The accuracy is limited by this difference and by the truncation in $j+k$.

As shown in Table~\ref{tab:dict}, the first relation holds with the absolute error below $10^{-3}$, and the ratio for the second relation deviates from $1$ by at most $5.3\times10^{-4}$, for real, imaginary and complex values of $\sigma_+\sigma_-$.
If the Gamma function is replaced by its first-order approximation $e^{-3\gamma_E\sigma_+\sigma_-}$, the last column deviates from $1$ by $4$--$12\%$.
The data thus support the dependence on $\sigma_+\sigma_-$ through the Gamma function in Eq.~(\ref{eq:dict}).

\begin{table}[t]
\centering
\begin{tabular}{rccccc}
\toprule
$s$ & $\frac{\sqrt3}{2}\tau_+(s)$ & $\frac{\sqrt3}{2}\tau_-(s)$ & $3\sigma_+\sigma_-$ & $|b_3-i\,e^{-3\pi i\sigma_+\sigma_-}|$ & ratio of $1-b_1b_3$\\
\midrule
9 & $0.08$ & $0.08$ & $0.2304$ & $2.5\times10^{-4}$ & $1.00022$\\
9 & $0.10$ & $0.10$ & $0.3600$ & $7.5\times10^{-4}$ & $1.00019$\\
11 & $0.10$ & $0.10$ & $0.4400$ & $2.7\times10^{-4}$ & $0.99981$\\
12 & $0.09$ & $0.09$ & $0.3888$ & $7.0\times10^{-5}$ & $0.99992$\\
9 & $0.06$ & $0.20$ & $0.4320$ & $9.0\times10^{-4}$ & $1.00004$\\
9 & $0.10$ & $-0.10$ & $-0.3600$ & $1.6\times10^{-5}$ & $1.00002$\\
9 & $0.10\,i$ & $0.10$ & $0.3600\,i$ & $1.9\times10^{-4}$ & $0.99997+0.00018\,i$\\
9 & $0.07+0.07\,i$ & $0.10$ & $0.252+0.252\,i$ & $4.2\times10^{-4}$ & $0.99982+0.00050\,i$\\
\bottomrule
\end{tabular}
\caption{Numerical verification of Eq.~(\ref{eq:dict}). The first three columns are the point where the transseries is evaluated and the amplitudes of the two modes there with the resonant powers (\ref{eq:reson}), multiplied by $\sqrt3/2$, the factor in Eq.~(\ref{eq:sigmamap}). The fourth column is $4s$ times the product of the second and the third columns. The last column is the ratio of the numerical value of $1-b_1b_3$ to Eq.~(\ref{eq:dict}).}
\label{tab:dict}
\end{table}

\subsection{Solutions with $\sigma_+=0$}
\label{app:sigma0}

The solutions of PII behaving as $\sqrt{-z/2}$ for $z\to-\infty$ were studied by the Riemann-Hilbert method in Ref.~\cite{Kapaev:2004}.
The equation there contains a parameter $\alpha$, and Eq.~(\ref{eq:PII}) is the case $\alpha=0$.
The Stokes multipliers $s_1$, $s_2$, $s_3$ there are $b_1$, $b_2$, $b_3$ in our notation.
In particular $s_2=b_2$ here, while $s_2=-b_2$ in the notation of Ref.~\cite{Iorgov:2026} used above.
These solutions have $b_1=-i$ and $b_3=i$, while $b_2$ is arbitrary.
Let $w_+$ and $w_-$ denote the solutions with $b_2=i$ and $b_2=-i$, respectively.
The solution $w_+$ behaves as $\sqrt{-z/2}$ in the sector $2\pi/3\leq\arg z<4\pi/3$, and $w_-$ does so in the sector $2\pi/3<\arg z\leq4\pi/3$.
For general $b_2$, Theorems 4.2 and 4.3 of Ref.~\cite{Kapaev:2004} give
\begin{equation}
w=w_\pm+\frac{\pm i-b_2}{2^{7/4}\sqrt{\pi}}\,(-z)^{-1/4}\,e^{-s}\left(1+O(|z|^{-1/4})\right),
\label{eq:kapaev}
\end{equation}
where the upper sign holds for $2\pi/3\leq\arg z\leq\pi$ and the lower sign for $\pi\leq\arg z\leq4\pi/3$, and $s=\frac{2\sqrt2}{3}(-z)^{3/2}$ is continued from the negative real axis of $z$.
On the other hand, the term linear in $\sigma_-$ in Eq.~(\ref{eq:lat}) gives
\begin{equation}
\sqrt{\frac{-z}{2}}\;\sigma_-\frac{e^{-s}}{\sqrt{s}}=\frac{\sqrt3}{2^{5/4}}\,\sigma_-\,(-z)^{-1/4}\,e^{-s}
\label{eq:linear}
\end{equation}
in terms of $w$.
When $w_\pm$ are identified with $\sqrt{-z/2}\,\Sc_{0\pm}\Fs_0$, the comparison of Eqs.~(\ref{eq:kapaev}) and (\ref{eq:linear}) on the negative real axis gives $\sigma_-=(\pm i-b_2)/\sqrt{6\pi}$, which is Eq.~(\ref{eq:b2pm}).

This identification is justified as follows.
On the ray $\arg z=2\pi/3$, $s$ is on the negative imaginary axis and $e^{-s}$ oscillates.
The second term of Eq.~(\ref{eq:kapaev}) is then an oscillating term of the order $|z|^{-1/4}$.
According to Theorem 4.1 of Ref.~\cite{Kapaev:2004}, $w_+=\sqrt{-z/2}+O(|z|^{-2/5})$ in the sector $2\pi/3\leq\arg z\leq\pi$ including this ray, so that $w_+$ is the only solution of the family without the oscillating term.
The lateral sum $\Sc_{0+}\Fs_0$ has this property.
Its integration contour is taken along a ray $\arg t=\phi$ with a small positive $\phi$, on which $\mathrm{Re}(st)$ remains positive when $\arg s$ changes from $0$ to $-\pi/2$.
With the usual assumption that the Borel transform grows at most exponentially along this ray, Watson's lemma gives the expansion $\Fs_0$ also for $s$ on the negative imaginary axis.
In the same manner $w_-$ corresponds to $\Sc_{0-}\Fs_0$.
The values $b_2=\pm i$ of the Borel-Pad\'e sums in Sec.~\ref{sec:dictsec} confirm this identification.
Moreover, the limit $\sigma_+\to0$ of Eq.~(\ref{eq:b2gen}), which is based on the formulas of Ref.~\cite{Iorgov:2026}, reproduces Eq.~(\ref{eq:b2pm}) independently.

The behavior of $w_\pm$ for $z\to+\infty$ follows from Eq.~(\ref{eq:kapaev}) and the symmetry under the rotation of $z$ used above.
The solution $-e^{2\pi i/3}\,w_-(e^{2\pi i/3}z)$ has the Stokes multipliers $(-i,i,i)$ and is therefore $w_+(z)$.
For $z>0$ the point $e^{2\pi i/3}z$ is on the ray $\arg z=2\pi/3$, where $w_+\simeq\sqrt{-z/2}$ and Eq.~(\ref{eq:kapaev}) with the upper sign and $b_2=-i$ gives $w_-$.
We thus find
\begin{equation}
w_\pm(z)=\mp i\sqrt{\frac z2}+\frac{e^{\pm i\pi/4}}{2^{3/4}\sqrt{\pi}}\,z^{-1/4}\exp\!\left(\pm\frac{2\sqrt2}{3}\,i\,z^{3/2}\right)+\cdots\qquad(z\to+\infty),
\label{eq:outside}
\end{equation}
where the omitted terms decay faster than $z^{-1/4}$, and the lower sign follows from the upper one by complex conjugation.
The leading term is the TF profile $\sqrt{-z/2}$ continued to $z>0$, and the correction oscillates.
We confirmed Eq.~(\ref{eq:outside}) by integrating Eq.~(\ref{eq:PII}) numerically from the TF region.
At $z=30$ the two sides differ by $3\times10^{-3}$, while the magnitude of the oscillating term is $0.14$.

\section{Two-instanton correction}
\label{app:two}

In this appendix we derive the corrections of the order $e^{-2S}$ in Eqs.~(\ref{eq:twoinst}), (\ref{eq:munp0}), (\ref{eq:twoinst1}) and (\ref{eq:munp1}), and the correction of the relative order $1/S$ in Eq.~(\ref{eq:discfS}).

\subsection{Expansion in the Stokes multiplier $b_2$}

The stationary state is the solution with $b_2=0$ satisfying the condition at the center (\ref{eq:center}).
At fixed $S$ we consider the family of solutions satisfying the same condition with different values of $b_2$, where $\sigma_+$ is adjusted to keep the condition.
For real $b_2$ the solutions are real, and those with $b_2\neq0$ grow outside the cloud.
The real quantities of this family, such as $f(S)$, are functions of $b_2$, and we expand them to the second order in $b_2$.
We make the following assumptions.

Firstly, for $\sigma_-=0$ the two lateral sums of the transseries (\ref{eq:oneparam}) have $b_2=\pm i$ for any $\sigma_+$ according to Eq.~(\ref{eq:b2gen}), and we assume that solving Eq.~(\ref{eq:center}) for $\tau_+(S)$ order by order and then taking the lateral Borel sum gives the same result as imposing Eq.~(\ref{eq:center}) on the lateral sum of the transseries.
The lateral sums $\Sc_{0\pm}$ of the series obtained in the main text then correspond to the solutions of this family with $b_2=\pm i$.
For the one-soliton state the sectors are first summed as in Eq.~(\ref{eq:Phi}).

Secondly, we assume that the expansion in $b_2$, obtained for real $b_2$ close to zero, remains valid for $b_2=\pm i$, where the solutions are complex.
At the leading order the change of the amplitude of the mode $\sigma_-$ at the center from its value at $b_2=0$ is $-b_2\,e^{-S}/\sqrt{6\pi S}$.
This change is small even for $b_2=\pm i$, which motivates the assumption.
The expansion then gives Eq.~(\ref{eq:rule}) in Sec.~\ref{sec:twoinst}, and the same relations hold for the other quantities of the family.
The leading imaginary parts of the two lateral sums are opposite in sign and are determined by the first derivative with respect to $b_2$, and the real correction of the order $e^{-2S}$ is given by the coefficient of $b_2^2$.

Thirdly, we assume that each additional power of $b_2$ brings a factor $e^{-S}$ up to powers of $S$ and $\log S$, as the first and the second derivatives do.
The omitted terms in the first and second lines of Eq.~(\ref{eq:rule}) then start at the orders $e^{-3S}$ and $e^{-4S}$, respectively.

\subsection{Hastings-McLeod solution}

For $\sigma_+=0$ Eq.~(\ref{eq:b2pm}) gives $\sigma_-=(i-b_2)/\sqrt{6\pi}$ in the description by $\Sc_{0+}$.
The transseries is $\Fs_0+\sigma_-e^{-s}/\sqrt{s}+\frac12\sigma_-^2e^{-2s}/s$ at the leading order of each sector, and the coefficient of $b_2^2$ in $f(s)$ is $e^{-2s}/(12\pi s)$.
Equation (\ref{eq:rule}) applied to $f(s)$ of these solutions, where no condition at the center is imposed, gives
\begin{equation}
f(s)\big|_{\rm exact}-\mathrm{Re}\,\Sc_{0\pm}\Fs_0(s)=\frac{1}{12\pi}\frac{e^{-2s}}{s}\left(1+O(s^{-1})\right).
\label{eq:HM2}
\end{equation}
Numerically, the left-hand side multiplied by $s\,e^{2s}$ approaches $0.02652$ for large $s$, and the prediction is $1/(12\pi)=0.026526$.

\subsection{Amplitude and slope at the center}
\label{app:amp}

For $\sigma_+\neq0$ we expand Eq.~(\ref{eq:b2gen}) for $\Sc_{0+}$ to the first order in $\sigma_+$ and solve it for $\sigma_-$.
Including the resonant power in Eq.~(\ref{eq:reson}), we find that the amplitude of the mode $\sigma_-$ at the center is
\begin{align}
\sigma_-\,e^{-S}S^{-\frac12+3\sigma_+\sigma_-}=\frac{e^{-S}}{\sqrt{S}}\bigg\{&\frac{i-b_2}{\sqrt{6\pi}}-\frac{\sigma_+}{2}\,(i-b_2)\nonumber\\
&+\frac{\sigma_+}{2\pi}\left[\log(12S)+\gamma_E\right](i-b_2)^2+O(\sigma_+^2)\bigg\}.
\label{eq:ampa}
\end{align}
The constant $\gamma_E+\log12$ comes from the expansion of $12^{\,3\sigma_+\sigma_-}/\Gamma(1+3\sigma_+\sigma_-)$, and $\log S$ comes from the resonant power.
With $\sigma_+\simeq\tau_+(S)\sqrt{S}\,e^{-S}$ at this order, the coefficient of $b_2^2$ in Eq.~(\ref{eq:ampa}) is
\begin{equation}
\frac{\tau_+(S)}{2\pi}\left[\log(12S)+\gamma_E\right]e^{-2S}.
\label{eq:a2}
\end{equation}

In the ground state we have $\tau_+(S)\simeq-1/(3S)$.
We first derive the correction of the relative order $1/S$ in Eq.~(\ref{eq:discfS}), where $b_2$ is varied at fixed $S$ as in Sec.~\ref{sec:largeorder}.
We keep the factors $1\pm\frac{17}{72s}$ of the two modes in Eq.~(\ref{eq:trans}).
Of the terms $\tau_+^j\tau_-^kC_{jk}$ with $j+k=2$ in Appendix~\ref{app:constr}, we need only $\frac12\tau_+^2-3\tau_+\tau_-$ here.
Taking the derivative with respect to $s$ at fixed $\sigma_\pm$ and then setting $s=S$, we find
\begin{align}
\delta f(S)&=\left(1-\frac{7}{72S}\right)\delta\tau_+(S)+\left(1+\frac{55}{72S}\right)\delta\tau_-(S),\nonumber\\
\delta f'(S)+\frac{\delta f(S)}{3S}&=\left(1-\frac{43}{72S}\right)\delta\tau_+(S)-\left(1-\frac{5}{72S}\right)\delta\tau_-(S)
\label{eq:linresp}
\end{align}
up to the terms of the relative order $1/S^2$.
Since the second line vanishes by the condition (\ref{eq:center}), we have $\delta\tau_+(S)=(1+\frac{19}{36S})\,\delta\tau_-(S)$, and the first line gives $\delta f(S)=2\,(1+\frac{43}{72S})\,\delta\tau_-(S)$, which is the correction in Eq.~(\ref{eq:discfS}).

We now return to the coefficient of $b_2^2$.
For the ground state Eq.~(\ref{eq:a2}) is $-[\log(12S)+\gamma_E]\,e^{-2S}/(6\pi S)$.
As shown in Sec.~\ref{sec:ground}, $f(S)$ changes by twice the amplitude of the mode $\sigma_-$ at the center.
At the second order in this amplitude we use the second-order sectors with $C_{20}=C_{02}=\frac12$ and $C_{11}=-3$ at the leading order in $1/S$.
Since the changes of $\tau_+(S)$ and $\tau_-(S)$ are equal at the first order, the two terms with $C_{20}$ and $C_{02}$ cancel in the derivative, and the term with $C_{11}$ does not depend on $s$ at this order, so that the condition (\ref{eq:center}) requires no further change.
In $f(S)$ the three terms add up to $\frac12-3+\frac12=-2$ times the square of the amplitude, which adds $-e^{-2S}/(3\pi S)$ to the coefficient of $b_2^2$.
In total the coefficient of $b_2^2$ in $f(S)$ is
\begin{equation}
-\frac{e^{-2S}}{3\pi S}\left[\log(12S)+\gamma_E+1\right],
\end{equation}
and Eq.~(\ref{eq:rule}) gives the third term of Eq.~(\ref{eq:twoinst}).

In the one-soliton state we consider $-2f'(S)$, which is $2|f'(S)|$ for the real solutions.
As shown in Sec.~\ref{sec:soliton}, it changes by 16 times the amplitude of the mode $\sigma_-$ at the center.
With $\tau_+(S)\simeq-2$, Eq.~(\ref{eq:a2}) is $-\left[\log(12S)+\gamma_E\right]e^{-2S}/\pi$, and the coefficient of $b_2^2$ in $-2f'(S)$ is
\begin{equation}
-\frac{16}{\pi}\left[\log(12S)+\gamma_E\right]e^{-2S}.
\label{eq:h2odd}
\end{equation}

We now show that the leading terms quadratic in $\tau_-$ only translate the soliton.
As noted in Appendix~\ref{app:constr}, the leading terms of $C_{j2}$ for $j\geq3$ are proportional to $s$, for example $C_{32}=\frac{51}{4}s+\cdots$.
At the center $S\tau_-(S)^2$ is of the order $e^{-2S}$, so that these terms may contribute to Eq.~(\ref{eq:h2odd}).

We write the sum of these terms as $s\,\tau_+^2\tau_-^2\,G(\tau_+)$ and denote the argument of $G$ and $\Phi_0$ by $\tau$ as in Eq.~(\ref{eq:Phi}).
Since the sectors of the zeroth and first orders in $\tau_-$ have no positive power of $s$, they give no source term proportional to $s\tau_-^2$.
Linearizing Eq.~(\ref{eq:feq}) around $\Phi_0$, we thus obtain
\begin{equation}
2\left(\tau\frac{d}{d\tau}\right)^2G=\left(3\Phi_0^2-1\right)G.
\end{equation}
Applying $\tau\,d/d\tau$ to Eq.~(\ref{eq:Phi0eq}), we find that $\tau\,d\Phi_0/d\tau$ is a solution.
The other solution behaves as $1/\tau$ near $\tau=0$, while the series for $G$ starts with $\frac{51}{4}\tau$ from $C_{32}$.
We thus have $G(\tau)=\frac{51}{4}\,\tau\,d\Phi_0/d\tau$, which we also checked directly for $j\leq9$.

Since $\tau_+\,d\Phi_0/d\tau_+\simeq d\Phi_0/ds$ and $s\,\tau_+^2\tau_-^2=(\sigma_+\sigma_-)^2/s$ varies slowly across the soliton, this correction is proportional to the translation mode.
It is absorbed in $\sigma_+$ when the node is fixed at the center and does not change the slope there at this order.
The remaining terms with the square of the amplitude are of the order $e^{-2S}/S$ and are neglected here.
Equation (\ref{eq:rule}) then gives Eq.~(\ref{eq:twoinst1}).

\subsection{Chemical potential at fixed particle number}
\label{app:mu}

For $b_2\neq0$ the solution is not normalizable, and we define $\mu/\mu_{\rm TF}$ of the family by Eq.~(\ref{eq:quantf}) with $S=\eta^{-1}(\mu/\mu_{\rm TF})^{3/2}$, where $\eta$ is that of the stationary state with $b_2=0$.
We apply Eq.~(\ref{eq:rule}) to $\mu/\mu_{\rm TF}$ at fixed $\eta$, so that $S$ varies with $b_2$.

For the ground state Eq.~(\ref{eq:quantf}) reads $(\mu_{\rm TF}/\mu)^2=1-(f(S)^2-1)^2$.
Since $f(S)^2-1\simeq-2/(3S)$ is small at the center, we have $\mu/\mu_{\rm TF}\simeq1+\frac12(f(S)^2-1)^2$.
The first-order change of $\mu/\mu_{\rm TF}$ is of the order $e^{-S}/S^{3/2}$, so that the change of $S$ at fixed $\eta$ is of the order $e^{-S}/\sqrt{S}$, and it contributes to the coefficient of $b_2^2$ only at the order $e^{-2S}/S^2$.
The first derivative of $f(S)$ with respect to $b_2$ is $-2e^{-S}/\sqrt{6\pi S}$, and the coefficient of $b_2^2$ in $\mu/\mu_{\rm TF}$ is dominated by the square of this derivative,
\begin{equation}
2\left(\frac{2e^{-S}}{\sqrt{6\pi S}}\right)^2\left(1+O\!\left(\frac{\log S}{S}\right)\right)\simeq\frac{4}{3\pi}\frac{e^{-2S}}{S},
\end{equation}
and Eq.~(\ref{eq:rule}) gives Eq.~(\ref{eq:munp0}).

For the one-soliton state Eq.~(\ref{eq:quantf}) with $f(S)=0$ reads $\mu_{\rm TF}/\mu=-2f'(S)$, and we first consider $\mu_{\rm TF}/\mu$.
At fixed $S$ its first derivative with respect to $b_2$ is $-16e^{-S}/\sqrt{6\pi S}$, and the coefficient of $b_2^2$ is Eq.~(\ref{eq:h2odd}).

At fixed $\eta$, however, the first-order change of $\mu_{\rm TF}/\mu$ also changes $S$, since $dS/d(\mu_{\rm TF}/\mu)\simeq-3S/2$.
The resulting change of the factor $e^{-S}$ in the first-order term gives the following contribution to the coefficient of $b_2^2$,
\begin{equation}
\frac{3S}{2}\left(\frac{16e^{-S}}{\sqrt{6\pi S}}\right)^2=\frac{64}{\pi}\,e^{-2S}.
\label{eq:shiftS}
\end{equation}
Adding this to Eq.~(\ref{eq:h2odd}), we obtain $-\frac{16}{\pi}\,e^{-2S}\left[\log(12S)+\gamma_E-4\right]$.
In taking the inverse, the square of the first-order change enters without the factor $3S/2$ and is of the order $e^{-2S}/S$.
Thus only the sign of the coefficient of $b_2^2$ changes at the leading order, and Eq.~(\ref{eq:rule}) gives Eq.~(\ref{eq:munp1}).

\section{Numerical methods}
\label{app:num}

The exact solutions of Eq.~(\ref{eq:PII}) were obtained by the Taylor-series method with 70 to 160 digits, starting from the asymptotic series of the Airy function at $z=22$--$40$.
The coefficients $\phi_k$ of the TF series (\ref{eq:F0}) for $k\leq300$, those of the series (\ref{eq:fS}) and (\ref{eq:mu0series}) for the ground state up to the 150th order, and those of the series (\ref{eq:fprimeS}) and (\ref{eq:mu1series}) for the one-soliton state up to the 130th order were computed as exact rational numbers.

For the one-soliton state we regard the slope as a function of $f$ and $s$, $df/ds=H(f,s)$, for the solutions with the mode $\sigma_+$ only.
By the chain rule Eq.~(\ref{eq:feq}) becomes
\begin{equation}
2\left(\frac{\partial H}{\partial s}+H\frac{\partial H}{\partial f}+\frac{H}{s}\right)-\frac{2}{9}\frac{f}{s^2}=f^3-f.
\label{eq:slope}
\end{equation}
We expand $H=\sum_{k\geq0}H_k(f)\,s^{-k}$.
The leading order gives $H_0=(f^2-1)/2$, in accordance with the soliton (\ref{eq:tanh}).
At each higher order Eq.~(\ref{eq:slope}) determines $d(H_0H_k)/df$ from the lower orders, and the integration constant is fixed by requiring that $H_k$ is regular at $f=1$, where the solution approaches the TF series.
For example, $d(H_0H_1)/df=-H_0$ gives $H_1=-(f-1)(f+2)/[3(f+1)]$.
The coefficients in Eq.~(\ref{eq:fprimeS}) are $e_k=-2H_k(0)$.

The prefactors of the large-order behavior were obtained by Richardson extrapolation, of the 20th order with the coefficients of the orders 130 to 150 for the ground state and of the 30th order with the orders 100 to 130 for the one-soliton state.
For $n=2$ we denote the coefficients of $\eta^{j/2}$ in Eq.~(\ref{eq:mu2series}) by $\tilde d_j$.
We divided $\tilde d_{2k}$ and $\tilde d_{2k+1}$ by $\Gamma(k-\frac12)$ and $\Gamma(k+\frac12)$, respectively, where the arguments of the Gamma functions were chosen so that the resulting sequences approach constants.
We extrapolated them to $1/k\to0$ by Richardson extrapolation of the first and the second orders, with $k\leq17$ for the former sequence and $k\leq16$ for the latter.
The two extrapolations give $0.02119$ and $0.02174$ for the former and $0.07437$ and $0.07447$ for the latter, and we quote their averages with the errors covering both values in Sec.~\ref{sec:soliton}.

For the Borel sums we used the ordinary Borel transform $\sum_{k\geq1}a_kt^{k-1}/(k-1)!$ of the series $\sum_ka_kx^k$, which corresponds to $\nu=0$ in the definition of Appendix~\ref{app:primer} with $a_0$ kept outside the integral.
We used its diagonal Pad\'e approximants $[74/74]$ for the ground state and $[64/64]$ for the one-soliton state, and the Gauss-Legendre quadrature along the ray with the angle $\arctan(3/4)$ from the real axis.
The numbers in Table~\ref{tab:two} do not change when the approximants are replaced by $[59/59]$ and $[54/54]$.
The accuracy is enough to resolve the corrections of the order $e^{-2S}$ for $S\lesssim60$ in the ground state and for $S\lesssim45$ in the one-soliton state.

The constants quoted in Secs.~\ref{sec:twoinst} and \ref{sec:soliton} were obtained by least-squares fits of the numerical results with the exponential factor removed, with 13 points in $16\leq S\leq60$ for the ground state and 13 points in $16\leq S\leq45$ for the one-soliton state.
In these fits the coefficient of $\log S$ is fixed.
The corrections are taken as a term proportional to $1/S$, with and without terms proportional to $(\log S)/S$ and to $1/S^2$, and the quoted errors are the variations among these fits.

For $3\leq n\leq5$ the coefficients of $\eta^2$ in Eq.~(\ref{eq:mugen}) were obtained from eight solutions with $1-\kappa=10^{-8},10^{-12},\dots,10^{-36}$.
We fitted $(\mu_n/\mu_{\rm TF}-1-\frac43n\eta)/\eta^2$ by polynomials of degrees 5 and 6 and also used a polynomial interpolation of degree 7, in $\eta$ for odd $n$ and in $\sqrt{\eta}$ for even $n$, and the quoted errors are the variations among them.

The Stokes multipliers were computed by integrating the decaying solutions of the first equation of Eq.~(\ref{eq:Lax}) from $|\xi|=9$ to the origin with the initial values given by the asymptotic series to the 40th order.
At the origin Eq.~(\ref{eq:bj}) gives $b_j=\det(r_{j-1},r_{j+1})/\det(r_{j-1},r_j)$, and the results reproduce Eq.~(\ref{eq:decay}) to 10 digits.
For the Stokes multipliers of the lateral Borel sums of the TF series in Sec.~\ref{sec:dictsec}, we used the approximant $[149/149]$ in the variable $t^2$ and the quadrature along the rays with the angles $\pm\pi/4$.
For the red and blue curves in Fig.~\ref{fig:solutions}(b), we integrate Eq.~(\ref{eq:PII}) from $z=-4$.
The initial values of $w$ and $w'$ are those of the Hastings-McLeod solution shifted by approximately $+0.02$ and $-0.02$ times the solution of the equation linearized around it that behaves as $(-2z)^{-1/4}e^{-s}$ for large $-z$.
These solutions are Eq.~(\ref{eq:med}) with $\sigma_-=\pm0.023$, and we find $b_2=\mp0.10$ in agreement with $b_2=-\sqrt{6\pi}\,\sigma_-$ given below Eq.~(\ref{eq:med}).

The Bogoliubov spectrum was computed by the Chebyshev collocation method on the half line.
For both $L_-$ and $L_+$ we imposed Neumann or Dirichlet boundary conditions at the center for even or odd $u$, respectively, and Dirichlet boundary conditions at the outer boundary.
For Fig.~\ref{fig:bdg} we used 640 points on an interval of the length $64.5\ell$, and the other spectra were computed with 260 to 460 points.
The edges of the windows were obtained by extrapolating the square of the growth rate linearly to zero.
They agree within $0.02$ in $S$ between 520 and 640 points, and the maximal growth rates agree within $10^{-4}F\ell/\hbar$ between 500 and 900 points.

The time-dependent GP equation was solved by the split-step Fourier method in a box of the length $48\ell$ with 1024 points and the time step $5\times10^{-4}\,\hbar/(F\ell)$.
The initial state is the stationary state displaced by $10^{-7}\ell$, and the growth rate is obtained from the maxima of the center-of-mass displacement in time intervals of $10\,\hbar/(F\ell)$, in the range of the amplitude between $3\times10^{-6}\ell$ and $3\times10^{-2}\ell$.
We fit the logarithms of these maxima against the midpoints of the time intervals.



\begin{thebibliography}{99}
\exhyphenpenalty=10000

\bibitem{Dalfovo:1999zz}
F.~Dalfovo, S.~Giorgini, L.~P.~Pitaevskii and S.~Stringari,
``Theory of Bose-Einstein condensation in trapped gases,''
\href{https://doi.org/10.1103/RevModPhys.71.463}{Rev. Mod. Phys. \textbf{71}, 463 (1999)},
\href{https://arxiv.org/abs/cond-mat/9806038}{arXiv:cond-mat/9806038}.

\bibitem{PitaevskiiStringari}
L.~Pitaevskii and S.~Stringari,
\textit{Bose-Einstein Condensation and Superfluidity}
(Oxford University Press, Oxford, 2016).

\bibitem{Dalfovo:1996}
F.~Dalfovo, L.~Pitaevskii and S.~Stringari,
``Order parameter at the boundary of a trapped Bose gas,''
\href{https://doi.org/10.1103/PhysRevA.54.4213}{Phys. Rev. A \textbf{54}, 4213 (1996)},
\href{https://arxiv.org/abs/cond-mat/9604069}{arXiv:cond-mat/9604069}.

\bibitem{Lundh:1997}
E.~Lundh, C.~J.~Pethick and H.~Smith,
``Zero-temperature properties of a trapped Bose-condensed gas: Beyond the Thomas-Fermi approximation,''
\href{https://doi.org/10.1103/PhysRevA.55.2126}{Phys. Rev. A \textbf{55}, 2126 (1997)}.

\bibitem{Fetter:1998}
A.~L.~Fetter and D.~L.~Feder,
``Beyond the Thomas-Fermi approximation for a trapped condensed Bose-Einstein gas,''
\href{https://doi.org/10.1103/PhysRevA.58.3185}{Phys. Rev. A \textbf{58}, 3185 (1998)},
\href{https://arxiv.org/abs/cond-mat/9704173}{arXiv:cond-mat/9704173}.

\bibitem{Margetis:2000}
D.~Margetis,
``Asymptotic formula for the condensate wave function of a trapped Bose gas,''
\href{https://doi.org/10.1103/PhysRevA.61.055601}{Phys. Rev. A \textbf{61}, 055601 (2000)}.

\bibitem{Hastings:1980}
S.~P.~Hastings and J.~B.~McLeod,
``A boundary value problem associated with the second Painlev\'e transcendent and the Korteweg-de Vries equation,''
\href{https://doi.org/10.1007/BF00283254}{Arch. Ration. Mech. Anal. \textbf{73}, 31 (1980)}.

\bibitem{Gallo:2011}
C.~Gallo and D.~Pelinovsky,
``On the Thomas-Fermi ground state in a harmonic potential,''
\href{https://doi.org/10.3233/ASY-2011-1034}{Asymptot. Anal. \textbf{73}, 53 (2011)},
\href{https://arxiv.org/abs/0911.3913}{arXiv:0911.3913}.

\bibitem{Karali:2015}
G.~Karali and C.~Sourdis,
``The ground state of a Gross-Pitaevskii energy with general potential in the Thomas-Fermi limit,''
\href{https://doi.org/10.1007/s00205-015-0844-3}{Arch. Ration. Mech. Anal. \textbf{217}, 439 (2015)},
\href{https://arxiv.org/abs/1205.5997}{arXiv:1205.5997}.

\bibitem{Gallo:2012}
C.~Gallo,
``Expansion of the energy of the ground state of the Gross-Pitaevskii equation in the Thomas-Fermi limit,''
\href{https://doi.org/10.1063/1.4795245}{J. Math. Phys. \textbf{54}, 031507 (2013)},
\href{https://arxiv.org/abs/1205.2975}{arXiv:1205.2975}.

\bibitem{Frantzeskakis:2010}
D.~J.~Frantzeskakis,
``Dark solitons in atomic Bose-Einstein condensates: From theory to experiments,''
\href{https://doi.org/10.1088/1751-8113/43/21/213001}{J. Phys. A \textbf{43}, 213001 (2010)},
\href{https://arxiv.org/abs/1004.4071}{arXiv:1004.4071}.

\bibitem{Pelinovsky:2010}
D.~Pelinovsky,
``Asymptotic properties of excited states in the Thomas-Fermi limit,''
\href{https://doi.org/10.1016/j.na.2010.06.041}{Nonlinear Anal. \textbf{73}, 2631 (2010)},
\href{https://arxiv.org/abs/0911.4737}{arXiv:0911.4737}.

\bibitem{Coles:2010}
M.~P.~Coles, D.~E.~Pelinovsky and P.~G.~Kevrekidis,
``Excited states in the large density limit: A variational approach,''
\href{https://doi.org/10.1088/0951-7715/23/8/001}{Nonlinearity \textbf{23}, 1753 (2010)},
\href{https://arxiv.org/abs/0910.5249}{arXiv:0910.5249}.

\bibitem{Bender:1969si}
C.~M.~Bender and T.~T.~Wu,
``Anharmonic oscillator,''
\href{https://doi.org/10.1103/PhysRev.184.1231}{Phys. Rev. \textbf{184}, 1231 (1969)}.

\bibitem{Ecalle}
J.~\'Ecalle,
\textit{Les fonctions r\'esurgentes}, Vols.~I--III
(Publications Math\'ematiques d'Orsay, 1981--1985).

\bibitem{ZinnJustin:2004ib}
J.~Zinn-Justin and U.~D.~Jentschura,
``Multi-instantons and exact results I: Conjectures, WKB expansions, and instanton interactions,''
\href{https://doi.org/10.1016/j.aop.2004.04.004}{Annals Phys. \textbf{313}, 197 (2004)},
\href{https://arxiv.org/abs/quant-ph/0501136}{arXiv:quant-ph/0501136}.

\bibitem{Dunne:2013ada}
G.~V.~Dunne and M.~\"Unsal,
``Generating nonperturbative physics from perturbation theory,''
\href{https://doi.org/10.1103/PhysRevD.89.041701}{Phys. Rev. D \textbf{89}, 041701 (2014)},
\href{https://arxiv.org/abs/1306.4405}{arXiv:1306.4405}.

\bibitem{Dunne:2014bca}
G.~V.~Dunne and M.~\"Unsal,
``Uniform WKB, multi-instantons, and resurgent trans-series,''
\href{https://doi.org/10.1103/PhysRevD.89.105009}{Phys. Rev. D \textbf{89}, 105009 (2014)},
\href{https://arxiv.org/abs/1401.5202}{arXiv:1401.5202}.

\bibitem{Misumi:2015dua}
T.~Misumi, M.~Nitta and N.~Sakai,
``Resurgence in sine-Gordon quantum mechanics: Exact agreement between multi-instantons and uniform WKB,''
\href{https://doi.org/10.1007/JHEP09(2015)157}{JHEP \textbf{09}, 157 (2015)},
\href{https://arxiv.org/abs/1507.00408}{arXiv:1507.00408}.

\bibitem{Fujimori:2016ljw}
T.~Fujimori, S.~Kamata, T.~Misumi, M.~Nitta and N.~Sakai,
``Nonperturbative contributions from complexified solutions in $\mathbb{C}P^{N-1}$ models,''
\href{https://doi.org/10.1103/PhysRevD.94.105002}{Phys. Rev. D \textbf{94}, 105002 (2016)},
\href{https://arxiv.org/abs/1607.04205}{arXiv:1607.04205}.

\bibitem{Fujimori:2017oab}
T.~Fujimori, S.~Kamata, T.~Misumi, M.~Nitta and N.~Sakai,
``Exact resurgent trans-series and multibion contributions to all orders,''
\href{https://doi.org/10.1103/PhysRevD.95.105001}{Phys. Rev. D \textbf{95}, 105001 (2017)},
\href{https://arxiv.org/abs/1702.00589}{arXiv:1702.00589}.

\bibitem{Fujimori:2017osz}
T.~Fujimori, S.~Kamata, T.~Misumi, M.~Nitta and N.~Sakai,
``Resurgence structure to all orders of multi-bions in deformed SUSY quantum mechanics,''
\href{https://doi.org/10.1093/ptep/ptx101}{PTEP \textbf{2017}, 083B02 (2017)},
\href{https://arxiv.org/abs/1705.10483}{arXiv:1705.10483}.

\bibitem{Fujimori:2022lng}
T.~Fujimori, S.~Kamata, T.~Misumi, M.~Nitta and N.~Sakai,
``All-order resurgence from complexified path integral in a quantum mechanical system with integrability,''
\href{https://doi.org/10.1103/PhysRevD.107.105011}{Phys. Rev. D \textbf{107}, 105011 (2023)},
\href{https://arxiv.org/abs/2205.07436}{arXiv:2205.07436}.

\bibitem{Aniceto:2018bis}
I.~Aniceto, G.~Ba\c{s}ar and R.~Schiappa,
``A primer on resurgent transseries and their asymptotics,''
\href{https://doi.org/10.1016/j.physrep.2019.02.003}{Phys. Rept. \textbf{809}, 1 (2019)},
\href{https://arxiv.org/abs/1802.10441}{arXiv:1802.10441}.

\bibitem{Costin:1998}
O.~Costin,
``On Borel summation and Stokes phenomena for rank-1 nonlinear systems of ordinary differential equations,''
\href{https://doi.org/10.1215/S0012-7094-98-09311-5}{Duke Math. J. \textbf{93}, 289 (1998)},
\href{https://arxiv.org/abs/math/0608408}{arXiv:math/0608408}.

\bibitem{Basar:2015}
G.~Ba\c{s}ar and G.~V.~Dunne,
``Hydrodynamics, resurgence, and transasymptotics,''
\href{https://doi.org/10.1103/PhysRevD.92.125011}{Phys. Rev. D \textbf{92}, 125011 (2015)},
\href{https://arxiv.org/abs/1509.05046}{arXiv:1509.05046}.

\bibitem{Voros}
A.~Voros,
``The return of the quartic oscillator. The complex WKB method,''
\href{https://www.numdam.org/item/AIHPA_1983__39_3_211_0/}{Ann. Inst. Henri Poincar\'e Phys. Th\'eor. \textbf{39}, 211 (1983)}.

\bibitem{Delabaere:1997}
E.~Delabaere, H.~Dillinger and F.~Pham,
``Exact semiclassical expansions for one-dimensional quantum oscillators,''
\href{https://doi.org/10.1063/1.532206}{J. Math. Phys. \textbf{38}, 6126 (1997)}.

\bibitem{Delabaere:1999}
E.~Delabaere and F.~Pham,
``Resurgent methods in semi-classical asymptotics,''
\href{https://www.numdam.org/item/AIHPA_1999__71_1_1_0/}{Ann. Inst. Henri Poincar\'e Phys. Th\'eor. \textbf{71}, 1 (1999)}.

\bibitem{KawaiTakei}
T.~Kawai and Y.~Takei,
\textit{Algebraic Analysis of Singular Perturbation Theory},
Translations of Mathematical Monographs Vol.~227
(American Mathematical Society, Providence, 2005).

\bibitem{Sueishi:2020rug}
N.~Sueishi, S.~Kamata, T.~Misumi and M.~\"Unsal,
``On exact-WKB analysis, resurgent structure, and quantization conditions,''
\href{https://doi.org/10.1007/JHEP12(2020)114}{JHEP \textbf{12}, 114 (2020)},
\href{https://arxiv.org/abs/2008.00379}{arXiv:2008.00379}.

\bibitem{Sueishi:2021xti}
N.~Sueishi, S.~Kamata, T.~Misumi and M.~\"Unsal,
``Exact-WKB, complete resurgent structure, and mixed anomaly in quantum mechanics on $S^1$,''
\href{https://doi.org/10.1007/JHEP07(2021)096}{JHEP \textbf{07}, 096 (2021)},
\href{https://arxiv.org/abs/2103.06586}{arXiv:2103.06586}.

\bibitem{Kamata:2021jrs}
S.~Kamata, T.~Misumi, N.~Sueishi and M.~\"Unsal,
``Exact WKB analysis for SUSY and quantum deformed potentials: Quantum mechanics with Grassmann fields and Wess-Zumino terms,''
\href{https://doi.org/10.1103/PhysRevD.107.045019}{Phys. Rev. D \textbf{107}, 045019 (2023)},
\href{https://arxiv.org/abs/2111.05922}{arXiv:2111.05922}.

\bibitem{Misumi:2024gtf}
T.~Misumi and C.~Pazarba\c{s}{\i},
``Exact WKB in all sectors. Part I. Potentials with degenerate saddles,''
\href{https://doi.org/10.1007/JHEP04(2025)100}{JHEP \textbf{04}, 100 (2025)},
\href{https://arxiv.org/abs/2410.09511}{arXiv:2410.09511}.

\bibitem{Misumi:2025ijd}
T.~Misumi and C.~Pazarba\c{s}{\i},
``Exact WKB in all sectors. Part II. Potentials with non-degenerate saddles,''
\href{https://doi.org/10.1007/JHEP05(2026)306}{JHEP \textbf{05}, 306 (2026)},
\href{https://arxiv.org/abs/2511.20778}{arXiv:2511.20778}.

\bibitem{Kamata:2026}
S.~Kamata, T.~Misumi, C.~Pazarba\c{s}{\i} and H.~Taya,
``Exact WKB analysis of inverted triple-well: Resonance, PT-symmetry breaking, and resurgence,''
\href{https://doi.org/10.1007/JHEP12(2026)013}{JHEP \textbf{12}, 013 (2026)},
\href{https://arxiv.org/abs/2604.05878}{arXiv:2604.05878}.

\bibitem{Marino:2019}
M.~Mari\~no and T.~Reis,
``Exact perturbative results for the Lieb-Liniger and Gaudin-Yang models,''
\href{https://doi.org/10.1007/s10955-019-02413-1}{J. Stat. Phys. \textbf{177}, 1148 (2019)},
\href{https://arxiv.org/abs/1905.09575}{arXiv:1905.09575}.

\bibitem{Beane:2026}
S.~R.~Beane, A.~Le~Borgne, D.~Orlando, S.~Reffert and M.~Schwick,
``Andreev reflections and optimal truncation in the unitary Fermi droplet,''
\href{https://arxiv.org/abs/2611.08580}{arXiv:2611.08580}.

\bibitem{Bongs:1999}
K.~Bongs, S.~Burger, G.~Birkl, K.~Sengstock, W.~Ertmer, K.~Rz\k{a}\.zewski, A.~Sanpera and M.~Lewenstein,
``Coherent evolution of bouncing Bose-Einstein condensates,''
\href{https://doi.org/10.1103/PhysRevLett.83.3577}{Phys. Rev. Lett. \textbf{83}, 3577 (1999)},
\href{https://arxiv.org/abs/cond-mat/9911309}{arXiv:cond-mat/9911309}.

\bibitem{Rychtarik:2004}
D.~Rychtarik, B.~Engeser, H.-C.~N\"agerl and R.~Grimm,
``Two-dimensional Bose-Einstein condensate in an optical surface trap,''
\href{https://doi.org/10.1103/PhysRevLett.92.173003}{Phys. Rev. Lett. \textbf{92}, 173003 (2004)},
\href{https://arxiv.org/abs/cond-mat/0309536}{arXiv:cond-mat/0309536}.

\bibitem{Akram:2015}
J.~Akram, B.~Girodias and A.~Pelster,
``Quasi one-dimensional Bose-Einstein condensate in a gravito-optical surface trap,''
\href{https://doi.org/10.1088/0953-4075/49/7/075302}{J. Phys. B \textbf{49}, 075302 (2016)},
\href{https://arxiv.org/abs/1509.05987}{arXiv:1509.05987}.

\bibitem{Tuszynski:2001}
J.~A.~Tuszy\'nski, J.~Middleton, P.~L.~Christiansen and J.~M.~Dixon,
``Exact eigenfunctions of the linear ramp potential in the Gross-Pitaevskii equation for the Bose-Einstein condensate,''
\href{https://doi.org/10.1016/S0375-9601(01)00514-X}{Phys. Lett. A \textbf{291}, 220 (2001)}.

\bibitem{Witthaut:2006}
D.~Witthaut and H.~J.~Korsch,
``Uniform semiclassical approximations of the nonlinear Schr\"odinger equation by a Painlev\'e mapping,''
\href{https://doi.org/10.1088/0305-4470/39/47/012}{J. Phys. A \textbf{39}, 14687 (2006)},
\href{https://arxiv.org/abs/quant-ph/0608099}{arXiv:quant-ph/0608099}.

\bibitem{Marino:2008ya}
M.~Mari\~no,
``Nonperturbative effects and nonperturbative definitions in matrix models and topological strings,''
\href{https://doi.org/10.1088/1126-6708/2008/12/114}{JHEP \textbf{12}, 114 (2008)},
\href{https://arxiv.org/abs/0805.3033}{arXiv:0805.3033}.

\bibitem{Schiappa:2013opa}
R.~Schiappa and R.~Vaz,
``The resurgence of instantons: Multi-cut Stokes phases and the Painlev\'e II equation,''
\href{https://doi.org/10.1007/s00220-014-2028-7}{Commun. Math. Phys. \textbf{330}, 655 (2014)},
\href{https://arxiv.org/abs/1302.5138}{arXiv:1302.5138}.

\bibitem{Cleri:2020}
N.~J.~Cleri and G.~V.~Dunne,
``Resurgent trans-series for generalized Hastings-McLeod solutions,''
\href{https://doi.org/10.1088/1751-8121/ab9fb8}{J. Phys. A \textbf{53}, 355203 (2020)},
\href{https://arxiv.org/abs/2002.06270}{arXiv:2002.06270}.

\bibitem{Baldino:2022aqm}
S.~Baldino, R.~Schiappa, M.~Schwick and R.~Vega,
``Resurgent Stokes data for Painlev\'e equations and two-dimensional quantum (super) gravity,''
\href{https://doi.org/10.4310/CNTP.2023.v17.n2.a5}{Commun. Num. Theor. Phys. \textbf{17}, 385 (2023)},
\href{https://arxiv.org/abs/2203.13726}{arXiv:2203.13726}.

\bibitem{Vega:2023}
R.~Vega,
``Parametric resurgences of the second Painlev\'e equation and minimal superstrings,''
\href{https://arxiv.org/abs/2311.03103}{arXiv:2311.03103}.

\bibitem{Iorgov:2026}
N.~Iorgov, O.~Lisovyy, N.~Tamarin and Yu.~Zhuravlov,
``Painlev\'e II connection problem revisited,''
\href{https://arxiv.org/abs/2610.28227}{arXiv:2610.28227}.

\bibitem{Flaschka:1980}
H.~Flaschka and A.~C.~Newell,
``Monodromy- and spectrum-preserving deformations I,''
\href{https://doi.org/10.1007/BF01197110}{Commun. Math. Phys. \textbf{76}, 65 (1980)}.

\bibitem{Jimbo:1981}
M.~Jimbo, T.~Miwa and K.~Ueno,
``Monodromy preserving deformation of linear ordinary differential equations with rational coefficients: I. General theory and $\tau$-function,''
\href{https://doi.org/10.1016/0167-2789(81)90013-0}{Physica D \textbf{2}, 306 (1981)}.

\bibitem{KawaiTakei:1996}
T.~Kawai and Y.~Takei,
``WKB analysis of Painlev\'e transcendents with a large parameter. I,''
\href{https://doi.org/10.1006/aima.1996.0016}{Adv. Math. \textbf{118}, 1 (1996)}.

\bibitem{Iwaki:2011}
K.~Iwaki,
``Parametric Stokes phenomenon for the second Painlev\'e equation,''
\href{https://doi.org/10.1619/fesi.57.173}{Funkcial. Ekvac. \textbf{57}, 173 (2014)},
\href{https://arxiv.org/abs/1106.0612}{arXiv:1106.0612}.

\bibitem{Iwaki:2015}
K.~Iwaki,
``On WKB theoretic transformations for Painlev\'e transcendents on degenerate Stokes segments,''
\href{https://doi.org/10.4171/PRIMS/148}{Publ. Res. Inst. Math. Sci. \textbf{51}, 1 (2015)},
\href{https://arxiv.org/abs/1312.1874}{arXiv:1312.1874}.

\bibitem{vanSpaendonck:2022}
A.~van~Spaendonck and M.~Vonk,
``Painlev\'e I and exact WKB: Stokes phenomenon for two-parameter transseries,''
\href{https://doi.org/10.1088/1751-8121/ac9e29}{J. Phys. A \textbf{55}, 454003 (2022)},
\href{https://arxiv.org/abs/2204.09062}{arXiv:2204.09062}.

\bibitem{Iwaki:2025}
K.~Iwaki,
``Les Houches lectures on exact WKB analysis and Painlev\'e equations,''
\href{https://arxiv.org/abs/2512.17599}{arXiv:2512.17599}.

\bibitem{Alameddine:2026}
M.~Alameddine, S.~Laub and O.~Marchal,
``Borel summation, exact WKB and the direct monodromy problem for the six Painlev\'e equations,''
\href{https://arxiv.org/abs/2612.07304}{arXiv:2612.07304}.

\bibitem{Konotop:2003}
V.~V.~Konotop and P.~G.~Kevrekidis,
``Bohr-Sommerfeld quantization condition for the Gross-Pitaevskii equation,''
\href{https://doi.org/10.1103/PhysRevLett.91.230402}{Phys. Rev. Lett. \textbf{91}, 230402 (2003)}.

\bibitem{DAgosta:1998}
R.~D'Agosta, B.~A.~Malomed and C.~Presilla,
``Stationary solutions of the Gross-Pitaevskii equation with linear counterpart,''
\href{https://doi.org/10.1016/S0375-9601(00)00619-8}{Phys. Lett. A \textbf{275}, 424 (2000)},
\href{https://arxiv.org/abs/cond-mat/9809203}{arXiv:cond-mat/9809203}.

\bibitem{Kivshar:2001}
Yu.~S.~Kivshar, T.~J.~Alexander and S.~K.~Turitsyn,
``Nonlinear modes of a macroscopic quantum oscillator,''
\href{https://doi.org/10.1016/S0375-9601(00)00774-X}{Phys. Lett. A \textbf{278}, 225 (2001)},
\href{https://arxiv.org/abs/cond-mat/9907475}{arXiv:cond-mat/9907475}.

\bibitem{Zezyulin:2008}
D.~A.~Zezyulin, G.~L.~Alfimov, V.~V.~Konotop and V.~M.~P\'erez-Garc\'{\i}a,
``Stability of excited states of a Bose-Einstein condensate in an anharmonic trap,''
\href{https://doi.org/10.1103/PhysRevA.78.013606}{Phys. Rev. A \textbf{78}, 013606 (2008)},
\href{https://arxiv.org/abs/0804.4592}{arXiv:0804.4592}.

\bibitem{Parker:2010}
N.~G.~Parker, N.~P.~Proukakis and C.~S.~Adams,
``Dark soliton decay due to trap anharmonicity in atomic Bose-Einstein condensates,''
\href{https://doi.org/10.1103/PhysRevA.81.033606}{Phys. Rev. A \textbf{81}, 033606 (2010)},
\href{https://arxiv.org/abs/0906.4877}{arXiv:0906.4877}.

\bibitem{Vaidya:2024}
S.~Vaidya and M.~Kruczenski,
``Stationary acoustic black hole solutions in Bose-Einstein condensates and their Borel analysis,''
\href{https://arxiv.org/abs/2411.06678}{arXiv:2411.06678}.

\bibitem{Kapaev:2004}
A.~A.~Kapaev,
``Quasi-linear Stokes phenomenon for the Hastings-McLeod solution of the second Painlev\'e equation,''
\href{https://arxiv.org/abs/nlin/0411009}{arXiv:nlin/0411009}.

\bibitem{Its:2003}
A.~R.~Its and A.~A.~Kapaev,
``Quasi-linear Stokes phenomenon for the second Painlev\'e transcendent,''
\href{https://doi.org/10.1088/0951-7715/16/1/321}{Nonlinearity \textbf{16}, 363 (2003)},
\href{https://arxiv.org/abs/nlin/0108010}{arXiv:nlin/0108010}.

\bibitem{Takei:2000}
Y.~Takei,
``An explicit description of the connection formula for the first Painlev\'e equation,''
in \textit{Toward the Exact WKB Analysis of Differential Equations, Linear or Non-Linear},
edited by C.~J.~Howls, T.~Kawai and Y.~Takei
(Kyoto University Press, Kyoto, 2000), p.~271.

\bibitem{Bothner:2015}
T.~Bothner,
``Transition asymptotics for the Painlev\'e II transcendent,''
\href{https://doi.org/10.1215/00127094-3714650}{Duke Math. J. \textbf{166}, 205 (2017)},
\href{https://arxiv.org/abs/1502.03402}{arXiv:1502.03402}.

\bibitem{Ablowitz:1977}
M.~J.~Ablowitz and H.~Segur,
``Exact linearization of a Painlev\'e transcendent,''
\href{https://doi.org/10.1103/PhysRevLett.38.1103}{Phys. Rev. Lett. \textbf{38}, 1103 (1977)}.

\bibitem{Baik:2008}
J.~Baik, R.~Buckingham and J.~DiFranco,
``Asymptotics of Tracy-Widom distributions and the total integral of a Painlev\'e II function,''
\href{https://doi.org/10.1007/s00220-008-0433-5}{Commun. Math. Phys. \textbf{280}, 463 (2008)},
\href{https://arxiv.org/abs/0704.3636}{arXiv:0704.3636}.

\bibitem{Dunne:2025}
G.~V.~Dunne,
``Introductory lectures on resurgence,''
\href{https://doi.org/10.1140/epjs/s11734-026-02135-y}{Eur. Phys. J. Spec. Top. \textbf{235}, 3891 (2026)},
\href{https://arxiv.org/abs/2511.15528}{arXiv:2511.15528}.

\bibitem{FIKN}
A.~S.~Fokas, A.~R.~Its, A.~A.~Kapaev and V.~Yu.~Novokshenov,
\textit{Painlev\'e Transcendents: The Riemann-Hilbert Approach},
Mathematical Surveys and Monographs Vol.~128
(American Mathematical Society, Providence, 2006).

\bibitem{Kapaev:1992}
A.~A.~Kapaev,
``Global asymptotics of the second Painlev\'e transcendent,''
\href{https://doi.org/10.1016/0375-9601(92)90271-M}{Phys. Lett. A \textbf{167}, 356 (1992)}.

\bibitem{Deift:1995}
P.~A.~Deift and X.~Zhou,
``Asymptotics for the Painlev\'e II equation,''
\href{https://doi.org/10.1002/cpa.3160480304}{Commun. Pure Appl. Math. \textbf{48}, 277 (1995)}.

\bibitem{Costin:2001}
O.~Costin and R.~D.~Costin,
``On the formation of singularities of solutions of nonlinear differential systems in antistokes directions,''
\href{https://doi.org/10.1007/s002220100153}{Invent. Math. \textbf{145}, 425 (2001)},
\href{https://arxiv.org/abs/math/0202234}{arXiv:math/0202234}.

\bibitem{Bothner:2016}
T.~Bothner,
``From gap probabilities in random matrix theory to eigenvalue expansions,''
\href{https://doi.org/10.1088/1751-8113/49/7/075204}{J. Phys. A \textbf{49}, 075204 (2016)},
\href{https://arxiv.org/abs/1509.07159}{arXiv:1509.07159}.

\bibitem{Tracy:1994}
C.~A.~Tracy and H.~Widom,
``Level-spacing distributions and the Airy kernel,''
\href{https://doi.org/10.1007/BF02100489}{Commun. Math. Phys. \textbf{159}, 151 (1994)},
\href{https://arxiv.org/abs/hep-th/9211141}{arXiv:hep-th/9211141}.

\bibitem{Diallo:2015}
A.~Diallo and C.~Henkel,
``Excitations at the border of a condensate,''
\href{https://doi.org/10.1088/0953-4075/48/16/165302}{J. Phys. B \textbf{48}, 165302 (2015)},
\href{https://arxiv.org/abs/1504.03164}{arXiv:1504.03164}.

\bibitem{Henkel:2025}
C.~Henkel,
``Reflection phase shifts of bouncing Bogoliubov waves,''
\href{https://doi.org/10.1088/1751-8121/adf7e9}{J. Phys. A \textbf{58}, 345701 (2025)},
\href{https://arxiv.org/abs/2505.13367}{arXiv:2505.13367}.

\bibitem{Busch:2000}
Th.~Busch and J.~R.~Anglin,
``Motion of dark solitons in trapped Bose-Einstein condensates,''
\href{https://doi.org/10.1103/PhysRevLett.84.2298}{Phys. Rev. Lett. \textbf{84}, 2298 (2000)},
\href{https://arxiv.org/abs/cond-mat/0001360}{arXiv:cond-mat/0001360}.

\bibitem{Konotop:2004}
V.~V.~Konotop and L.~Pitaevskii,
``Landau dynamics of a grey soliton in a trapped condensate,''
\href{https://doi.org/10.1103/PhysRevLett.93.240403}{Phys. Rev. Lett. \textbf{93}, 240403 (2004)},
\href{https://arxiv.org/abs/cond-mat/0408660}{arXiv:cond-mat/0408660}.

\bibitem{Pelinovsky:2005}
D.~E.~Pelinovsky, D.~J.~Frantzeskakis and P.~G.~Kevrekidis,
``Oscillations of dark solitons in trapped Bose-Einstein condensates,''
\href{https://doi.org/10.1103/PhysRevE.72.016615}{Phys. Rev. E \textbf{72}, 016615 (2005)},
\href{https://arxiv.org/abs/cond-mat/0503657}{arXiv:cond-mat/0503657}.

\bibitem{Brazhnyi:2006}
V.~A.~Brazhnyi, V.~V.~Konotop and L.~P.~Pitaevskii,
``Dark solitons as quasiparticles in trapped condensates,''
\href{https://doi.org/10.1103/PhysRevA.73.053601}{Phys. Rev. A \textbf{73}, 053601 (2006)},
\href{https://arxiv.org/abs/cond-mat/0603197}{arXiv:cond-mat/0603197}.

\bibitem{Becker:2008}
C.~Becker, S.~Stellmer, P.~Soltan-Panahi, S.~D\"orscher, M.~Baumert, E.-M.~Richter, J.~Kronj\"ager, K.~Bongs and K.~Sengstock,
``Oscillations and interactions of dark and dark-bright solitons in Bose-Einstein condensates,''
\href{https://doi.org/10.1038/nphys962}{Nature Phys. \textbf{4}, 496 (2008)},
\href{https://arxiv.org/abs/0804.0544}{arXiv:0804.0544}.

\bibitem{Weller:2008}
A.~Weller, J.~P.~Ronzheimer, C.~Gross, J.~Esteve, M.~K.~Oberthaler, D.~J.~Frantzeskakis, G.~Theocharis and P.~G.~Kevrekidis,
``Experimental observation of oscillating and interacting matter wave dark solitons,''
\href{https://doi.org/10.1103/PhysRevLett.101.130401}{Phys. Rev. Lett. \textbf{101}, 130401 (2008)},
\href{https://arxiv.org/abs/0803.4352}{arXiv:0803.4352}.

\bibitem{Marojevic:2017}
\v{Z}.~Marojevi\'c, E.~G\"okl\"u, H.~Uecker and C.~L\"ammerzahl,
``Life time of topological coherent modes of a Bose-Einstein condensate in a gravito optical surface trap,''
\href{https://arxiv.org/abs/1708.04443}{arXiv:1708.04443}.

\bibitem{Olshanii:1998}
M.~Olshanii,
``Atomic scattering in the presence of an external confinement and a gas of impenetrable bosons,''
\href{https://doi.org/10.1103/PhysRevLett.81.938}{Phys. Rev. Lett. \textbf{81}, 938 (1998)},
\href{https://arxiv.org/abs/cond-mat/9804130}{arXiv:cond-mat/9804130}.

\bibitem{Lieb:1963}
E.~H.~Lieb and W.~Liniger,
``Exact analysis of an interacting Bose gas. I. The general solution and the ground state,''
\href{https://doi.org/10.1103/PhysRev.130.1605}{Phys. Rev. \textbf{130}, 1605 (1963)}.

\end{thebibliography}
\end{document}